\documentclass[11pt,a4paper]{article}
\usepackage[T1]{fontenc}
\usepackage{lmodern,microtype,amsmath,amssymb,amsthm,mathtools}
\usepackage[margin=25mm]{geometry}
\usepackage{booktabs,array,longtable,enumitem,xcolor,tikz}
\usetikzlibrary{arrows.meta,positioning,calc,fit,backgrounds}
\usepackage{authblk}
\usepackage[most]{tcolorbox}
\tcbset{annot/.style={breakable,enhanced,boxrule=0.5pt,arc=2pt,
 left=5pt,right=5pt,top=3pt,bottom=3pt,fontupper=\small,
 fonttitle=\small\bfseries,coltitle=white,before skip=6pt,after skip=6pt}}

\newif\ifchanges \changestrue

\definecolor{ink}{RGB}{25,48,70}
\definecolor{accent}{RGB}{35,88,125}
\definecolor{bufred}{RGB}{164,51,55}
\definecolor{buforange}{RGB}{170,100,18}
\definecolor{bufgreen}{RGB}{30,112,76}
\usepackage[numbers,sort&compress]{natbib}
\usepackage[colorlinks=true,linkcolor=ink,citecolor=accent,urlcolor=accent]{hyperref}
\hypersetup{pdftitle={Compact Buffers for Population Protocols: Phase Clocks, Ranking, Leader Election, and More},
 pdfauthor={},bookmarksnumbered=true}
\setlist{nosep,leftmargin=*}
\numberwithin{equation}{section}
\newtheorem{theorem}{Theorem}[section]
\newtheorem{lemma}[theorem]{Lemma}
\newtheorem{proposition}[theorem]{Proposition}
\newtheorem{corollary}[theorem]{Corollary}
\theoremstyle{definition}
\newtheorem{definition}[theorem]{Definition}
\theoremstyle{remark}

\newcommand{\E}{\mathbb E}
\newcommand{\PP}{\mathbb P}
\newcommand{\cL}{\mathcal L}
\newcommand{\Gammaf}{\Gamma}
\newcommand{\one}{\mathbf1}
\newcommand{\entry}[1]{(#1)_{1,0}}
\newcommand{\eps}{\varepsilon}
\newcommand{\tyt}[1]{\textcolor{red}{#1}}
\usepackage{lineno}

\title{Compact Buffers for Population Protocols:\\ Phase Clocks, Ranking, Leader Election, and More}

\author[1]{Leszek Gąsieniec}
\author[2]{Tytus Grodzicki} 
\author[2]{Grzegorz Stachowiak}
\affil[1]{School of Computer Science and Informatics, University of Liverpool}
\affil[2]{Institute of Computer Science, University of Wroc{\l}aw }

\date{}

\usepackage{float}
\makeatletter
\newcommand{\RevisionFinishParagraph}{\if@noskipsec\leavevmode\fi}
\makeatother
\newcommand{\RevisionOldHeading}{\noindent\textbf{Earlier wording}\par\nobreak\smallskip}
\newcommand{\RevisionNewHeading}{\noindent\textbf{Proposed wording}\par\nobreak\smallskip}

\usepackage{needspace}
\definecolor{revisionold}{RGB}{159,37,44}
\definecolor{revisionnew}{RGB}{18,67,156}
\definecolor{revisioncomment}{RGB}{24,100,72}
\theoremstyle{plain}

\theoremstyle{definition}

\theoremstyle{remark}

\newcommand{\PendingChange}[5]{%
\ifchanges
 \Needspace{8\baselineskip}%
 \par\medskip\begingroup\small\color{revisioncomment}
 \noindent\textbf{Comment #1: #2.}\par\nobreak
 #3\par\endgroup\smallskip
 \begingroup\color{revisionold}
 \hypersetup{linkcolor=revisionold,citecolor=revisionold,urlcolor=revisionold}%
 \Needspace{5\baselineskip}%
 \RevisionOldHeading
 \if\relax\detokenize{#4}\relax\textit{New material; no earlier passage.}\else#4\fi\RevisionFinishParagraph\par\endgroup\smallskip
 \begingroup\color{revisionnew}
 \hypersetup{linkcolor=revisionnew,citecolor=revisionnew,urlcolor=revisionnew}%
 \Needspace{5\baselineskip}%
 \RevisionNewHeading
 \if\relax\detokenize{#5}\relax\textit{Proposed deletion; the retained argument appears in the consolidated text.}\else#5\fi\RevisionFinishParagraph
 \par\endgroup\medskip
\else#5\fi}

\begin{document}
\maketitle

\begin{abstract}
We introduce compact buffers, a tool for recovery and synchronisation in population protocols using \(O(\log\log n)\) states per agent. Each buffer consists of a constant number of stages with \(\Theta(\log\log n)\) levels per stage. Its transition rules provide a fresh-start delay sufficient for epidemic collection, rapid completion when the buffer contains the whole population, and suppression of releases from persistent minority populations. We establish these properties through an exact birth–lifetime identity for the level counts. Combined with erasure of inherited progress and a three-class competition rule, compact buffers support recovery from arbitrary configurations.

We construct a leaderless loosely-stabilising phase clock with \(O(\log\log n)\) states, \(O(\log n)\) recovery time and polynomial holding time. Silent self-stabilising ranking uses \(n+O(\log\log n)\) states and converges in \(O(n\log n)\) time. Loosely-stabilising leader election and adaptive majority each use \(O(\log\log n)\) states and recover in \(O(\log^2 n)\) and \(O(\log n)\) time, respectively. 

We also prove a matching lower bound of \(\log_2\log n-O(1)\) states per agent for the phase clock, loosely-stabilising leader election and adaptive majority. The bound allows arbitrarily slow recovery and requires correct operation for only a fixed positive time with probability bounded away from zero. 
\end{abstract}

\clearpage

\section{Introduction}\label{sec:intro}
The population protocol model~\cite{Angluin} studies computation by
anonymous agents with a finite state space that interact in pairs.
Efficient protocols often organise computation into rounds, each long
enough for an epidemic to spread a signal throughout the population or
for another elementary operation to complete. A phase clock coordinates
the agents' progress through these rounds~\cite{AspnesClock}.

The difficulty changes when the initial configuration is arbitrary.
Some agents may already be at the end of a round, while others still
carry information from an earlier computation, and a new round must
not start until this information has disappeared. A clocking mechanism that works
only from a prescribed initial configuration does not by itself solve
this recovery problem.

We address it with a \emph{compact buffer}, a constrained propagation mechanism built from a
constant number of stages, each a short hierarchy of
\(\Theta(\log\log n)\) levels. An agent climbs a level only by
interacting with an agent at the same level, otherwise it drops to the bottom. Thus high levels are rare
and passing through all stages takes \(\Theta(\log n)\) time. This logarithmic
delay gives an epidemic time to reach the whole population before
the buffer hands over to the next one.

We then combine several such buffers and make them work together. In
the clock, each hour is a buffer, and the hours form a cycle in which
each buffer absorbs its predecessor before it hands over. An
interaction between agents of different buffers erases their
progress, so timing information inherited from the initial
configuration does not survive. When several buffers compete after a
fault, a rock-paper-scissors rule, \emph{split capture}, removes all
but one group of them in \(O(\log n)\) time, and a short sequence of
reset buffers restarts the cycle cleanly. With these tools we build a loosely-stabilising
leaderless phase clock with \(O(\log\log n)\) states, and silent
self-stabilising ranking with \(n+O(\log\log n)\) states, which uses
the reset buffers to restart its rank tree. Loosely-stabilising leader
election with \(O(\log\log n)\) states runs as a separate layer on the
clock, as does adaptive majority (Appendix~\ref{app:majority}).
We show that the clock and both of these applications require
\(\Theta(\log\log n)\) states per agent under their respective
recovery and holding guarantees.

\subsection{Model, tasks and guarantees}

A \emph{population protocol} has a finite state set \(\mathcal Q\) and a
deterministic \emph{transition function}
\(\delta:\mathcal Q^2\to\mathcal Q^2\), the same for all \(n\) agents,
where agents have no identifiers. We write a transition as
\(A+B\to A'+B'\): an interaction of an \emph{initiator} in state \(A\)
with a \emph{responder} in state \(B\) changes their states to \(A'\)
and \(B'\). Some protocols use compound states, i.e., tuples of
components. A \emph{configuration} is the description of the states of
all agents. At each step the \emph{random scheduler} chooses an ordered
pair of distinct agents uniformly at random. \emph{Time} (short for
\emph{parallel time}) is the number of interactions divided by \(n\).
\emph{State complexity} is the number of states used. Logarithms are
natural unless a base is shown. An event holds \emph{with high
probability} (whp) if its probability is \(1-O(n^{-g})\) for a
prescribed constant \(g>0\), with the protocol constants chosen
depending on \(g\).

Each state corresponds to an output value, and a task specifies which outputs are
\emph{correct}. A configuration is \emph{stable} if every configuration
reachable from it is correct, and the \emph{stabilisation time} is the
time until a stable configuration is reached. We assume that the
initial configuration is arbitrary: it may contain any combination of
stale information and partial computations left by transient faults. A
protocol is \emph{self-stabilising} \cite{SelfStab} if from every
configuration it reaches, with probability~\(1\), a closed set of
correct configurations, and \emph{silent} if moreover no agent changes
state afterwards. A protocol is \emph{loosely stabilising}
\cite{LooseOriginal} if there is a set of \emph{safe} configurations
that is reached quickly from every configuration (the
\emph{convergence} or \emph{recovery} time), and from every safe
configuration the output stays correct for a long time (the
\emph{holding} time), here \(n^h\) for a prescribed constant \(h>0\).

\emph{Leader election} asks for exactly one agent with output leader;
\emph{ranking} asks for one agent at each of \(n\) distinct ranks.
Self-stabilising leader election requires exact knowledge of \(n\)
\cite{Cai}. For loosely-stabilising leader election, the output stays
correct when the \emph{same} agent remains as the unique leader during the holding time.
A \emph{phase clock} equips each agent with a cyclic counter whose value is referred to as an \emph{hour}. Hours advance in cyclic order, with each hour lasting $\Theta(\log n)$ time, providing a common interval during which all agents can perform the same operation. The
clock is \emph{leaderless}: if it does not employ a leader or a junta to drive its ticks.
In this paper, the clock, loose leader election and adaptive majority need only approximate size
information: a common parameter \(N>1\) with \(N^a\le n\le N^b\) for
fixed known \(0<a\le b\) (Section~\ref{sec:size}). It is fixed in the
transition function; only the number of
levels \(L=\Theta(\log\log n)\) depends on it, through
\eqref{eq:approxM}. All agents use the same \(N\) and the same
transition function.
Ranking needs the exact \(n\) to specify its tree.

\subsection{Results}

The common mechanism behind our results is a compact buffer: a fixed
number of stages, each with \(L=\Theta(\log\log n)\) levels (Section~\ref{sec:buffer}). Its transition
rules delay emissions long enough for recovery signals to spread, while
allowing a buffer populated by almost the whole population to advance
quickly and suppressing emissions from persistent minority colours.
Combined with stage erasure and split capture (Section~\ref{sec:engine}), this gives a compact
recovery mechanism that can be used to build the clock and its
applications.

Our new leaderless clock has \(k\ge5\) hours, each run as a buffer colour, plus three
active reset colours and an undecided buffer colour, used for recovery.
From any configuration, erasure and the old-agent analysis remove
inherited emission sources, after which split capture reduces the
population to one class. These steps take \(O(\log n)\) time; the reset
cascade or the hour check then starts a clean cycle, after which the
clock ticks correctly for polynomial time.

\begin{theorem}[Leaderless phase clock]\label{thm:mainclock}
Fix \(g,h,c>0\), \(0<a\le b\), and a constant number \(k\ge5\) of hours.
For a shared \(N\) with \(N^a\le n\le N^b\), a sufficiently large fixed
\(q=q(g,h,c,a,b,k)\) and the depth $L$ in \eqref{eq:approxM} give the clock
of Section~\ref{sec:clock} exactly \((k+4)qL=O(\log\log n)\) states.
There is a constant \(C>0\) such that for all sufficiently large \(n\):
\begin{enumerate}[label=(\roman*)]
\item from every configuration, a fresh clean entry
 (Definition~\ref{def:clean}) is reached within \(C\log n\) time whp,
 and in expected \(O(\log n)\) time;
\item from every fresh clean entry, for \(n^h\) time whp, hours advance
 in cyclic order, only two consecutive hours are present, and no alarm
 occurs; every hour holds all agents throughout an interval of length
 \(c\log n\), and successive first appearances of hours are at most
 \(C\log n\) apart.
\end{enumerate}
\end{theorem}

The hour-length constant \(c\) can be chosen to suit the intended
application, including applications beyond the scope of this paper.
As with any phase clock, each hour must allow sufficient time for
the computation assigned to it, such as an epidemic, to complete.
Increasing \(c\) requires only an increase in the fixed number of
stages \(q\), and hence in the constant \(C\).

For ranking, and consequently for stable, silent, self-stabilising leader
election, the ranks correspond to the vertices of a balanced binary tree of size \(n\). The buffer is used solely to reset the tree when an
inconsistency is detected, as in~\cite{PODC2025}. Once a correct ranking
is established, the configuration remains unchanged, and the agent
associated with the root becomes the leader.

\begin{theorem}[Silent ranking]\label{thm:mainrank}
For every \(g>0\), a sufficiently large fixed \(q\) gives the protocol of
Section~\ref{sec:ranking} exactly \(n+4qL\) states. From every
configuration it reaches one agent at each of its \(n\) ranks within
\(O(n\log n)\) time whp and in expectation. This ranking is absorbing
and silent, so declaring the root agent the leader gives silent
self-stabilising leader election.
\end{theorem}

If the leader need not be kept forever, the \(n\) states are not
needed. The clock provides rounds of \(\Theta(\log n)\) time, and in
each round a standard coin elimination removes about half of the
excess candidates, so \(O(\log n)\) rounds leave one leader.

\begin{theorem}[Loosely-stabilising leader election]\label{thm:mainloose}
Under the size assumption of Theorem~\ref{thm:mainclock}, a sufficiently
large fixed \(q\) gives the protocol of Section~\ref{sec:loose} exactly
\(108qL=O(\log\log n)\) states. From every configuration it reaches a
safe configuration within \(O(\log^2 n)\) time whp and in expectation.
From every safe configuration, the same agent remains the unique leader
for \(n^h\) time whp; hence the expected holding time is
\(\Omega(n^h)\).
\end{theorem}

The clock and loose election are both asymptotically optimal in their
number of states. The lower bound uses only a weak consequence of
recovery. From a \emph{homogeneous} configuration \(x^n\), in which
every agent is in the same state \(x\), the protocol must be able to
produce each hour of the clock or, for election, a leader. An hour is
present as soon as one agent occupies any of its states.

\begin{theorem}[State lower bounds]\label{thm:mainlower}
Fix \(h_0>0\) and \(0<p\le1\). Each of the following specifications requires at least
\(\log_2\log n-O(1)\) states per agent, even with exact knowledge of \(n\).
\begin{enumerate}[label=(\roman*)]
\item \emph{Phase clock.} Each of \(k\ge3\) disjoint hours is reachable
from every homogeneous configuration. From some configuration, with
probability at least \(p\), at most two hours are present at each step
up to time \(h_0\), and whenever two are present they are consecutive.
\item \emph{Leader election.} A leader is reachable from every homogeneous
configuration. From some configuration, with probability at least \(p\),
there is exactly one leader throughout the next \(h_0\) time units.
\end{enumerate}
\end{theorem}

In particular, allowing the identity of the unique leader to change
does not reduce the bound. Section~\ref{sec:lower} also treats the
first release of a buffer from a prescribed start.

\paragraph{Adaptive majority.}
Adaptive majority asks agents to keep their outputs aligned with the
majority of the population's current input preferences, even as those inputs
change over time. Appendix~\ref{app:majority} gives this as a further
application of the clock, using seven hours and three ternary variables.
For fixed relative bias \(0<\gamma<1\), support of at least
\(\alpha\log n\), and probability at most \(\lambda/n\) of an input
change in each interaction, every agent tracks the current majority for
polynomial time after \(O(\log n)\) recovery, whp. The protocol uses
\(297qL\) states including the input, or \(99qL\) writable states when
the external input is not counted. Theorem~\ref{thm:majority} also
identifies a safe set and gives expected \(O(\log n)\) recovery.

Theorem~\ref{maj:lower} shows that adaptive majority itself requires
at least \(\log_2\log n-O_\gamma(1)\) writable states, even with fixed
inputs. To see why, consider a significant positive majority with a
linear number of negative inputs. From any homogeneous configuration
of negative inputs, recovery must be able to produce a negative output.
With too few states, interactions among the minority agents produce
this same output during the holding interval, violating unanimity.

\subsection{Related work}
Prior work has studied phase clocks, self-stabilising ranking and leader
election, and adaptive majority, largely through separate protocol
constructions. We compare these results with our compact-buffer approach,
which uses one recovery mechanism across several of these tasks;
Table~\ref{tab:comparison} summarises the state and time guarantees.

\paragraph{Phase clocks.}
Leader-based phase clocks separate epidemic computations using a
constant number of clock states \cite{AspnesClock}. G\k{a}sieniec and
Stachowiak obtained \(O(\log^2 n)\)-time leader election with
\(O(\log\log n)\) states using junta formation and phase clocks
\cite{Junta}. Alistarh, Aspnes and Gelashvili introduced a leaderless
phase clock based on load balancing, with \(O(\log n)\) states, for
majority and leader election \cite{SpaceOptimalMajority}. These
constructions start from prescribed initial configurations. Berenbrink
et al.\ gave a leaderless loosely-stabilising phase clock with
\(O(\log n)\) states, \(O(\log n)\) recovery and polynomial holding
time, and used it for adaptive majority \cite{PhaseClock}. Our clock
has the same time bounds with \(O(\log\log n)\) states. Its alarm and
reset follow the recovery idea of the ranking protocol of
\cite{PODC2025}.

\paragraph{The buffer.}
Doubly exponential level hierarchies also occur in junta formation
\cite{Junta,DBLP:journals/jacm/GasieniecS21}. Our resetting kernel is a
different process: each positive-level resident leaves that level at
its next interaction, and no persistent activity flag selects a junta.
We establish its transient profile from the lifetime identity rather
than import the junta analysis. The additional stages delay fresh-tagged
progress and the first emission of a freshly populated colour. An agent
entering an already contaminated colour may inherit old progress under
(K4); the separate old-agent analysis removes that progress during recovery.

\paragraph{Silent ranking.}
Burman et al.\ gave fast silent self-stabilising ranking and showed
that silence forces \(\Omega(n)\) expected time \cite{Burman}. The
number of states beyond the \(n\) ranks was reduced to
\(O(\log^2 n)\) \cite{Ranking2025} and to \(O(\log n)\) \cite{PODC2025},
both with \(O(n\log n)\) time. We keep the perfectly balanced binary
tree of \cite{PODC2025}, its capacity bound and its progress bound
\cite[Lemmas~19--20, full version]{PODC2025}, and replace only its
recovery mechanism by that of the clock, which reduces the extra states to
\(O(\log\log n)\). Our ranking protocol is therefore an application of the clock's
recovery mechanism rather than a new ranking scheme.

\paragraph{Loosely-stabilising leader election.}
Loose stabilisation was introduced by Sudo et al.\ \cite{LooseOriginal}
to avoid the exact knowledge of \(n\) that self-stabilising leader
election requires. Polylogarithmic expected convergence was first
obtained in \cite{LoosePolylog}: for a fixed holding
parameter its bound is \(O(\log n\,\log^2 N)\) time, hence
\(O(\log^3 n)\) when the common upper bound \(N\) is polynomial in \(n\).
Sudo et al.\ \cite{LooseOptimal} give
\(O(\tau\log n)\) expected convergence and \(\Omega(n^\tau)\)
expected holding with \(O(\tau\log n)\) states, under the same
polynomial-upper-bound assumption.
Our protocol uses
\(O(\log\log n)\) states at the cost of one logarithmic factor in
time, and its convergence and holding bounds also hold whp. Its
coin-elimination scheme is standard
\cite{AlistarhG15,Junta,BKKO,Parity,DBLP:journals/jacm/GasieniecS21,DBLP:conf/stoc/BerenbrinkGK20}.

\paragraph{Undecided states and cyclic competition.}
Split capture combines familiar ingredients. The undecided state drives
approximate majority \cite{AAEMajority} and plurality consensus
\cite{BCNPS}, where it amplifies an initial bias; Amir et al.\ show that
undecided-state dynamics reach consensus quickly even without a bias
\cite{AmirUSD}. Cyclic predator--prey interactions appear in discrete
Lotka--Volterra protocols \cite{CzyzowiczLV} and in the
rock--paper--scissors dynamics of \cite{DudekKosowski}, and our
reaction family belongs to the May--Leonard type studied in evolutionary
dynamics \cite{Szczesny,Hofbauer}, whose mean-field centre is known to
be repelling. Extinction times in stochastic cyclic models have been
studied in physics; in the neutrally stable cyclic Lotka--Volterra
model the expected extinction time is proportional to the population
size \cite{ReichenbachMF}. What is new is the use: a
predator-initiated interaction captures and a prey-initiated one makes
the prey undecided, which makes the balanced point repelling, so one
class dies out in \(O(\log n)\) time and acts as a reset. We prove
this finite-population deadline for our rates, and control the buffer
emissions that would otherwise disturb it.

\paragraph{Lower bounds.}
Ranking needs $n$ states, and among $\widetilde{O}(n)$ time silent ranking protocols the
overhead $O(\log\log n)$ is the smallest we know of; slower protocols
use $n+1$ or exactly $n$ states \cite{PODC2025, Cai}. Silent ranking needs \(\Omega(n)\) expected time and
\(\Omega(n\log n)\) time whp
\cite{Burman}. Our ranking bound
therefore matches the high-probability bound and is within a
logarithmic factor of the expected one.
For the all-agent adjacent-hour specification used here, the
\hyperref[par:clocklower]{untouched-agent argument} in
Section~\ref{sec:clockassembly} gives an elementary
$\Omega(\log n)$ recovery lower bound.
Leader election needs $\Omega(\log n)$ time \cite{SudoLower, LoosePolylog}, so our
loose election is one logarithmic factor above that bound.

For state complexity, Alistarh et al.\ \cite{StateLower}
prove an \(n/\operatorname{polylog}n\) expected-time lower bound for
monotonic protocols that stably elect a leader from a homogeneous start
using at most a sufficiently small constant multiple of \(\log\log n\)
states. Their stability condition requires a configuration from which
every reachable configuration has the correct leader output.
Our safe configurations guarantee polynomial holding whp and need not have
this closure property. To prove Theorem~\ref{thm:mainlower}, we adapt
the density arguments of Doty and Soloveichik~\cite{DotySoloveichik}
and Alistarh et al.~\cite{StateLower}. We start from an arbitrary
configuration, which may contain rare states, and bound how soon the
states producible from a sufficiently populous subset occur together.
For majority, \cite{SpaceOptimalMajority} gives an \(\Omega(\log n)\)
state lower bound for fast stable exact majority under monotonicity and
output dominance. Our adaptive-majority bound uses recovery from arbitrary
writable states and requires neither of these structural assumptions.

\paragraph{Majority and plurality.}
Majority and plurality have been studied in population protocols under
several correctness and input assumptions. For approximate majority,
the three-state protocol of Angluin et al.~\cite{AAEMajority} reaches the initial majority
quickly when the initial bias is sufficiently large.
For exact majority, work on time--space trade-offs includes the
polylogarithmic-time protocol of Alistarh et al.\
\cite{SpaceOptimalMajority} and the faster weak-synchronisation
construction of Berenbrink et al.\ \cite{BerenbrinkDISC18}; Berenbrink
et al.\ also give a broader time--space trade-off
\cite{MajorityTradeoffs}. Doty et al.~\cite{DotyFOCS21} gave a stable exact-majority
protocol using \(O(\log n)\) states and optimal expected \(O(\log n)\)
time, which matches a state lower bound for protocols satisfying
natural monotonicity and output-dominance assumptions from~\cite{SpaceOptimalMajority}.
For multiple opinions, Gąsieniec et al.\ study exact majority and
plurality, including a dynamic-input formulation and an
\(O(k^{4.58})\)-state protocol for ordered opinions~\cite{GasieniecOPODIS16}.
More recent work analyses plurality through undecided-state dynamics
\cite{AmirUSD} and gives exact-plurality protocols that tolerate a
negligible probability of error to reduce the state
complexity~\cite{BankhamerPlurality24}.

Adaptive majority asks agents to track the majority as their inputs
change. Gąsieniec et al.\ study this dynamic setting
\cite{GasieniecOPODIS16}; Alistarh, Töpfer, and Uznański study a related
comparison problem with persistent opinions and leaks~\cite{ATU}; and
Berenbrink et al.\ use a loosely stabilising phase clock to repeat
majority computation as inputs change~\cite{PhaseClock}. Our appendix
follows this clock-based approach, using the urn analysis of
\cite{Polya}, and reduces the clock to \(O(\log\log n)\) states for
fixed relative bias, logarithmic support, and input-change probability
\(O(1/n)\) per interaction. It does not cover vanishing bias or leaks.

\begin{table}[H]
\centering\small
\begin{tabular}{@{}p{.23\textwidth}p{.17\textwidth}p{.24\textwidth}p{.25\textwidth}@{}}
\toprule
Problem and reference & States per agent & Convergence time & Size knowledge\\
\midrule
Clock \cite{PhaseClock} & \(O(\log n)\) & \(O(\log n)\) whp & Common logarithmic scale\\
Clock {\bf here} & \(\Theta(\log\log n)\) & \(O(\log n)\) whp, expected & Common \(N^a\le n\le N^b\)\\
Ranking \cite{Ranking2025} & \(n+O(\log^2 n)\) & \(O(n\log n)\) whp, expected & Exact \(n\)\\
Ranking \cite{PODC2025} & \(n+O(\log n)\) & \(O(n\log n)\) whp & Exact \(n\)\\
Ranking {\bf here} & \(n+O(\log\log n)\) & \(O(n\log n)\) whp, expected & Exact \(n\)\\
Loose election \cite{LooseOptimal} & \(O(\tau\log n)\) & \(O(\tau\log n)\) exp & Common \(n\le N\le n^{O(1)}\)\\
Loose election {\bf here} & \(\Theta(\log\log n)\) & \(O(\log^2 n)\) whp, expected & Common \(N^a\le n\le N^b\)\\
Adaptive majority \cite{PhaseClock} & \(O(\log n)\) & \(O(\log n)\) whp & Common logarithmic scale\\
Adaptive majority {\bf here} & \(\Theta(\log\log n)\) & \(O(\log n)\) whp, expected & Common \(N^a\le n\le N^b\)\\
\bottomrule
\end{tabular}
\caption{Results comparison.}
\label{tab:comparison}
\end{table}

\subsection{Proof ideas and organisation}

The formal analysis of the buffer construction has two main parts: progress and recovery. First, we analyse how a single buffer colour advances through its stages. We then show how erasure and competition among buffer colours work together to recover from an arbitrary configuration.

{\bf Progress} Within any stage, agents climb only when two agents at the same level
interact. An agent above level zero leaves its current level at its next
interaction, so high levels remain sparse. This gives the buffer two
useful timing properties. When the whole population is in one colour,
its stages are completed quickly, and the colour emits within
\(O(\log n)\) time. When a colour has just been introduced, by contrast,
an individual is unlikely to advance through enough stages to emit
before the other agents have had time to collect it. With a sufficiently
large fixed number of stages, this delay is \(\Omega(\log n)\). The two
bounds apply in different situations; Section~\ref{sec:buffer} proves
them separately.

{\bf Recovery} Recovery must also deal with progress inherited from the initial
configuration. Interactions between different colours erase buffer
progress, and a potential argument tracks agents that could still emit
using stale progress. We wait until those sources are gone before
analysing the competition between recovery classes. Split capture then
reduces the number of active classes: one argument handles classes of
unequal sizes, while another ensures progress when their sizes are
similar. Together, these steps give an \(O(\log n)\) recovery deadline;
Section~\ref{sec:engine} gives the details.

The remainder of the paper is organised as follows. Section~\ref{sec:tools} collects the probability bounds used in the
proofs. Section~\ref{sec:buffer} analyses one buffer colour, and
Section~\ref{sec:engine} analyses split capture. Section~\ref{sec:clock}
defines the phase clock and proves its correct operation, recovery from
arbitrary configurations, robustness to approximate population-size
information, and availability guarantees. Sections~\ref{sec:ranking}
and~\ref{sec:loose} apply the recovery mechanism to silent ranking and
loosely-stabilising leader election. Section~\ref{sec:lower} proves
the state lower bounds for the clock and leader election.
Section~\ref{sec:discussion} discusses limitations and open problems.
Appendix~\ref{app:diagrams} illustrates the constructions and proof
dependencies. Appendix~\ref{app:majority} gives the adaptive-majority
protocol and proves matching bounds on its state complexity and on
the admissible rate of input changes.

Our proofs use standard probabilistic tools and protocol components.
The table summarises these ingredients and the additional arguments
needed for our constructions.

\begin{center}\small
\begin{tabular}{@{}>{\raggedright\arraybackslash}p{.22\textwidth}
                  >{\raggedright\arraybackslash}p{.30\textwidth}
                  >{\raggedright\arraybackslash}p{.40\textwidth}@{}}
\toprule
Task & Existing ingredient & Additional argument here\\
\midrule
Broadcast and collection
& Epidemic bound \cite[Lemma~2]{AspnesClock}
& The source persists, and its successor waits for collection.\\
Rank-tree progress
& \cite[Lemmas~19--20, full version]{PODC2025}
& The tree is cleared before release; arrivals enter at the root, and
overload triggers an alarm.\\
Minority suppression
& Birth--death--immigration bounds
  \cite[Section~4.2]{WolpertBrown}
& A valid comparison with the buffer's level counts.\\
Concentration
& Chernoff, Azuma \cite{Azuma}, and Freedman \cite{Freedman}
& Verification of the conditions needed to apply these bounds.\\
Candidate reduction
& Coin elimination \cite{Junta,Parity}
& Independent capture coins, forced heads at emissions, and stale-flag
handling.\\
State lower bounds
& Density lemmas \cite{DotySoloveichik,StateLower}
& Choice of a populous subset and a bound on the time to produce its closure.\\
\bottomrule
\end{tabular}
\end{center}

\section{Probabilistic tools}\label{sec:tools}
In this section we describe the continuous-time scheduler and the conventions of
the analysis, and collect the probabilistic tools used later; none of
it is specific to our protocols.

\subsection{Scheduler, drift and noise}

\paragraph{The scheduler in continuous time.}
For the analysis we label the agents; the protocol cannot inspect these
labels. We use the continuous-time form of the random scheduler: every
ordered pair \((u,v)\) of distinct agents carries its own clock, an
independent Poisson process of rate \(1/(n-1)\), and when it rings,
\(u\) and \(v\) interact with \(u\) as the initiator. The order of the
interactions is then exactly that of the discrete scheduler; the clocks
only add random waiting times between consecutive interactions.
This makes interactions of disjoint pairs independent, turns the
configuration into a continuous-time Markov chain whose counts change
at simple rates, and lets us restart the analysis at stopping times by
the strong Markov property.

The rate fixes the time scale. There are \(n(n-1)\) ordered pairs, so
interactions occur at total rate \(n\), and one unit of time is one unit
of parallel time. Each agent belongs to \(n-1\) pairs as initiator and
\(n-1\) as responder, so it participates at rate two: in one unit of
time a fixed agent takes part in about two interactions. The factor two
reappears throughout, for example as the loss rate \(2N_r\) in
Lemma~\ref{lem:lifetime}. The number of interactions by time \(t\) is
Poisson with mean \(nt\). By a standard Chernoff bound for Poisson
random variables \cite{MitzenmacherUpfal}, for every \(\xi\in(0,1)\) it
lies between \((1-\xi)nt\) and \((1+\xi)nt\) with probability at least
\(1-2e^{-\xi^2nt/3}\). Hence time bounds convert into bounds on
interaction counts, and conversely.

\paragraph{Drift and noise.}
Let \(f\) be a real function of the configuration \(\mathcal C\), for
example a count of agents in some states or a potential built from such
counts; we follow \(f(\mathcal C_t)\) over time. Write
\(\mathcal C^{uv}\) for the configuration after \(u\) and \(v\) interact,
and \(\Delta f=f(\mathcal C^{uv})-f(\mathcal C)\) for the resulting
\emph{jump} of \(f\). In a short time \(dt\), the pair \((u,v)\) rings
with probability about \(dt/(n-1)\). Summing over all pairs gives
\[
 \cL f=\frac1{n-1}\sum_{u\ne v}\bigl(f(\mathcal C^{uv})-f(\mathcal C)\bigr),
 \qquad
 \Gammaf f=\frac1{n-1}\sum_{u\ne v}
                 \bigl(f(\mathcal C^{uv})-f(\mathcal C)\bigr)^2 .
\]

Here \(\cL\) is the \emph{generator} of the Markov process, and
\(\Gammaf f\) is the \emph{squared-jump rate} of \(f\).
Equivalently, for the next uniformly scheduled interaction,
\[
 \E[\Delta f\mid\mathcal C]=\frac{\cL f}{n},\qquad
 \E[(\Delta f)^2\mid\mathcal C]=\frac{\Gammaf f}{n}.
\]
Thus all calculations below can be read as exact conditional
one-interaction calculations, scaled by the number of agents.
In continuous time, \(\cL f\) is the expected change of \(f\) per unit time, its mean
velocity, and \(\Gammaf f\) is the expected squared change per unit
time, its noise level:
\[
 \E[f(\mathcal C_{t+dt})-f(\mathcal C_t)\mid\mathcal C_t]\approx\cL f\,dt,\qquad
 \E[(f(\mathcal C_{t+dt})-f(\mathcal C_t))^2\mid\mathcal C_t]\approx\Gammaf f\,dt .
\]
More precisely, the compensated process
\[
 \tilde f(t)=f(\mathcal C_t)-f(\mathcal C_0)-\int_0^t\cL f(\mathcal C_s)\,ds
\]
is a martingale, the pure-noise part of \(f\), and its variance grows at
rate \(\Gammaf f\). Informally, over a time \(t\) the value of \(f\)
moves by \(\int\cL f\), up to fluctuations of order
\((\int\Gammaf f)^{1/2}\), as for a random walk with drift \(\cL f\) and
variance rate \(\Gammaf f\). For example, the lifetime identity
\(\cL N_r=N_{r-1}(N_{r-1}-1)/(n-1)-2N_r\) of Lemma~\ref{lem:lifetime}
reads ``arrival rate minus departure rate''.

The squared-jump rate must be computed from the actual rates. The crude
bound (largest jump)\({}^2\times{}\)(total rate \(n\)) is far too weak
for the logarithmic potentials used later (see the paragraph on
logarithms of counts below).

\subsection{Conventions}

\paragraph{Guards and stopping times.}
Most estimates below hold only while some assumption is in force, for
example a cap on a count or the absence of a given colour. We call such
an assumption a \emph{guard}. A guard is used only up to its first
failure, which is a stopping time, and every bound proved under a guard
is stated together with the guard's own failure probability, which is added to it.
Likewise, when an analysis compares the protocol with a simpler process
in which some transition is suppressed, the comparison is used only up
to the first time that transition occurs. Statements of the form
``\(X\) is cleared before \(Y\) emits'' are competing-stopping-time
assertions: either the clearing happens first, or the failure is
counted.

\paragraph{Asymptotic conventions.}
High probability is as defined in Section~\ref{sec:intro}. A
\emph{polynomial horizon} is a time interval of length \(n^{O(1)}\),
fixed in advance. 
The precise probabilistic guarantees and holding exponents $g,h$ and the number $k$
of hours are fixed. Protocol constants, including $q$ and the $C$'s,
may depend on these parameters and on $a,b$ under the approximate-size
assumption. The buffer constants $\eps,\delta$ are fixed below.
Only the depth $M=\log_2\log n-O(1)$ and $L=M+1$ depend on the
population-size parameter, through \eqref{eq:Mchoice} or
\eqref{eq:approxM}.
All statements hold for \(n\ge n_0\), where \(n_0\)
depends only on these constants.
We write $\log^+x$ for $\max\{\log x,0\}$.
For a set \(X\) of states, such as a colour, a class or a stage, we
write \(N_X\) for the number of agents in \(X\).

\subsection{Deadlines, births and deaths, and concentration}

\paragraph{Standard tools.}
We use Chernoff bounds, Azuma's bounded-difference inequality
\cite{Azuma}, and Freedman's inequality for martingales with bounded jumps \cite{Freedman}, using its continuous-time form
\cite{DvZ2001} in
Lemma~\ref{lem:freedman}. Information spreads by \emph{epidemics}: an
agent that holds a token passes it to every agent it interacts with. By the
standard epidemic bound \cite[Lemma~2]{AspnesClock}, a token held by
one agent reaches the whole population in \(O(\log n)\) time whp.

\paragraph{Drift deadlines.}
Most time bounds in this paper have the following form. A quantity
drifts down at a constant rate and does not fluctuate much, so it
cannot stay high for long. If it starts \(O(\log n)\) above its floor,
it reaches the floor, or some other event ends the process, within
\(O(\log n)\) time with probability at least \(1-n^{-g}\).

\begin{lemma}[Drift deadline]\label{lem:freedman}
Let \(f\) be a real function of the configuration and \(\tau\) a
stopping time. Suppose that up to \(\tau\) we have \(f\ge f_{\min}\),
\(\cL f\le-c<0\), \(\Gammaf f\le v\), and \(|\Delta f|\le b\) for every
jump. Let \(D=f(\mathcal C_0)-f_{\min}\). Then for every \(t>D/c\),
\[
 \PP(\tau>t)\le
 \exp\left\{-\frac{(ct-D)^2}{2(vt+bct)}\right\}.
\]
In particular, if \(b,c,v\) are constants and \(D=O(\log n)\), then for
every fixed \(g\) there is \(C_g\) with \(\PP(\tau>C_g\log n)\le n^{-g}\).
\end{lemma}
\begin{proof}
The process \(M_t=\tilde f(t\wedge\tau)\) is a martingale with jumps of
size at most \(b\) and predictable quadratic variation
\(\int_0^{t\wedge\tau}\Gammaf f(\mathcal C_s)\,ds\le vt\). On
\(\{\tau>t\}\) we have \(M_t\ge f_{\min}-f(\mathcal C_0)+ct=ct-D\).
The continuous-time Bernstein inequality for bounded-jump martingales
\cite[Corollary~3.4(iii), with the one-sided estimate in the proof of
Theorem~3.3]{DvZ2001} gives
\[
 \PP(M_t\ge x)\le
 \exp\!\left\{-\frac{x^2}{2(vt+bx/3)}\right\}
 \le\exp\!\left\{-\frac{x^2}{2(vt+bx)}\right\}.
\]
Take \(x=ct-D>0\) and use \(bx\le bct\).
\end{proof}

\paragraph{Logarithms of counts.}
For an integer \(z\ge0\) let
\[
 \Phi(0)=0,\qquad \Phi(z)=1+\log z\quad(z\ge1).
\]
Unlike \(\log z\), this stays finite when a count dies out, so it can
be used up to and including extinction.

\begin{lemma}[Logarithm of a count]\label{lem:phi}
Let \(k\ge1\) be fixed. For integers \(z\ge1\) and \(z'\ge0\) with
\(|z'-z|\le k\):
\begin{enumerate}[label=(\alph*)]
\item \(\Phi(z')-\Phi(z)\le(z'-z)/z\);
\item \(|\Phi(z')-\Phi(z)|\le1+\log(3k)\) and
 \((\Phi(z')-\Phi(z))^2\le C_k/z^2\), with
 \(C_k=4k^2(1+\log(3k))^2\).
\end{enumerate}
Consequently, if a count \(Z\ge1\) changes by jumps of size at most
\(k\) at total rate at most \(\lambda Z\), then
\(\cL\Phi(Z)\le\cL Z/Z\) and \(\Gammaf\Phi(Z)\le C_k\lambda/Z\).
\end{lemma}
\begin{proof}
(a) If \(z'\ge1\), then \(\Phi(z')-\Phi(z)=\log(z'/z)\le z'/z-1\).
If \(z'=0\), then \(\Phi(0)-\Phi(z)=-1-\log z\le-1=(z'-z)/z\). This
covers extinction from every count, in particular from one and two.

(b) If \(z'\ge1\), then
\(|\log(z'/z)|\le\log\max\{z'/z,z/z'\}\le\log(1+k)\). If \(z'=0\),
then \(z\le k\) and \(|\Phi(0)-\Phi(z)|=1+\log z\le1+\log k\). For
\(z\ge2k\) and \(z'\ge1\),
\(|\log(z'/z)|\le|z'-z|/\min\{z,z'\}\le k/(z-k)\le2k/z\). For
\(z<2k\), the first bound gives
\((\Phi(z')-\Phi(z))^2\le(1+\log(3k))^2\le C_k/z^2\).

The last claims follow by summing (a) and (b) over the jumps:
\(\Gammaf\Phi(Z)\le\lambda Z\cdot C_k/Z^2\).
\end{proof}

\paragraph{Births and deaths.}
Many arguments follow a count \(Z\) of agents in some subset of states.
A \emph{birth} is an interaction that adds an agent to the set, for
example a member recruiting its partner or an epidemic informing an
agent. A \emph{death} removes one, for example by a state change or by
cross-colour erasure. Three patterns recur: a set that grows by
recruiting reaches a constant fraction of the population; the agents
outside a set are absorbed once nothing new enters; and a population
whose deaths outpace its births dies out. If the relevant rates are
bounded by constant multiples of \(Z\), each pattern takes
\(O(\log n)\) time, by the following comparisons, which unlike
Lemma~\ref{lem:freedman} need no potential or noise bound.

\begin{lemma}[Birth and death bounds]\label{lem:birthdeath}
Let \(Z(t)\) be the number of agents in some set at time \(t\); each
birth adds one agent.
\begin{enumerate}[label=(\alph*)]
\item \emph{Growth.} Fix a target \(z_*\le n\). If there are no deaths
 and the birth rate is at least \(\lambda Z\) while \(Z<z_*\), then from
 \(Z(0)\ge1\) the count reaches \(z_*\) by time \(t\) with
 probability at least \(1-z_*e^{-\lambda t}\).
\item \emph{Extinction.} If the birth rate is at most \(\beta Z\) and
 deaths remove agents at expected rate at least \(\mu Z\), with
 \(\beta<\mu\), then \(\PP(Z(t)>0)\le Z(0)e^{-(\mu-\beta)t}\).
 In particular (\emph{clearance}), if there are no births and each
 agent leaves at rate at least \(\lambda\), then
 \(\PP(Z(t)>0)\le Z(0)e^{-\lambda t}\).
\end{enumerate}
Each holds when its hypotheses are assumed only up to a stopping time,
with the conclusion that the target is reached or the stopping time
occurs first.
\end{lemma}
\begin{proof}
(a) \(Z\) stays above a \emph{Yule process} (from one, jumping
\(k\to k+1\) at rate \(\lambda k\)), whose value at time \(t\) is
geometric with mean \(e^{\lambda t}\).
(b) \(\E Z(t)\le Z(0)e^{-(\mu-\beta)t}\), since
\(\frac{d}{dt}\E Z\le(\beta-\mu)\E Z\); then Markov's inequality.
Clearance is the case \(\beta=0\), \(\mu=\lambda\).
\end{proof}

\paragraph{Escape from an unstable point.}
The split-capture engine of Section~\ref{sec:engine} has an unstable
symmetric point, where its three classes are equal, and we must show
that it leaves this point quickly. Let \(V\) be the squared distance
from the point. Suppose the mean drift increases \(V\) at rate at least
\(aV\), and random fluctuations add at least \(c/n\), so that even
\(V=0\) is left. Then \(\log(V+\kappa/n)\) increases at a constant rate,
and \(V\) reaches a constant level within \(O(\log n)\) time; the shift
\(\kappa/n\) keeps the logarithm finite at \(V=0\). Since the logarithm
is concave, noise lowers its drift, to second order
\(\cL\log f\approx\cL f/f-\tfrac12\Gammaf f/f^2\), so the noise of \(V\)
must also be bounded. In this way we avoid diffusion approximation.

\begin{lemma}[Escape from a squared-distance drift]\label{lem:scalarescape}
Let \(V\ge0\) be a function of the configuration and \(v_*>0\) a fixed
level. Up to a stopping time \(\tau\) at which \(V\ge v_*\) or a guard
fails, suppose that for constants \(a,c,C>0\)
\[
 \cL V\ge aV+\frac cn,\qquad
 \Gammaf V\le C\Bigl(\frac Vn+\frac1{n^3}\Bigr),\qquad
 |\Delta V|\le C\Bigl(\frac{\sqrt V}n+\frac1{n^2}\Bigr).
\]
Let \(\kappa\ge\max\{1,2C/a\}\) and \(G=\log(V+\kappa/n)\). Then, for
large \(n\), \(\cL G\ge c_G:=\tfrac12\min\{a/2,c/\kappa\}\), the jumps
of \(G\) are \(O(n^{-1/2})\), and \(\Gammaf G=O(1)\). Consequently, for
every fixed \(g\), \(\PP(\tau>C_g\log n)=O(n^{-g})\), uniformly over
\(V(0)<v_*\).
\end{lemma}
\begin{proof}
Put \(r=nV\) and \(w=V+\kappa/n=(r+\kappa)/n\). The jump bound gives
\(|\Delta V|/w=O(n^{-1/2})\), so \(\log(1+z)\ge z-z^2\) applies to every
jump for large \(n\), and
\[
 \cL G\ge\frac{\cL V}w-\frac{\Gammaf V}{w^2}
 \ge\frac{ar+c}{r+\kappa}-\frac{Cr}{(r+\kappa)^2}-\frac{C}{n(r+\kappa)^2}.
\]
Since \(r+\kappa\ge2C/a\), the middle term is at most
\(\tfrac a2\,r/(r+\kappa)\), so the right side is at least
\(((a/2)r+c)/(r+\kappa)-O(1/n)\ge\min\{a/2,c/\kappa\}-O(1/n)\). The
same jump bound gives the jumps of \(G\), and
\(\Gammaf G\le4\Gammaf V/w^2=O(1)\). Before \(\tau\), \(G\) lies between
\(-\log n\) and a constant. Apply Lemma~\ref{lem:freedman} to \(-G\).
\end{proof}

In applications \(V=|u|^2\) for a vector \(u\in\mathbb R^d\) of
normalised counts, with \(u=0\) at the unstable point. Write
\(\Gammaf u=\sum_{i}\Gammaf u_i\) for the total squared-jump rate of
\(u\).

\begin{corollary}[Vector form]\label{cor:vectorescape}
Let \(d\) be fixed, and suppose \(u\) has jumps of norm \(O(1/n)\) at
total rate \(O(n)\). If, while \(|u|^2<v_*\),
\[
 2u\cdot\cL u\ge a|u|^2\qquad\text{and}\qquad\Gammaf u\ge\frac cn
\]
for fixed \(a,c>0\), then \(V=|u|^2\) satisfies the hypotheses of
Lemma~\ref{lem:scalarescape}.
\end{corollary}
\begin{proof}
From \(\Delta V=2u\cdot\Delta u+|\Delta u|^2\) we get
\(\cL V=2u\cdot\cL u+\Gammaf u\ge aV+c/n\) and
\(|\Delta V|=O(\sqrt V/n+n^{-2})\); multiplying the square of the latter
by the total rate \(O(n)\) gives the bound on \(\Gammaf V\).
\end{proof}
The first condition says that the drift pushes away from \(u=0\) in
every direction; this holds for the engine (Lemma~\ref{lem:escape}),
so no saddle-type behaviour has to be handled.

\paragraph{Concentration of level counts.}
In the buffer, each agent carries a \emph{level}, described in
Section~\ref{sec:buffer}. The number of agents at a given level behaves
like a queue: agents arrive at some rate \(\lambda\), and each present
agent leaves at rate two. Arrivals and departures balance at
\(Z=\lambda/2\), and the count approaches this value within
\(O(1+\log^+(Z(0)/\lambda))\) time. 

The next lemma gives an exponentially small relative-error
probability on the scale of the level count. In the full-stage
lower-profile argument, the target top count is at least
\(n^{0.51}\) by \eqref{eq:etabounds}.
The lemma allows deaths of size two, because at a level
an interaction can remove two agents at once.
The proof bounds the exponential moments of \(Z\), as for the
\(M/M/\infty\) queue, while allowing a death to remove two agents; it
does not assume that the agents' lifetimes are independent.

\begin{lemma}[Concentration of a queue-like count]\label{lem:levelmgf}
Let \(Z(t)\) be the number of agents in some set; each birth adds one
agent and each death removes one or two. Write \(\beta_t\) for the birth
rate and \(\mu_t\) for the expected rate at which deaths remove agents.
Fix \(\lambda>0\) and \(0<\alpha<1\).
\begin{enumerate}[label=(\alph*)]
\item \emph{Upper bound.} If \(\beta_t\le\lambda\) and \(\mu_t\ge2Z\),
 then at every fixed time
 \(t\ge\frac12\log^+(Z(0)/\lambda)+C_\alpha\),
\(Z(t)\le(1+\alpha)\lambda/2\) with probability at least
 \(1-e^{-c_\alpha\lambda}\). If \(Z(0)=0\), this holds for every \(t\ge0\).
\item \emph{Lower bound.} If \(\beta_t\ge\lambda\) and \(\mu_t\le2Z\),
 then at every fixed time \(t\ge C_\alpha\),
 \(Z(t)\ge(1-\alpha)\lambda/2\) with probability at least
 \(1-e^{-c_\alpha\lambda}\).
\end{enumerate}
If \(Z\) jumps at total rate \(O(n)\), the bound holds at all times of an
interval of length \(H\) after it applies, with probability at least
\(1-O(1+nH)e^{-c_\alpha\lambda}\).
\end{lemma}

\begin{proof}
Write $b_t$ for the birth rate and $d_t$ for the mass-loss rate.
For $\theta>0$ we first establish the following exponential-moment
bounds under the respective hypotheses of the lemma.
\begin{enumerate}[label=(\alph*)]
\item If \(b_t\le\lambda\) and \(d_t\ge2Z\), then for \(\theta>0\)
and \(Z(0)\le z\),
\begin{equation}\label{eq:mgfu}
 \E e^{\theta Z(t)}
 \le \exp\left\{(e^{2\theta}-1)
       \left(\frac z2e^{-2t}
              +\frac{\lambda}{4}(1-e^{-2t})\right)\right\}.
\end{equation}
\item If \(b_t\ge\lambda\), \(d_t\le2Z\), and \(Z(0)\ge0\), then
\begin{equation}\label{eq:mgfd}
 \E e^{-\theta Z(t)}
 \le \exp\left\{-\frac{\lambda}{4}
              (1-e^{-2\theta})(1-e^{-2t})\right\}.
\end{equation}
\end{enumerate}

For the upper bound, losses of size \(k\le2\) satisfy
\((1-e^{-k\theta})/k\ge(1-e^{-2\theta})/2\).
Thus
\[
 \frac{\cL e^{\theta Z}}{e^{\theta Z}}
 \le \lambda(e^\theta-1)-Z(1-e^{-2\theta}).
\]
For a final time \(t\), choose
\[
 \theta_s=\tfrac12\log\!\left(1+(e^{2\theta}-1)e^{-2(t-s)}\right),
 \quad 0\le s\le t .
\]
Then \(\theta_s'=1-e^{-2\theta_s}\); the \(Z\)-term in
\((\partial_s+\cL)e^{\theta_s Z}\) cancels. Integrating the
remaining bound and using
\(e^{\theta_s}-1\le(e^{2\theta_s}-1)/2\) and
\(\theta_0\le(e^{2\theta}-1)e^{-2t}/2\) proves
\eqref{eq:mgfu}.

For the lower bound,
\((e^{k\theta}-1)/k\le(e^{2\theta}-1)/2\), whence
\[
 \frac{\cL e^{-\theta Z}}{e^{-\theta Z}}
 \le-\lambda(1-e^{-\theta})+Z(e^{2\theta}-1).
\]
Choose
\(\theta_s=-\frac12\log(1-(1-e^{-2\theta})e^{-2(t-s)})\).
Now \(\theta_s'=e^{2\theta_s}-1\), and
\(1-e^{-\theta_s}\ge(1-e^{-2\theta_s})/2\).
Integration proves \eqref{eq:mgfd}.

Chernoff's method, with a fixed sufficiently small \(\theta\)
depending on \(\alpha\), gives the asserted tails. For example,
in \eqref{eq:mgfu} the effective mean is
\(z e^{-2t}+\lambda(1-e^{-2t})/2\); arrange for the first term
to be at most a small fixed fraction of \(\alpha\lambda\).
In \eqref{eq:mgfd}, take \(e^{-2t}\) smaller than a fixed
fraction of \(\alpha\).

For the interval bound, apply the fixed-time estimate with relative
error \(\alpha/2\), enlarging the installation time \(t_0\) accordingly.
Put \(u=(1+\alpha)\lambda/2\), and let \(U_H\) count jumps from
\(Z_{t-}\le u\) to \(Z_t>u\) during \((t_0,t_0+H]\), up to and including
the guard failure at \(\tau\); take \(\tau=\infty\) without a guard. A birth has
size one, so the compensator identity gives
\[
 \E U_H=
 \E\int_{t_0}^{t_0+H}
 \one_{\{t\le\tau\}}b_t\one_{\{u-1<Z_{t-}\le u\}}\,dt
 \le Cn\int_{t_0}^{t_0+H}
 \PP(t\le\tau,\ Z_{t-}>u-1)\,dt .
\]
For \(\lambda>8/\alpha\), \(u-1>(1+\alpha/2)\lambda/2\), so the
last probability is at most \(e^{-c_\alpha\lambda}\).
Similarly, with \(\ell=(1-\alpha)\lambda/2\) and \(d_{k,t}\) the
rate of losses of size \(k\), the downcrossing count \(L_H\) satisfies
\[
 \E L_H=
 \E\int_{t_0}^{t_0+H}\one_{\{t\le\tau\}}
 \sum_{k=1}^2d_{k,t}\one_{\{\ell\le Z_{t-}<\ell+k\}}\,dt
 \le CnH e^{-c_\alpha\lambda},
\]
because \(\ell+2<(1-\alpha/2)\lambda/2\).
These bounds use the total jump-rate hypothesis \(O(n)\).
Adding the tail at \(t_0\) and applying Markov's inequality to the
crossing count gives \(O(1+nH)e^{-c_\alpha\lambda}\). For bounded
\(\lambda\), enlarge the prefactor so that this bound is at least one.

To justify the fixed-time tails under a guard, construct an extension
that agrees with \(Z\) through \(\tau\). From \(Z(\tau)\), use fresh
independent randomness to run births at rate \(\lambda\) and
single-agent deaths at rate \(2z\) in state \(z\). This immigration--death
process satisfies both sets of rate inequalities after \(\tau\);
before \(\tau\), the relevant inequalities hold by hypothesis.
The moment bounds apply to the extension, and therefore bound
\(\PP(t\le\tau,\ Z_t\hbox{ lies beyond the inner barrier})\).
The crossing integrals count only the original process up to this stop.
\end{proof}


\section{The buffer}\label{sec:buffer}

In this section we construct the \emph{buffer}, the base timer used by all
later constructions. The state space contains several copies of the
buffer, called \emph{colours}; an agent's colour records which copy it
is in.
Each colour consists of \(q\) \emph{stages}, and inside a stage every
agent holds a \emph{level} \(0,\dots,M\). When two agents at the same
level interact, one of them climbs a level; two agents at the top level
instead send one of them to the next stage, and any other interaction
within a stage resets both levels. An agent that completes the last
stage leaves its colour; this \emph{emission} is how a colour hands
over to the next one. Climbing to level \(r\) needs a run of successful
interactions, so only a small fraction of the agents of a stage, about
\(\beta^{2^r}\) for a constant \(\beta<1\), is at level \(r\).

These sparse top levels control how fast a colour completes its stages,
in both directions. Subsection~\ref{sec:kernel} states the rules and the
interface between colours. Subsection~\ref{sec:profile} derives an exact
identity for the expected change of each level count and from it the
doubly exponential profile above; every later timing estimate is
expressed through this profile. Subsection~\ref{sec:completion} gives the
upper bound: a colour that fills the whole population completes all
its stages, and so emits, within \(O(\log n)\) time; this keeps the
clock moving. 

Subsection~\ref{sec:collection} gives the lower bound: a colour that
starts afresh, with all its agents at its entry, cannot emit for at
least a constant multiple of \(\log n\) time, and the constant grows
with \(q\); a colour that remains a minority stops emitting
altogether. Consequently, if such a fresh colour converts the agents
of another class on contact (a \emph{predator},
Definition~\ref{def:interface}), it takes over the population before
it can emit (Theorem~\ref{thm:collection}). This is the property the
clock and the recovery argument rely on. An agent that joins a colour
already carrying old progress may be pulled forward by it, so such
inherited progress is removed separately during recovery.

The analysis in this section uses only the rules of
Section~\ref{sec:kernel}. The clock of Section~\ref{sec:clock} is
built from \(k+4\) colours, the hours \(H_0,\dots,H_{k-1}\) and the
recovery colours \(R,O,G,B\). The reset line of the silent ranking
protocol in Section~\ref{sec:ranking} uses the same four recovery
colours, \(R\to O\to G\to\) root rank state, next to the \(n\) rank
states.

\subsection{The buffer and its interface}\label{sec:kernel}
We first give the rules inside one colour, then the rules for
interactions between agents of different colours.

\begin{definition}[A buffer colour]\label{def:kernel}
A colour \(X\) has states \(X_{j,r}\), with stages \(1\le j\le q\) and
levels \(0\le r\le M\). Its \emph{entry} is \(\entry X\), and it
has a specified \emph{successor} entry \(X^+\). When an agent in
\(X_{a,r}\) interacts as initiator with an agent in \(X_{b,s}\), the
first applicable rule gives their new states:
\begin{enumerate}[label=(K\arabic*)]
\item \emph{climb:} if \(a=b\) and \(r=s<M\), then
 \((X_{a,r+1},X_{a,0})\);
\item \emph{advance:} if \(a=b\) and \(r=s=M\), then
 \((X_{a+1,0},X_{a,0})\) for \(a<q\), and \((X^+,X_{q,0})\) for \(a=q\);
\item \emph{reset:} if \(a=b\) and \(r\ne s\), then
 \((X_{a,0},X_{a,0})\);
\item \emph{drag:} if \(a\ne b\), both become \(X_{\min(a,b)+1,0}\).
\end{enumerate}
\end{definition}

In (K4) the more advanced agent drags the lagging one up by one stage,
and itself falls back to that stage. The output \(X^+\) of (K2) at
stage \(q\) is the \emph{emission} of \(X\); it is the only way an
agent leaves \(X\) without interacting with another colour. For a fixed
stage \(j\) of \(X\), the states \(X_{j,0},\dots,X_{j,M}\) form the
\emph{stage} \((X,j)\), and \(N_r\) denotes the number of agents in
\(X_{j,r}\).

The state space is a disjoint union of buffer colours, each as in
Definition~\ref{def:kernel}, and possibly of \emph{plain} states that
belong to no colour, such as the rank states of
Section~\ref{sec:ranking}. A \emph{class} is a nonempty set of colours
and plain states. One colour, \(B\), is designated \emph{undecided};
its role is explained in Section~\ref{sec:engine}.

\begin{definition}[Colour interface]\label{def:interface}
Buffer colours and plain states interact through the following interface:
\begin{enumerate}[label=(I\arabic*)]
\item \emph{Emissions.} The successor entry \(X^+\) of each colour is
 the entry of another colour or a plain state.
\item \emph{Erasure (E).} Outside the same-colour buffer kernel,
 first apply the application's rule to determine the output colours
 and plain states. Place every buffer output in colour $Y$ at its
 entry $\entry Y$, including a participant that keeps its colour.
 This applies to contacts between different buffer colours, to
 buffer--plain contacts, and to buffer outputs created by two plain
 inputs. Plain outputs are as prescribed by the application protocol rules.
\item \emph{Predators.} A class \(Y\) is a \emph{predator} of a
 disjoint class \(X\), and \(X\) is its \emph{prey}, if in every
 interaction between an \(X\)-agent and a \(Y\)-agent the \(Y\)-agent
 stays in \(Y\), and the \(X\)-agent either moves into \(Y\) or
 becomes undecided, that is, enters \(B\); no such interaction moves a
 \(Y\)-agent into \(X\).
\end{enumerate}
\end{definition}

The protocols, with their colours, classes and predators, are the
clock (Definition~\ref{def:phaseclock}) and the ranking protocol
(Section~\ref{sec:ranking}). Two agents of the same colour follow
Definition~\ref{def:kernel}, and erasure never interferes with it, in
particular not with emissions. Every other interaction, including one
with a plain state such as a rank, restarts each buffer output at
stage one, level zero, the predator's included. Rule (K3) resets only
the level, while erasure also discards the stage; this is how old
timing information disappears when colours mix, and the lower bounds
of Section~\ref{sec:collection} depend on it. The analysis of the
buffer uses nothing else about the protocols built on it.

\subsection{Level counts}\label{sec:profile}
An agent at a positive level leaves that level at its next
interaction, whatever happens there, and new agents reach level \(r\)
only by a climb from level \(r-1\). This gives an exact balance
equation, the basis of all level estimates.

\begin{lemma}[Lifetime identity]\label{lem:lifetime}
Fix a colour \(X\) and a stage \(j\). For every positive level \(r\)
and in every configuration,
\begin{equation}\label{eq:lifetime}
 \cL N_r=\frac{N_{r-1}(N_{r-1}-1)}{n-1}-2N_r .
\end{equation}
Each birth adds one agent to level \(r\), each death removes one or
two, and deaths remove agents at expected rate exactly \(2N_r\).
\end{lemma}
\begin{proof}
We compute the expected change of \(N_r\) per unit time directly from
the rules. An agent at level \(r\ge1\) leaves level \(r\) of stage \(j\)
at its next interaction, whatever that interaction is: as the initiator
of a climb it moves to level \(r+1\), and otherwise it moves to level
zero, to the next stage, to another colour or to a plain state. Each
agent interacts at rate two, so deaths remove agents at rate exactly
\(2N_r\). A climb at level \(r\) removes both participants at once,
which is why a death can remove two agents; each of them is still
counted once in this rate.
Rules (I1)--(I2) place every external arrival to a buffer colour at
its entry. All kernel operations other than a climb produce level-zero
buffer outputs. Thus the only way to enter positive level $r$ of the
fixed stage is the initiator's climb from two level-$(r-1)$ agents of
that stage.

Each of the \(N_{r-1}(N_{r-1}-1)\) ordered pairs of such agents
interacts at rate \(1/(n-1)\), which gives the birth rate in
\eqref{eq:lifetime}.
\end{proof}
Thus every level count satisfies the hypotheses of
Lemma~\ref{lem:levelmgf}, with deaths at rate exactly \(2N_r\) and a
birth rate controlled by the count one level below. This is how the
upper profile is proved next.

To see what the identity implies, consider its equilibrium:
heuristically, arrivals at rate about \(N_{r-1}^2/n\) balance
departures at rate \(2N_r\), so \(N_r\approx N_{r-1}^2/(2n)\). In terms
of the fraction \(x_r=N_r/(2n)\) this reads \(x_r\approx x_{r-1}^2\);
since \(x_0\le\tfrac12\), we get \(x_r\lesssim(\tfrac12)^{2^r}\), so the
level counts fall doubly exponentially. We choose the depth \(M\) with
\(2^M\approx\log n\), so that the top level still holds a polynomial
but sublinear number of agents; \(M\) is the only parameter of the
buffer that depends on \(n\). Precisely, set
\[
 \eps=10^{-3},\quad \delta=10^{-2},\quad
 \beta_+=(1+2\eps)/2,\quad \beta_-=0.29,
\]
let \(M\) be the largest integer such that
\begin{equation}\label{eq:Mchoice}
 \eta_-:=\frac{2^M\log(1/\beta_-)-\log2}{\log n}
       \le \frac12-\delta,
\end{equation}
and put \(L=M+1\) and
\begin{equation}\label{eq:eta}
 \eta=\frac{2^M\log(1/\beta_+)-\log2}{\log n}.
\end{equation}
Then \(M=\log_2\log n-O(1)\), and for all sufficiently large \(n\)
\begin{equation}\label{eq:etabounds}
 0.11\le\eta\le0.28,\qquad
 2n\beta_-^{2^M}=n^{1-\eta_-}\ge n^{0.51}.
\end{equation}
Indeed, maximality places \(2^M\) between half and all of
\(((1/2-\delta)\log n+\log2)/\log(1/\beta_-)\); substituting this in
\eqref{eq:eta} gives limiting coefficients of about \(0.1368\) and
\(0.2736\).

For a stage, we call \(N_M\) its \emph{top count}. The bounds
\(N_r\le2n\beta_+^{2^r}\) for \(1\le r\le M\) form the \emph{upper
profile}, and the resulting bound \(N_M\le n^{1-\eta}\) on the top
count of every stage is the \emph{top cap}.

\begin{lemma}[Upper profile]\label{lem:upper}
From arbitrary levels, by time \(\log n\), every stage of every colour
satisfies the upper profile, and continues to do so over any fixed
polynomial horizon, with probability \(1-n^{-\omega(1)}\).
The upper profile holds from time zero, with the same probability,
for any stage that starts with no agents at positive levels and
receives newcomers only at level zero, whatever the other stages
contain. In particular, every stage of a colour that starts with all
its agents at its entry, and later receives agents only there,
satisfies the upper profile, and hence the top cap, from time zero.

\end{lemma}
\begin{proof}
Let \(u_0=n\), \(u_r=(1+\eps)u_{r-1}^2/(2(n-1))\) and
\(w_0=(1+\eps)n/(2(n-1))\). Then
\(u_r=2(n-1)w_0^{2^r}/(1+\eps)\le2n\beta_+^{2^r}\) for large \(n\), and
by \eqref{eq:Mchoice} all \(u_r\) with \(r\le M\) are at least
\(n^{0.70}\).

We proceed by induction on \(r\). While \(N_{r-1}\le u_{r-1}\), the
birth rate at level \(r\) is at most \(\lambda_r=u_{r-1}^2/(n-1)\), and
by Lemma~\ref{lem:lifetime} deaths remove agents at rate exactly
\(2N_r\). Apply Lemma~\ref{lem:levelmgf}(a) with \(\alpha=\eps\), its
hypotheses assumed only until the bound at level \(r-1\) first fails.
Since \((1+\eps)\lambda_r/2=u_r\), it shows that \(N_r\le u_r\) holds
from time \(\tfrac12\log(n/u_r)+C\) on, where \(C\) depends only on
\(\eps\), with probability at least
\(1-\operatorname{poly}(n)e^{-c u_r}\) over the horizon. These starting
times add up to
\[
 2^M\log(1/w_0)+O(M)<\log n
\]
for large \(n\), by \eqref{eq:Mchoice}. Summing the failure
probabilities over the fixed number of stages and the \(M\) levels
gives the first claim. 
For the second claim, run the same induction within the given stage.
Its positive levels start empty, newcomers arrive at level zero, and
\(N_0\le n\) throughout, so Lemma~\ref{lem:levelmgf}(a) applies from
time zero at every level, whatever the other stages contain. Applying
this to every stage of a colour, with a union bound, gives the last
claim.

\end{proof}

Under the top cap, a fixed agent advances a stage by (K2) at rate at
most \(b_n:=n^{-\eta}/(1-1/n)\), since it must be the initiator and its
partner one of at most \(n^{1-\eta}\) top agents of its stage, and the
total rate of (K2) advances in one stage is at most
\(n^{1-2\eta}/(1-1/n)\).

\subsection{Fast completion}\label{sec:completion}
We now bound the level counts from below when one stage holds the whole
population. Then high levels fill quickly, two top agents soon meet,
and the stage advances; repeating this over the stages, a colour alone
in the population completes all its stages in \(O(\log n)\) time. The
first step is that level zero cannot be depleted: almost every
interaction creates agents at level zero, and only an interaction
between two of them consumes one.

\begin{lemma}[Zero reserve in a full stage]\label{lem:zero}
Start with all \(n\) agents in a single stage of one colour, at
arbitrary levels, and stop at its first advance (K2). Within a constant
time, either this advance occurs or at least \(0.65n\) agents are at
level zero. From then on, at least \(0.60n\) agents remain at level
zero until the advance, over any fixed polynomial horizon, with
probability \(1-\operatorname{poly}(n)e^{-cn}\).
\end{lemma}
\begin{proof}
Count interactions and write \(Z=N_0\). Until the first advance, all
interactions are within the stage; a climb at level zero lowers \(Z\)
by one, and every other interaction raises it by at least one. While
\(Z\le0.65n\), the probability that the next interaction is between two
agents at level zero is \(Z(Z-1)/(n(n-1))<0.43\) for large \(n\). So
\(Z\), stopped at the advance, dominates a walk that moves up with
probability \(0.57\) and down with probability \(0.43\). By a Chernoff
bound for this walk, \(Cn\) interactions suffice to reach \(0.65n\), or
an advance occurs, with probability \(1-e^{-cn}\).

To fall afterwards from \(0.65n\) to \(0.60n\), the walk must cross a
strip of width \(0.05n-O(1)\) against its drift. By the gambler's-ruin
bound, each attempt succeeds with probability at most
\((0.43/0.57)^{0.05n-O(1)}\), and a polynomial horizon contains only
polynomially many attempts. Up-steps of size two and an earlier advance
only help. Finally, \(Cn\) interactions take constant time with
probability \(1-e^{-cn}\) (Section~\ref{sec:tools}).
\end{proof}

With a reserve of zeros, every level fills, level by level, to at least
the profile \(2n\beta_-^{2^r}\). The top count is then at least
\(n^{1-\eta_-}\ge n^{1/2+\delta}\), so two top agents meet at a
polynomial rate and the first advance comes almost immediately.

\begin{lemma}[Full-stage completion]\label{lem:fullstage}
In the setting of Lemma~\ref{lem:zero}, the first advance occurs within
time $O(\log\log n)$, with probability \(1-n^{-\omega(1)}\).
\end{lemma}
\begin{proof}
Assume the zero reserve of Lemma~\ref{lem:zero} and put
\[
 \ell_0=0.60n,\qquad
 \ell_r=\frac{(1-\eps)\ell_{r-1}^2}{2n}
       =\frac{2n}{1-\eps}\bigl(0.30(1-\eps)\bigr)^{2^r}.
\]
Since \(0.30(1-\eps)>\beta_-\), we have \(\ell_r\ge2n\beta_-^{2^r}\),
and in particular \(\ell_r\ge n^{0.51}\) for \(r\le M\) by
\eqref{eq:etabounds}. While \(N_{r-1}\ge\ell_{r-1}\), the birth rate at
level \(r\) is at least \(\lambda_r=\ell_{r-1}(\ell_{r-1}-1)/(n-1)\),
and deaths remove agents at rate exactly \(2N_r\)
(Lemma~\ref{lem:lifetime}). For large \(n\), \(\ell_r\) is a fixed
fraction below \(\lambda_r/2\), so Lemma~\ref{lem:levelmgf}(b) shows
that \(N_r\ge\ell_r\) holds from a constant time on and keeps holding,
with probability \(1-e^{-n^{\Omega(1)}}\); we assume its hypotheses
only until the advance or a failure at a lower level. Hence, within
\(O(M)=O(\log\log n)\) time, either the advance has occurred or
\(N_M\ge2n\beta_-^{2^M}=n^{1-\eta_-}\).

While this bound holds, advances occur at rate at least
\[
 \frac{N_M(N_M-1)}{n-1}\ge\tfrac13n^{1-2\eta_-}\ge\tfrac13n^{2\delta},
\]
so the probability that none occurs in a further time \(n^{-\delta}\)
is at most \(e^{-n^\delta/3}\), plus the failure probabilities of the
lower bounds.
\end{proof}

Repeating this stage by stage gives completion for a single colour. In
each step one agent gets ahead by an advance, and then drags the others
up by (K4), which spreads like an epidemic.

\begin{lemma}[Pure-colour completion]\label{lem:completion}
From any configuration containing only colour \(X\), its first emission
occurs within time \(C_{\rm up}\log n\), with probability
\(1-O(n^{-g})\), where \(C_{\rm up}=2q(g+3)\) for large \(n\).
\end{lemma}
\begin{proof}
Let \(m\) be the lowest occupied stage and \(A\) the number of agents
in stages above \(m\). Before the emission, \(m\) cannot decrease. Until
stage \(m\) empties, \(A\) never decreases: no rule moves an agent from
a stage above \(m\) down to stage \(m\), since in (K4) both agents go
to one stage above the lower of the two. \(A\) increases by an advance
at stage \(m\), and by every interaction between an agent above \(m\)
and an agent at stage \(m\), which by (K4) moves the latter up.
Such interactions occur at rate \(2A(n-A)/(n-1)\), which is at least
\(A\) while \(A\le n/2\).

If \(A=0\), all agents are in stage \(m\), and
Lemma~\ref{lem:fullstage} produces an agent above \(m\), or the
emission, within \(O(\log\log n)\) time. From \(A\ge1\),
Lemma~\ref{lem:birthdeath}(a) with \(\lambda=1\) brings \(A\) to
\(n/2\) within \((g+2)\log n\). After that, each remaining agent at
stage \(m\) leaves at rate \(2A/(n-1)\ge1\), and by the clearance case
of Lemma~\ref{lem:birthdeath}(b) stage \(m\) empties within another
\((g+2)\log n\); each step fails with probability \(O(n^{-g-1})\). One
stage therefore takes at most \(2(g+2)\log n+O(\log\log n)\le
2(g+3)\log n\) for large \(n\). There are at most \(q\) stages, and a
union bound gives the claim.
\end{proof}

\subsection{Slow fresh start}\label{sec:collection}

We now prove the matching lower bounds. A colour that starts afresh at
its entry needs time at least a constant multiple of \(\log n\) to
reach its last stage, and the constant grows with \(q\). A colour that
keeps fewer than half of all agents, by a constant margin, stops
emitting altogether, because its agents interact with other colours
more often than with their own. Together with the growth of a
predator, this gives the key timing statement for handovers
(Theorem~\ref{thm:collection}): a fresh colour absorbs its prey before
it can emit, so the next colour starts only after the previous one is
gone.

The lower bound must allow arrivals, erasure, and agents that start in
advanced stages, so we separate new progress from inherited progress
using tags, which are proof devices and are not stored by the
protocol. Fix a stopping time \(t_1\) and a colour \(X\). At \(t_1\),
the agents of \(X\) in stage one, including those at positive levels,
are tagged \emph{fresh} and its other agents \emph{old}. Every later
arrival to \(X\), at its entry, is fresh, and so is every buffer
output of an erasure (E), including an agent that keeps its colour. In
(K4) both agents take the tag of the higher-stage one; all other rules
within \(X\) keep the tags.

A tag belongs to the progress, not to the agent: by (K4), an old agent
in a higher stage can pull a newly arrived agent forward, and the
newcomer then carries an old tag. Fresh-tagged progress, however, can
reach a new highest stage only by an advance (K2), which under the top
cap has rate at most \(b_n\approx n^{-\eta}\). Climbing \(q-1\) stages
within time \(T\log n\) therefore has probability about
\(\sim n^{-\eta(q-1)}\). A colour created at its
entry has no old agents, so all its progress is fresh and its first
emission is delayed; old progress is removed separately during
recovery.

\begin{lemma}[Fresh delay]\label{lem:delay}
Let \(\sigma\) be the first failure of the top cap after \(t_1\).
For every constant \(T>0\), the probability that some fresh-tagged
\(X\)-agent reaches stage \(q\) by time \(t_1+T\log n\), before
\(\sigma\), is at most
\[
 n^{1+2T-\eta(q-1)+o(1)}.
\]
This holds whatever agents arrive at the entry of \(X\) or leave \(X\)
in the meantime.
\end{lemma}

\begin{proof}
Let \(F_j\) count fresh agents in stages at least \(j\). For \(j\ge2\),
let \(R_j\) count the increases of \(F_j\) so far, so that
\(R_j(t_1)=F_j(t_1)=0\) and \(F_j\le R_j\); put \(R_1=n\). An advance
into stage \(j\) by a fresh agent has rate at most \(b_nF_{j-1}\). A
drag (K4) that increases \(F_j\) does so by one and needs a fresh agent
already counted in \(F_j\), paired with one that is not; its rate is at
most \(2F_j(n-F_j)/(n-1)\le2F_j\). No other rule increases \(F_j\).
Hence
\[
 (\E R_j)'\le b_n\E R_{j-1}+2\E R_j,\qquad\text{so}\qquad
 \E R_j(t)\le ne^{2(t-t_1)}\frac{(b_n(t-t_1))^{j-1}}{(j-1)!}
\]
by induction on \(j\). Take \(j=q\) and \(t=t_1+T\log n\), and apply
Markov's inequality. Stop the counts at a failure of the top cap and
add its probability.
\end{proof}

A sparse stage with only \(n^{1-c}\) agents cannot build high levels at all:
each level is smaller than the previous one by a factor of order
\(n^{-c}\), and after \(M\) levels nothing is left.

\begin{lemma}[A sparse stage]\label{lem:sparse}
Suppose a stage \((X,j)\) holds at most \(D_{\rm st}\le Cn^{1-c}\) agents, for a
fixed \(c>0\), throughout a guarded interval of polynomial length
\(n^a\), and that agents arrive in it only at level zero. Then after
time \(C'\log n\), where \(C'\) depends on \(a\), \(g\) and \(c\), it
makes no advance for the rest of the interval whp.
If its positive levels are initially empty, this holds
from the start, with probability \(1-n^{-\omega(1)}\).
\end{lemma}
\begin{proof}
Put \(d=D_{\rm st}/(n-1)\), and let \(e_r(t)=\E[N_r(t)\one_{\{t<\tau\}}]\), where
\(\tau\) is the guard failure. Since
\(N_{r-1}(N_{r-1}-1)\le D_{\rm st}N_{r-1}\), Lemma~\ref{lem:lifetime} gives
$
 e_r'\le de_{r-1}-2e_r$, and $e_0\le n ,
$
where stopping only adds nonpositive terms. Integrating successively
from \(e_r(0)\le n\),
\[
 e_M(t)\le ne^{-2t}\sum_{i=0}^{M-1}\frac{(dt)^i}{i!}+n(d/2)^M
 \le ne^{-(2-d)t}+n(d/2)^M .
\]
Advances occur at rate at most \(dN_M\). Integrating the expected rate
from \(C'\log n\) to \(n^a\), the first term is polynomially small for
large \(C'\), and \((d/2)^M=n^{-\Omega(\log\log n)}\). Markov's
inequality bounds the probability of any advance. If the positive
levels start empty, the first term is absent.
\end{proof}

A colour with fewer than half of the agents interacts with other
colours more often than with itself, and every such interaction erases
its progress. Its higher stages therefore die out, and it stops
emitting. This is how minorities, in particular the undecided colour,
are silenced.

\begin{lemma}[A persistent minority stops emitting]\label{lem:minority}
Let \(q\ge3\) and fix \(0<\delta_1<1/2\). Suppose a colour \(X\) has at
most \((1/2-\delta_1)n\) agents throughout a guarded interval of length
\(n^a\). Then, with probability \(1-O(n^{-g})\), within time \(C\log n\),
where \(C\) depends on \(\delta_1\), \(a\) and \(g\), colour \(X\) has
no agents in stages \(3,\dots,q\), and it stays so for the rest of the
interval.
\end{lemma}
\begin{proof}
First wait until the top cap holds; by Lemma~\ref{lem:upper} this takes
\(O(\log n)\) time, and it then holds for the rest of the interval. Let
\(A_2\) count the agents of \(X\) in stages two and above. It grows by
one at a time, in two ways. An advance out of stage one adds an agent
at total rate at most \(\Lambda=2n^{1-2\eta}\), whatever \(A_2\) is; we
call these arrivals \emph{immigrants}. A drag, in which one of its agents
interacts with an agent of stage one, adds an agent at rate at most
\(\beta A_2\), where \(\beta=(1-2\delta_1)n/(n-1)\). Each of its agents
interacts with another colour, and is erased, at rate at least
\(\mu=(1+2\delta_1)n/(n-1)>\beta\). So \(A_2\) is dominated by a linear
birth--death process with immigration rate \(\Lambda\), birth rate
\(\beta\) and death rate \(\mu\).

In this process every initial agent and every immigrant founds its own
family, and the families evolve independently. The families of the at
most \(n\) initial agents all die out within \(C\log n\) with
probability at least \(1-ne^{-(\mu-\beta)C\log n}\), by
Lemma~\ref{lem:birthdeath}(b). The immigrants' families together start
from zero, so at every time they are stochastically dominated by the
stationary law of the process, a negative binomial law with mean
\(\Lambda/(\mu-\beta)\) and generating function
\[
 \left(\frac{1-\beta/\mu}{1-(\beta/\mu)z}\right)^{\Lambda/\beta}.
\]
Evaluating it at a fixed \(1<z<\mu/\beta\), depending only on
\(\delta_1\), gives a tail \(e^{-cD_{\rm st}}\) above a sufficiently
large \(D_{\rm st}=C_{\delta_1}n^{1-2\eta}\).

This tail holds at each fixed time; to cover all times of the
interval, we count barrier crossings. Dominate the immigration
component by a stationary copy \(J\). Its expected number of
upcrossings of the integer barrier \(\lceil D_{\rm st}\rceil\) in time
\(H\) is
\[
 H\bigl(\Lambda+\beta(\lceil D_{\rm st}\rceil-1)\bigr)
       \PP(J=\lceil D_{\rm st}\rceil-1)
 \le H\,\operatorname{poly}(n)e^{-cD_{\rm st}}.
\]
Adding the tail at the start of the interval and the probability that
an initial family survives the first \(C\log n\) time, we get
\(A_2\le D_{\rm st}\) throughout a polynomial horizon, with the stated
error.

So stage \((X,2)\) holds at most \(D_{\rm st}\) agents, all arriving at level
zero, and by Lemma~\ref{lem:sparse} it makes no advance after a further
\(C\log n\). Let \(A_3\) count the agents in stages three and above.
From then on it grows only by drags with agents of stage two, at rate
at most \(2D_{\rm st}A_3/(n-1)=o(A_3)\), while each of its agents is erased at
rate at least \(\mu\). By Lemma~\ref{lem:birthdeath}(b), \(A_3\) is
empty within another \(C\log n\), and it stays empty unless a guard
fails or stage two advances, both already accounted for.
\end{proof}

A predator class that grows by capturing its prey collects all of the
prey, and all undecided agents, in \(O(\log n)\) time. If the predator
is a fresh colour, it cannot emit during this time, so the collection
finishes before anything new appears. This is used for every handover
of the clock, in the reset cascade, and when two classes of the
engine remain.

\begin{theorem}[Collection before release]\label{thm:collection}
Let the class \(Y\) be a predator of the class \(X\)
(Definition~\ref{def:interface}), and write \(N_X\) for the number of
agents in \(X\). Let \(\tau\) be a stopping time, for example the first
emission of \(Y\) or the first failure of a guard, and assume until
\(\tau\):
\begin{enumerate}[label=(\alph*)]
\item every agent is in \(X\), \(Y\) or the undecided colour \(B\), and
 \(N_B\le0.15n\);
\item \(N_Y\ge1\) never decreases and grows at rate at least
 \(N_YN_X/(n-1)\);
\item each \(X\)-agent leaves \(X\) at rate at least \(2N_Y/(n-1)\), and
 agents enter \(X\) at rate at most \(2N_BN_X/(n-1)\);
\item undecided agents are created only in interactions between \(X\)
 and \(Y\), and each leaves \(B\) at rate at least \(1.7\).
\end{enumerate}
Then, with probability \(1-O(n^{-g})\), within time
\(B_{\rm col}\log n\), where \(B_{\rm col}=6(g+2)\), either \(\tau\)
occurs or \(X\) and \(B\) are empty.

Suppose moreover that \(Y\) is a single colour whose initial agents are
all in stage one, at any levels, that all later arrivals enter at
\(\entry Y\), and that
\begin{equation}\label{eq:qcol}
 \eta(q-1)\ge 2+2B_{\rm col}+g.
\end{equation}
Then, with probability \(1-O(n^{-g})\), unless another hypothesis
fails first, \(X\) and \(B\) are empty within time
\(B_{\rm col}\log n\), and \(Y\) does not emit before then. In
particular, collection finishes before \(Y\) first emits; this needs
no top cap on stage one of \(Y\).

\end{theorem}
\begin{proof}
The predator first grows to a constant fraction, then the prey dies
out, then the undecided agents adopt. While \(N_X\ge n/2\), \(N_Y\)
grows at rate at least \(N_Y/2\); if \(N_X<n/2\), then (a) already gives
\(N_Y>0.35n\). So, by Lemma~\ref{lem:birthdeath}(a) with
\(\lambda=\tfrac12\), \(N_Y\ge0.35n\) within \(2(g+2)\log n\), or
\(\tau\) occurs. From then on each \(X\)-agent leaves at rate at least
\(0.7n/(n-1)\), and agents enter \(X\) at rate at most
\(0.3nN_X/(n-1)\). By Lemma~\ref{lem:birthdeath}(b), \(X\) is empty
within \(2.5(g+1)\log n\), or \(\tau\) occurs. After that no undecided
agents are created, and by the clearance case of
Lemma~\ref{lem:birthdeath}(b) the existing ones leave within
\((g+1)\log n\), or \(\tau\) occurs. The three times add up to less
than \(B_{\rm col}\log n\).

For the second part, we show that \(Y\) cannot emit before the
deadline, so the first part applies with \(\tau\) the first
\(Y\)-emission. Stage one of \(Y\) may start at arbitrary levels, so
we use caps only on stages \(2,\ldots,q\). These start empty and
receive agents only at level zero, so the stagewise time-zero case of
Lemma~\ref{lem:upper} gives their top caps, with failure
\(n^{-\omega(1)}\) over the collection interval.

Let \(F_j\) count \(Y\)-agents in stages at least \(j\). For
\(j\ge3\), let \(R_j\) count the increments of \(F_j\), and set
\(R_2=n\), so that \(F_2\le R_2\) always and \(R_j(0)=F_j(0)=0\) for
\(j\ge3\). An advance increasing \(F_j\) has rate at most
\(b_nF_{j-1}\), since stage \(j-1\ge2\) is capped; a drag increasing
\(F_j\) has rate at most \(2F_j\); nothing else increases \(F_j\). Stop
at the first failure of these caps or another hypothesis, or at the
first \(Y\)-emission. The recurrence in the proof of
Lemma~\ref{lem:delay}, now starting at stage two, gives
\[
 (\E R_j)'\le b_n\E R_{j-1}+2\E R_j,\qquad
 \E R_q(t)\le ne^{2t}\frac{(b_nt)^{q-2}}{(q-2)!}.
\]
By Markov's inequality at \(t=B_{\rm col}\log n\), some agent reaches
stage \(q\) before the stop with probability at most
\(n^{1+2B_{\rm col}-\eta(q-2)+o(1)}\), and by \eqref{eq:qcol} and
\(\eta\le0.28\),
\[
 1+2B_{\rm col}-\eta(q-2)\le -1-g+\eta\le -g-0.72 .
\]
An emission needs an earlier arrival at stage \(q\). So, with
probability \(1-O(n^{-g})\), including cap failures, \(Y\) does not
emit before the deadline unless another hypothesis has failed, and
the first part, applied with \(\tau\) the first \(Y\)-emission or
the first failure of another hypothesis, concludes the proof.
\end{proof}


\section{The split-capture engine}\label{sec:engine}
To recover from an arbitrary configuration, a protocol must get rid of
competing colours: several colours may be present, each acting as if it
were the current one. The engine does this. It acts on three classes of
colours \(S,O,G\) and the undecided colour \(B\), and from every
configuration it leaves a single class within \(O(\log n)\) time. In the
clock (Section~\ref{sec:clock}), \(S\) consists of the red reset
colour and the hours, and \(O\) and \(G\) are the orange and green reset
colours. In the silent ranking protocol (Section~\ref{sec:ranking}),
\(S\) consists of red and the rank states. Once a single class is left,
a short reset cascade restarts the protocol cleanly.

The classes play rock--paper--scissors with \emph{split capture}. Which
class wins an interaction is fixed, but the outcome for the prey depends
on who initiates. If the predator initiates, the prey joins the
predator's class. If the prey initiates, it becomes undecided, and
undecided agents adopt the class of whoever they interact with. The
orientation of the interaction thus serves as a free random bit: the
engine needs no coins, no leader, and no states besides \(B\), and it
treats the three classes symmetrically. Its mean dynamics has a
repelling balanced point, so one class dies out.

Most of the section turns this into an \(O(\log n)\) bound for the
finite random process. Section~\ref{sec:activation} shows that the
undecided agents stay below \(0.15n\) and stop emitting. Far from the
balanced point, a logarithmic potential decreases at a constant rate
(Lemma~\ref{lem:logdrift}). Near it, this drift is too weak, and the
escape lemma of Section~\ref{sec:tools} shows that random fluctuations
push the configuration away (Lemma~\ref{lem:escape}). Combining the two
potentials gives the extinction of a class
(Proposition~\ref{prop:engine}), and with two classes left the predator
eats the prey (Corollary~\ref{lem:two}).

Index \(S,O,G\) by \(i\in\mathbb Z/3\), where \(i+1\) is the predator of
\(i\), and write \(N_i\) for the number of agents in class \(i\). To
keep formulas short, in this section \(B\) also denotes the number of
undecided agents. Let
\[
 A=N_0+N_1+N_2,\qquad s=\frac An,\qquad x_i=\frac{N_i}A\ (A>0),
\]
\[
 P=N_0N_1+N_1N_2+N_2N_0 .
\]
Without emissions, the engine has the following events.
\begin{center}
\begin{tabular}{lll}
\toprule
Event & Rate \(\times(n-1)\) & Count change\\
\midrule
Predator \(i+1\) initiates & \(N_iN_{i+1}\) &
 \(N_i-1,\ N_{i+1}+1\)\\
Prey \(i\) initiates & \(N_iN_{i+1}\) &
 \(N_i-1,\ B+1\)\\
\(B\) interacts with class \(j\) & \(2BN_j\) & \(B-1,\ N_j+1\)\\
\bottomrule
\end{tabular}
\end{center}
So class \(i\) gains from its prey, loses twice to its predator (by
capture and by indecision), and gains by adoption:
\begin{equation}\label{eq:macro}
 (n-1)\cL N_i=N_i(N_{i-1}+2B-2N_{i+1}),\qquad
 (n-1)\cL A=-P+2BA.
\end{equation}
In an application, the classes also receive emissions
(Definition~\ref{def:interface}). An emission from a class into its
predator preserves \(A\), and an emission from \(B\) into \(S\)
increases \(A\). All other rules preserve \(N_0,N_1,N_2\) and \(B\).
Without emissions a configuration with only undecided agents would
stay so forever; the emission from \(B\) into \(S\) is what lets it
restart.

\subsection{Activation and suppression of the undecided colour}\label{sec:activation}

Before analysing the competition between classes, we show that the
undecided colour settles into a harmless state. All later arguments
need three things: at least one agent in a class; at most \(0.15n\)
undecided agents, so that \(A\ge0.85n\) (used in
Lemmas~\ref{lem:logdrift} and~\ref{lem:escape} and in
Theorem~\ref{thm:collection}); and no emissions from \(B\), which
would otherwise keep feeding agents into \(S\) and spoil the
emission-free analysis. Lemma~\ref{lem:active} provides all three.

The reason is a simple balance. Undecided agents are created at rate
\(P/(n-1)\le A^2/(3(n-1))\) and adopt at rate \(2BA/(n-1)\). Creation
beats adoption only if \(B<A/6\), that is, \(B<n/7\), so \(B\) is pushed
below \(n/7\); we only need the cruder bound \(0.15n\). Since \(B\) is
then a minority, Lemma~\ref{lem:minority} stops it from emitting.

\begin{lemma}[Active mass and eventual silence of \(B\)]\label{lem:active}
From every configuration, an agent of \(S\), \(O\) or \(G\) appears
within \(C\log n\) with probability \(1-O(n^{-g})\), and from then on
at least one such agent remains. Within a further \(C\log n\),
\(B\le0.15n\), and this bound persists throughout a prescribed
polynomial horizon with probability \(1-O(n^{-g})\). After a further
\(C\log n\), \(B\) has no agents above stage two and makes no emissions
in that horizon.
\end{lemma}
\begin{proof}
If all agents are in \(B\), Lemma~\ref{lem:completion} makes \(B\) emit
into \(S\). The last agent of \(S\cup O\cup G\) is never lost: a prey
becomes undecided only by interacting with its predator, which stays.

\emph{Growth of \(A\).} While \(A<0.55n\), we have \(B>0.45n\), so
\(A\) grows by one at rate at least \(0.9A\). It drops by one at rate
\(P/(n-1)\le A^2/(3(n-1))\le0.19A\) for large \(n\). For \(A\ge2\),
\[
 \cL(1/A)\le-\frac{0.9}{A+1}+\frac{0.19}{A-1}\le-\frac{0.22}{A},
\]
and at \(A=1\) the bound is stronger, since \(A\) cannot drop.
Emissions from \(B\) only decrease \(1/A\). Freeze \(1/A\) at zero once
\(A\ge0.55n\). Then \(\E[1/A]\le e^{-0.22t}\), and Markov's inequality
gives \(\PP(A\text{ has not reached }0.55n\text{ by }t)\le ne^{-0.22t}\).
So \(C\log n\) time suffices.

\emph{Reduction and confinement of \(B\).} Now \(B\le0.45n\). While
\(0.145n\le B\le0.5n\), let \(p_+,p_-\) be the probabilities that one
interaction raises or lowers \(B\). Since \(P\le A^2/3\), the event
table, together with any emission from \(B\), gives
\[
 \frac{p_+}{p_-}\le\frac A{6B}\le\frac{0.855}{0.870}<0.99,\qquad
 p_--p_+\ge\frac{A(7B-n)}{3n(n-1)}>0.002
\]
for large \(n\). So \(B\) has drift at most \(-0.002n\), jumps of size
one and squared-jump rate at most \(n\). Lemma~\ref{lem:freedman}
shows that \(B\) reaches \(0.145n\) or \(0.5n\) within \(O(1)\) time,
with probability \(1-e^{-cn}\). Since \(p_+/p_-<0.99\), the
gambler's-ruin estimate makes \(0.5n\) the first of the two with
probability at most \(0.99^{0.05n-O(1)}\). After \(B\) reaches
\(0.145n\), each climb back to \(0.15n\) has probability at most
\(0.99^{0.005n-O(1)}\). A union bound over the polynomially many
attempts in the horizon keeps \(B\le0.15n\).

\emph{Silence.} Lemma~\ref{lem:minority} with \(\delta_1=0.35\) removes
all \(B\)-agents above stage two within a further \(C\log n\).
\end{proof}

\subsection{A logarithmic potential}
We now show that one class dies out. The plan is to find a quantity
that is bounded while all three classes are present, drops by about
\(\log n\) when a class dies, and decreases on average; the drift
deadline lemma then bounds the extinction time. From now on we consider
the engine without emissions. This is the case in which it is used:
recovery applies it only after all emissions have stopped
(Proposition~\ref{prop:reduction}). Let
\[
 u=x-(1/3,1/3,1/3),\quad V=|u|^2,\qquad
 \Psi_*=\tfrac13\sum_i\Phi(N_i)-\log A .
\]
Here \(V\) measures how far the class sizes are from equal, and
\(\Psi_*\) is the logarithm of the geometric mean of the class sizes
relative to their total, with \(\Phi\) in place of \(\log\) so that it
stays finite when a class dies (Lemma~\ref{lem:phi}). It is a
finite-population version of the log-product potential used for
rock--paper--scissors dynamics \cite{Hofbauer,DudekKosowski}. It is
largest at the centre and falls to about \(-\log n\) when a class dies.
Its drift is negative, of order \(AV/n\). This is a constant away from
the centre, but only \(O(1/n)\) near it, which is why
Section~\ref{sec:centre} is needed.

\begin{lemma}[Logarithmic class potential]\label{lem:logdrift}
If all three classes are nonempty and \(B\le0.15n\), then
\begin{equation}\label{eq:psistardrift}
 (n-1)\cL\Psi_*\le-\frac A2 V+1 .
\end{equation}
The jumps and the squared-jump rate of \(\Psi_*\) are uniformly bounded.
\end{lemma}
\begin{proof}
Lemma~\ref{lem:phi}(a) and \eqref{eq:macro} give
\((n-1)\cL\bigl(\tfrac13\sum_i\Phi(N_i)\bigr)\le2B-A/3\).
Using \(-\log(1-z)\le z+z^2\) for \(z=1/A\) and
\(-\log(1+z)\le-z+z^2/2\), the term \(-\log A\) contributes at most
\(P/A-2B+P/A^2+B/A\). Since \(P/A^2=1/3-V/2\), the sum is
\(-AV/2+P/A^2+B/A\), and \(P/A^2+B/A\le1/3+0.15/0.85<1\). This also
covers a transition that kills a class. Each nonempty \(N_i\) changes at
rate \(O(N_i)\), so Lemma~\ref{lem:phi} bounds the squared-jump rate
of \(\Phi(N_i)\). Since \(A\ge0.85n\), \(\log A\) has jumps \(O(1/n)\).
\end{proof}

\subsection{Escape from the centre}\label{sec:centre}
Lemma~\ref{lem:logdrift} handles configurations away from the centre:
there \(\Psi_*\) decreases at a constant rate. What is left is the
region near the centre, where the class sizes are almost equal and the
drift of \(\Psi_*\) is only \(O(1/n)\), too weak on its own. There we use
\(G=\log(V+\kappa/n)\) instead. Two effects make \(G\) grow at a
constant rate: single captures create imbalance even at the exact
centre, and the linear part \((s/3)V\) of the mean dynamics amplifies
it. Lemma~\ref{lem:scalarescape} turns this into a constant lower bound
on \(\cL G\). Section~\ref{sec:extinction} then combines the two
potentials.

\begin{lemma}[Escape from nearly equal class sizes]\label{lem:escape}
Suppose all classes are nonempty and \(B\le0.15n\). There are fixed
\(\kappa\ge1\), \(c_0,c_G>0\) and \(C_G<\infty\) such that
\(G=\log(V+\kappa/n)\) satisfies
\[
 \cL G\ge c_G\quad\hbox{if }V\le c_0^2,\qquad
 |\cL G|\le C_G\quad\hbox{everywhere}.
\]
Also \(|\Delta G|=O(n^{-1/2})\) and \(\Gammaf G=O(1)\).
\end{lemma}
\begin{proof}
Write \(p=P/A^2=1/3-V/2\). The event table gives
\begin{equation}\label{eq:exactx}
 \cL x_i=\frac A{n-1}x_i(x_{i-1}-2x_{i+1}+p)
       +\frac A{(n-1)(A-1)}x_i(p-x_{i+1}).
\end{equation}
Adoptions cancel exactly. Expanding at \(x_i=1/3\), the linear term is
\(s(u_{i-1}-2u_{i+1})/3\), and \(\sum_iu_i=0\) gives
\begin{equation}\label{eq:radial}
 2u\cdot\cL u=\frac{s}{3}V+O(V^{3/2}+V/n).
\end{equation}
The denominators are bounded because \(A\ge0.85n\). Every jump of \(u\)
has size \(O(1/n)\), and the total rate is at most \(n\). Captures alone
give \(\Gammaf u\ge2p/(n-1)\ge1/(2n)\) near the centre. So, while
\(V<c_0^2\) for a small fixed \(c_0\), Corollary~\ref{cor:vectorescape}
applies with \(a=s/6\ge0.14\) and \(c=1/2\), and
Lemma~\ref{lem:scalarescape} gives \(\cL G\ge c_G\).

For the global bound, \eqref{eq:exactx} gives \(|\cL u|\le C|u|\), hence
\(|\cL V|\le C(V+1/n)\) and \(\Gammaf V\le C(V/n+n^{-3})\) on the whole
simplex. With \(w=V+\kappa/n\) and \(|\log(1+z)-z|\le z^2\) for
\(|z|\le1/2\), this gives \(|\cL G|=O(1)\). Finally
\(\Gammaf G\le4\Gammaf V/w^2=O(1)\), and \(|\Delta V|/w=O(n^{-1/2})\)
bounds the jumps.
\end{proof}

\subsection{Extinction of a class}\label{sec:extinction}
We now have a decreasing potential for each region: \(\Psi_*\) away
from the centre (Lemma~\ref{lem:logdrift}) and \(-G\) near it
(Lemma~\ref{lem:escape}). It remains to join them into one potential
that decreases at a constant rate everywhere. Adding a small multiple
of \(-G\) to \(\Psi_*\) does this, since \(G\) changes at a bounded
rate everywhere. The combination has range \(O(\log n)\), so the drift
deadline lemma gives the extinction time. Once a class has died, two
classes remain, and 
Corollary~\ref{lem:two} finishes.

\begin{proposition}[Source-free extinction]\label{prop:engine}
Starting with three active classes and \(B\le0.15n\), the
source-free engine loses a class within \(C_E(g)\log n\), or its
\(B\)-guard fails, with failure \(O(n^{-g})\). Equivalently, if
\(\tau_{\rm ext}\) is the extinction time and \(\sigma_B\) the first
guard failure, then
\[
 \PP\{\tau_{\rm ext}>C_E(g)\log n,\ \sigma_B>C_E(g)\log n\}
       =O(n^{-g}).
\]
\end{proposition}

\begin{proof}
Let \(\epsilon_0=c_0^2/(5C_G)\) and \(Z=\Psi_*-\epsilon_0G\). By
\eqref{eq:psistardrift}, \(\cL\Psi_*\le-0.42V+1/(n-1)\). On
\(V\le c_0^2\), Lemma~\ref{lem:escape} gives
\(\cL Z\le1/(n-1)-\epsilon_0c_G\). Elsewhere
\(\cL Z\le-0.42c_0^2+\epsilon_0C_G+1/(n-1)\le-0.22c_0^2+1/(n-1)\). For
large \(n\) both are at most a fixed \(-c<0\).

While all classes are nonempty, \(1-\log n\le\Psi_*\le1\) and
\(-\log n\le G\le0\), so \(Z\) has range \(O(\log n)\). By
Lemmas~\ref{lem:logdrift} and~\ref{lem:escape}, \(Z\) has bounded jumps
and squared-jump rate. Lemma~\ref{lem:freedman}, stopped when a class
dies or \(B\) exceeds \(0.15n\), proves the claim.
\end{proof}

The engine is a cyclic-dominance model in which a predator either
replaces its prey or removes it, leaving an empty site that is later
refilled \cite{Szczesny}; undecided agents play the empty sites. Its
large-population limit is a replicator equation with payoffs \(+1,-2\)
and a repelling balanced point \cite{Hofbauer}. Such limits do not
bound the time for a finite population, especially from exact balance,
where the limit never moves; Proposition~\ref{prop:engine} does.

With two classes left, the predator class collects its prey, as in
Theorem~\ref{thm:collection}.

\begin{corollary}[Two-class collection]\label{lem:two}
Suppose only classes $i$ and $i+1$ are nonempty and $B\le0.15n$.
Let $\tau$ be the first emission of class $i+1$ or of $B$, or the first
failure of the $B$ bound. With failure $O(n^{-g})$, class $i$ and $B$
are empty within $B_{\rm col}\log n$, or $\tau$ occurs first.
\end{corollary}
\begin{proof}
Before $\tau$, class $i+2$ is absent, class $i+1$ never decreases
and captures $i$ at rate at least $N_iN_{i+1}/(n-1)$.
A prey agent leaves at rate at least $2N_{i+1}/(n-1)$, while undecided
adoption is its only source. Undecided agents are created only
by these two classes and adopt at rate $2A/(n-1)\ge1.7$.
These are the hypotheses of Theorem~\ref{thm:collection};
emissions from $i$ to $i+1$ only help.
\end{proof}


\section{The leaderless phase clock}\label{sec:clock}

Having established how a single buffer fills and empties
(Section~\ref{sec:buffer}) and that split capture removes all but one
class in \(O(\log n)\) time once no buffer emits
(Section~\ref{sec:engine}), we now combine the two into a leaderless
phase clock. From an arbitrary configuration, recovery first removes
progress inherited from the initial configuration, so that nothing
emits and split capture applies, and then restarts the clock cleanly.

The clock consists of \(k\ge5\) hours. Each hour is a separate buffer
of its own colour, and the hours are linked in a cycle: when an hour
emits, its output is the first agent of the next hour. In normal
operation only two consecutive hours are present. The later hour
captures the earlier one, and once it holds every agent it emits the
next hour. Every hour thus gives all agents a common interval of
\(\Theta(\log n)\) time, and this is enough for applications. We use
\(k=5\) hours to run the rounds of leader election, and \(k=7\) to
separate the sampling, amplification, cancellation and broadcasting
steps of adaptive majority.

Most importantly, the clock recovers from every configuration: it is loosely stabilising.
An arbitrary start may contain hours in any
arrangement, for example two hours that are not consecutive. Such a
configuration would never tick correctly, so the clock resets. When two
non-consecutive hours interact, both agents turn red. Three additional
buffers, the reset colours \(R\), \(O\) and \(G\) (respectively, \emph{red}, \emph{orange} and \emph{green}), together with the
undecided colour \(B\), then lead through orange and green to a fresh
start at hour \(H_0\). No leader is needed for any of this: every agent
runs the same rules.

Section~\ref{sec:cleancycle} shows that the clean cycle repeats for
polynomial time and that every hour gives all agents a long common
working interval. Section~\ref{sec:recovery} proves recovery from every
configuration within \(O(\log n)\) time. Section~\ref{sec:size} shows
that a polynomial approximation of \(n\) suffices, and
Section~\ref{sec:availability} turns recovery and holding into a
long-run availability bound. As for the buffer, \(M\) is the only
parameter that depends on \(n\).

\subsection{Definition}

The transition rules governing the clock are as follows.

\begin{definition}[Phase clock]\label{def:phaseclock}

Fix $k\ge5$ and $q\ge3$. Use $M$ from \eqref{eq:Mchoice}
when $n$ is known, or from \eqref{eq:approxM} under the shared
size assumption $N^a\le n\le N^b$, and put $L=M+1$.

There are \(k+4\) colours, each a copy of the buffer:
\[
 H_0,\ldots,H_{k-1},\quad R,\ O,\ G,\ B.
\]
Their emissions go to
\(H_a^+=\entry{H_{a+1}}\) (indices modulo \(k\)),
\(R^+=\entry O\), \(O^+=\entry G\), \(G^+=\entry{H_0}\) and
\(B^+=\entry R\).
The classes of Section~\ref{sec:engine} are
\[
 S=\{R,H_0,\ldots,H_{k-1}\},\ \ O,\ G ,
\]
with \(O\) the predator of \(S\), \(G\) of \(O\), and \(S\) of \(G\);
\(B\) is the undecided colour. Among hours, \(H_{a+1}\) is the
predator of \(H_a\). These are the predators of
Definition~\ref{def:interface}(I3).

Two agents of the same colour use Definition~\ref{def:kernel}. Two
agents of different colours use the following rules, followed by
erasure (I2) for both:
\begin{enumerate}[label=(C\arabic*)]
\item Two hours: the later of two consecutive hours captures the
 earlier, in either orientation. Two non-consecutive hours both
 become red (an \emph{alarm}).
\item Red and an hour: the hour becomes red.
\item Two different classes: if the predator initiates, the prey
 takes the predator's colour; if the prey initiates, the prey becomes
 \(B\). The predator keeps its colour.
\item \(B\) and an agent of a class: \(B\) adopts that agent's colour,
 in either orientation.
\end{enumerate}
\end{definition}
The four cases cover every pair of different colours, and every agent
is in \(S\), \(O\), \(G\) or \(B\). Rule (C3) is the split capture of
Section~\ref{sec:engine}: the orientation of the interaction decides
between capture and indecision.
Hour changes and alarms stay inside \(S\) and do not change the
engine counts. Emissions \(R\to O\), \(O\to G\) and \(G\to H_0\) go from
a class into its predator, and \(B\to R\) goes from \(B\) into \(S\),
as assumed in Section~\ref{sec:engine}. The protocol has
\((k+4)qL=O(\log \log n)\) states.

\subsection{The clean cycle}\label{sec:cleancycle}

We first analyse the clock when it is already running correctly, and
recovery from arbitrary configurations comes in
Section~\ref{sec:recovery}. Correct operation is measured from a
handover: the moment a new hour has just appeared and the previous hour
still holds the other agents.

\begin{definition}[Fresh clean entry]\label{def:clean}
A configuration is a \emph{fresh clean entry into} \(H_{a+1}\) if all
agents are in \(H_a\cup H_{a+1}\), \(H_{a+1}\) is nonempty, and every
\(H_{a+1}\)-agent is at its entry state \(\entry{H_{a+1}}\). The
\(H_a\)-agents may be in any stages and levels.
\end{definition}

Freshness is required only of the incoming hour. From a fresh clean
entry into \(H_{a+1}\), this hour captures all of \(H_a\) before it can
emit (Theorem~\ref{thm:collection}), and its first emission is a fresh
clean entry into \(H_{a+2}\). Repeating this gives correct ticking for
polynomial time. We therefore measure time from handovers: the given
fresh clean entry is at time \(T_0\), and each later handover is the
first appearance of the next hour, created by the first emission of the
current one. A configuration that again satisfies
Definition~\ref{def:clean} within the same hour is not a new handover.
Correct ticking alone is not enough for applications, which need every
agent to stay in the same hour long enough to finish a computation.
The next theorem gives both. For an hour length \(c\) chosen by the
application, a large enough \(q\) delays the next emission until every
agent has been in the current hour for time \(c\log n\), and the
emission still comes within \(O(\log n)\) time and is again a fresh
clean entry.

\begin{theorem}[Clean cycle]\label{thm:clean}\label{lem:workinginterval}
Fix \(c\ge0\) and \(d>0\), let \(B_{\rm col}\) be the collection
constant of Theorem~\ref{thm:collection} for confidence exponent \(d\),
and suppose
\begin{equation}\label{eq:qclean}
 \eta(q-1)\ge 2+2(B_{\rm col}+c+1)+d .
\end{equation}
Put \(C_{\rm ph}=B_{\rm col}+C_{\rm up}\). From a fresh clean entry into
\(H_i\) at time \(T_i\), with probability \(1-O(n^{-d})\):
\begin{enumerate}[label=(\roman*)]
\item \(H_{i-1}\) is empty by \(T_i+B_{\rm col}\log n\);
\item \(H_{i+1}\) first appears after \(T_i+(B_{\rm col}+c+1)\log n\)
 and before \(T_i+C_{\rm ph}\log n\), as a fresh clean entry;
\item until then only \(H_{i-1}\) and \(H_i\) are present, and no alarm
 occurs.
\end{enumerate}
In particular, all agents are in \(H_i\) throughout an interval of
length \(c\log n\). If \(d\ge g+h+1\), these properties hold at every
handover during time \(n^h\) with probability \(1-O(n^{-g})\).
\end{theorem}
\begin{proof}
Before the first emission of \(H_i\), no other colour can appear.
Captures by (C1) happen in every stage, so \(H_i\) grows at rate
\(2N_{H_{i-1}}N_{H_i}/(n-1)\), never loses agents, and every captured
agent enters at its entry state; emissions of \(H_{i-1}\) only add more
entry states of \(H_i\). So Theorem~\ref{thm:collection} applies with
\(X=H_{i-1}\), \(Y=H_i\) and no undecided agents; condition
\eqref{eq:qcol} for exponent \(d\) follows from \eqref{eq:qclean}. This
gives (i). The fresh-delay part concerns only \(H_i\), so the stages
and levels of \(H_{i-1}\) do not matter.

Put \(T=B_{\rm col}+c+1\). By Lemma~\ref{lem:delay}, an agent of \(H_i\)
reaches stage \(q\) before \(T_i+T\log n\) with probability at most
\(n^{1+2T-\eta(q-1)+o(1)}=O(n^{-d-1})\) by \eqref{eq:qclean}, so
\(H_i\) does not emit before then. Once \(H_{i-1}\) is empty, only
\(H_i\) is present, and Lemma~\ref{lem:completion} gives the first
emission of \(H_i\) within a further \(C_{\rm up}\log n\): a single
agent at the entry state of \(H_{i+1}\), which is a fresh clean entry.
Before this emission no colour other than \(H_{i-1}\) and \(H_i\)
exists, so no alarm occurs. This proves (ii) and (iii).

For the last claim, apply this at the first appearances of successive
hours; each is a stopping time, so the bound holds given the past.
Before the first failure, each hour lasts at least
\(B_{\rm col}\log n\), so at most
\(1+\lceil n^h/(B_{\rm col}\log n)\rceil\) handovers occur within time
\(n^h\), and a union bound gives failure \(O(n^{h-d})=O(n^{-g})\).
\end{proof}

\subsection{Recovery from arbitrary configurations}\label{sec:recovery}

An arbitrary initial configuration may contain any buffer contents, for
example many agents about to emit, several hours at once, or a mixture
of hours and reset colours. Recovery is not a separate mode of the
protocol, and no agent detects that something is wrong: every agent
always runs the rules of Definition~\ref{def:phaseclock}, and the
following steps describe what these rules do from a bad start. The only
explicit reaction to an error is the alarm of rule (C1); all other
inconsistencies are removed by the engine of Section~\ref{sec:engine}.

The analysis proceeds as follows. After $O(\log n)$ time, the top
cap and the bounds on $B$ hold. Tag all stage-one buffer agents fresh
and all higher-stage buffer agents old, exactly as in
Section~\ref{sec:collection}.
In a sufficiently long protected window, fresh-tagged progress cannot
reach the last stage. Weighted old-agent potentials remove inherited
emission sources or leave a two-class collection problem. Once no old
agents remain, the source-free engine applies; its extinction and
collection steps leave one active class. A reset cascade or the hour
check then produces a fresh clean entry.

\subsubsection{Preparation and old agents}
Fix a local error exponent \(d>0\) and a polynomial horizon. By
Lemmas~\ref{lem:upper} and~\ref{lem:active}, there is
\(t_0=C_0\log n\) such that, with probability \(1-O(n^{-d})\),
throughout the horizon after \(t_0\) the top cap holds, \(A\ge1\),
\(B\le0.15n\), and \(B\) makes no emissions.

Apply the old/fresh tagging of Section~\ref{sec:collection} at
\(t_0\) to every colour. For a constant \(B_*\), choose \(q\) so that
\begin{equation}\label{eq:window}
 \eta(q-1)\ge2+2B_*+d.
\end{equation}
Lemma~\ref{lem:delay}, with a union bound over the fixed number
of colours, makes a fresh stage-\(q\) arrival during
\(W=[t_0,t_0+B_*\log n]\) have probability \(O(n^{-d})\).
We stop the following arguments at the \emph{first} such arrival
or preparation failure. In particular, while this stop has
not occurred, a colour with no old agent has no terminal
emission rate. A colour once absent has no old agent on any
later reappearance.

An old label is erased at every interaction with another colour (I2),
and it is copied only when an old agent drags a fresh agent of its
colour by (K4). So the old agents of a minority class die out.
\begin{lemma}[Old agents]\label{lem:old}
Let \(M_i\) be the number of old agents in class \(i\). If \(M_i=0\),
it stays zero. While \(M_i\ge1\),
\begin{equation}\label{eq:old}
 \cL\Phi(M_i)\le\frac{2(2N_i-n-M_i)}{n-1}.
\end{equation}
\end{lemma}
\begin{proof}
For a colour \(X\) in class \(i\), each old agent is erased at rate
\(2(n-N_X)/(n-1)\). New old agents arise only by (K4), when an old
agent drags a fresh agent of the same colour, at total rate at most
\(2M_X(N_X-M_X)/(n-1)\). An emission into another colour produces a
fresh agent. Summing over \(X\), and using
\(\sum_XM_X(N_X-M_X)\le M_i(N_i-M_i)\) and
\(\sum_XM_X(n-N_X)\ge M_i(n-N_i)\),
\[
 \cL M_i\le\frac{2M_i(2N_i-n-M_i)}{n-1}.
\]
Lemma~\ref{lem:phi}(a) gives \eqref{eq:old}.
No rule creates an old agent without an old agent of the same colour,
so \(M_i=0\) is absorbing.
\end{proof}
Lemmas~\ref{lem:old}--\ref{lem:cascade} use only the engine and the
reset colours. Section~\ref{sec:ranking} reuses them with the rank
states in place of the hours. Rank states are plain, so they are
never old.

\subsubsection{Removing all emissions}
Inside \(W\), the protocol reaches a configuration with a single class.
Classes with old agents are removed one at a time using weighted
potentials. Then Proposition~\ref{prop:engine} and 
Corollary~\ref{lem:two} finish.

\begin{proposition}[One class]\label{prop:reduction}
For every sufficiently large fixed \(B_*\), with probability
\(1-O(n^{-d})\), there is a time
\(\sigma\le t_0+C_{\rm red}(d)\log n\), with \(C_{\rm red}\le B_*\), at
which all agents of \(S\cup O\cup G\) belong to one class.
\end{proposition}
\begin{proof}
Call a class old if \(M_i\ge1\). The number of old classes never
increases. All arguments are stopped as above.

\emph{Three old classes.} By \eqref{eq:old} and \(A\le n\), \(\sum_i\Phi(M_i)\) has drift at most
\(2(2A-3n)/(n-1)\le-2\). It has range \(O(\log n)\), bounded jumps and
bounded squared-jump rate, so Lemma~\ref{lem:freedman} removes an old
class within \(C(d)\log n\).

\emph{Two old classes \(i,i+1\).} Class \(i-1\) does not emit, so
emissions can only decrease \(N_i\). Let
\[
 P_2=\Phi(M_i)+\tfrac32\Phi(M_{i+1})+\Phi(N_i).
\]
By \eqref{eq:macro} and \eqref{eq:old}, dropping the favourable terms
with \(M_i\) and \(M_{i+1}\),
\begin{align*}
 (n-1)\cL P_2
 &\le2(2N_i-n)+3(2N_{i+1}-n)+N_{i-1}+2B-2N_{i+1}\\
 &=-n-3N_{i-1}-2B\le-n.
\end{align*}
The phase ends when one of the two classes has no old agent.

\emph{One old class \(i\).} If \(N_{i-1}=0\), go to the two-class case
below. Otherwise let
\[
 P_1=\Phi(M_i)+\tfrac32\Phi(N_{i-1})+\tfrac34\Phi(N_i).
\]
Neither \(N_{i-1}\) nor \(N_i\) receives emissions, because their
source classes are not old. Thus
\begin{align*}
 (n-1)\cL P_1
 &\le N_i+\tfrac34N_{i-1}+\tfrac92B-2n\\
 &\le-n+\tfrac72B\le-0.475n .
\end{align*}
The phase ends when \(M_i=0\) or \(N_{i-1}=0\). In the second case class
\(i-1\) stays empty, since the class \(i+1\) that emits into it is not
old. If two classes remain, 
Corollary~\ref{lem:two} removes class \(i\) and
\(B\) within \(B_{\rm col}\log n\).

\emph{No old agents remain.} Now nothing emits until the stop, so the engine
of Section~\ref{sec:engine} applies without emissions. This is why all
old agents had to go first: if emissions into a class were still
possible, even at a small rate, the class could reappear after dying
out. If three classes remain, Proposition~\ref{prop:engine} makes one
die out, and it cannot reappear in \(W\). 
Corollary~\ref{lem:two} resolves
two remaining classes.

In both weighted potentials, each nonempty count changes at rate
\(O(\text{that count})\): no emission adds to it, and emissions out of
it only remove agents. So, by Lemma~\ref{lem:phi}, their squared-jump
rates are bounded, also at counts one and two, and
Lemma~\ref{lem:freedman} gives the deadlines. There are at most three
old-class phases, one extinction phase and one two-class phase. Take
\(C_{\rm red}=3C(d)+C_E(d)+B_{\rm col}\), enlarging the constants if
needed, and \(B_*\ge C_{\rm red}\).
\end{proof}

\subsubsection{The reset cascade}
The reset cascade passes the whole population through red, orange,
green and \(H_0\). Red takes over its class and emits a single orange
agent. Orange, the predator of \(S\), captures all red agents and hours
before it can emit, and then emits a single green agent. Green captures
all orange agents in the same way and emits a single \(H_0\)-agent,
which captures all green agents and finally emits \(H_1\). Each new
colour starts from one fresh agent and absorbs the previous one, so
Theorem~\ref{thm:collection} applies at every step and the leftover
buffer contents of the bad start are erased. The last step is a fresh
clean entry.
\begin{lemma}[From one class to a fresh start]\label{lem:cascade}
Suppose the preparation holds and all agents of \(S\cup O\cup G\) are in
one class. If this class is \(O\), \(G\), or \(S\) with at least one
red agent, a fresh clean entry is reached within
\(C_{\rm cas}\log n\), with probability \(1-O(n^{-d})\). This does not
need the window \(W\).
\end{lemma}
\begin{proof}
Until a new class is emitted, no undecided agent is created, and each
undecided agent adopts at rate at least \(1.7\). By
Lemma~\ref{lem:birthdeath}(b), \(B\) is empty within \(O(\log n)\),
unless an emission occurs first.

If the class is \(S\) with red, red never loses agents before its first
emission: it captures every hour it interacts with, and alarms only
create more red. So either red emits, or red takes over once \(B\) is
empty and then emits by Lemma~\ref{lem:completion}. Its first emission
is a single orange agent at its entry state, and there is no green.
Theorem~\ref{thm:collection} with \(X=S\) and \(Y=O\) empties \(S\) and
\(B\) before orange emits.

From the class \(O\), the same argument applies: either green is emitted
early, or \(B\) empties and Lemma~\ref{lem:completion} produces it. At
the first green emission, green is a single fresh agent and \(S\) is
empty. Theorem~\ref{thm:collection} empties \(O\) and \(B\) before green
emits.

The first green emission produces a single fresh \(H_0\)-agent, with no
red, orange or other hours. By (C3), every green agent captured by
\(H_0\) enters at the entry state of \(H_0\).
Theorem~\ref{thm:collection} empties \(G\) and \(B\) before \(H_0\)
emits, and Lemma~\ref{lem:completion} then produces \(H_1\): a fresh
clean entry. At each first emission the new colour was empty before,
so its fresh delay restarts at that stopping time. Adding the
deadlines of these steps gives \(C_{\rm cas}\).
\end{proof}

\subsubsection{Checking the hours}

Suppose the single active class is \(S\) and it contains no red agent.
Its active agents are hours, while undecided agents may remain. We first
clear the undecided population (if a red agent is present,
Lemma~\ref{lem:cascade} applies). The hours may then be in any
arrangement. We show that either an alarm occurs, which creates red
agents so that Lemma~\ref{lem:cascade} applies, or the hours sort
themselves into a fresh clean entry. The basic step is this: if some
hour holds at least \(n/k\) agents and a non-consecutive hour is
nonempty, then with constant probability an agent of the
non-consecutive hour has its next interaction with the large hour,
which is an alarm.

\begin{lemma}[Alarm witness]\label{lem:alarm}
Suppose all agents are hours. At a stopping time, let \(H_a\) hold at
least \(n/k\) agents, and suppose an hour not consecutive to \(a\) is
nonempty. Then an alarm occurs within time \(1/4\) with conditional
probability at least
\[
 q_0(k)=\frac{1-e^{-1}}{2k}
\]
\end{lemma}
\begin{proof}
Fix an agent \(x\) of an hour not consecutive to \(a\), and for each of
the \(m\ge n/k\) agents \(y\) of \(H_a\) let \(E_y\) be the event that the
first interaction involving \(x\) or \(y\) happens before time \(1/4\)
and is between them. On \(E_y\) neither agent has changed hour, so this
interaction is an alarm. The events \(E_y\) are disjoint, since each
names the first partner of \(x\), and each has probability at least
\((1-e^{-1})/(2(n-1))\). Summing over \(y\) gives at least
\(m(1-e^{-1})/(2(n-1))\ge q_0(k)\).
\end{proof}

Repeated chances of constant probability give an alarm unless the hours
lie in three consecutive hours. Three consecutive hours then shrink to
two, and the next emission is a fresh clean entry.

\begin{lemma}[Checking the hours]\label{lem:selfcheck}
After the preparation, suppose all agents of \(S\cup O\cup G\) are
hours at time \(\sigma\), and
\(\sigma+C_{\rm sc}\log n\le t_0+B_*\log n\). Then, with probability
\(1-O(n^{-d})\), an alarm or a fresh clean entry occurs by
\(\sigma+(C_{\rm sc}+C_{\rm up})\log n\).
\end{lemma}
\begin{proof}
Stop at the first alarm. Until then only hours and undecided agents are
present, no undecided agent is created, and by
Lemma~\ref{lem:birthdeath}(b) \(B\) is empty within \((d+1)\log n\).

\emph{Finding three consecutive hours.} Start these inspections only
after $B$ is empty; if it is not empty by the preceding deadline,
charge that failure. Now all $n$ agents are hours, so a largest hour
has at least $n/k$ agents. Look at the occupied hours at
time steps of length $1/4$.

Take a largest hour \(a\); it holds at
least \(n/k\) agents. Unless all hours lie in \(\{a-1,a,a+1\}\),
Lemma~\ref{lem:alarm} gives an alarm with conditional probability at
least \(q_0(k)\). So after \(\lceil(d+2)\log n/q_0(k)\rceil\) steps, with
probability \(1-O(n^{-d-1})\), either an alarm has occurred or the
occupied hours were three consecutive hours at one of the steps.

\emph{Shrinking to one or two hours.} From that step, enclose the
occupied hours in a cyclic interval \([b,f]\) of at most three hours,
with front \(f\). Before an alarm, the interval grows only when the
front emits. The new front was empty, so it has no old agent and
cannot emit in \(W\). Hence the front advances at most once, and the
interval never exceeds four hours.

Between front advances, let \(P\) count the agents in the tail
\([b,f-2]\). It never increases: every tail hour is non-consecutive to
\(f\), every tail hour except \(f-2\) is non-consecutive to \(f-1\), and
\(f-1\) captures \(f-2\). This holds because \(k\ge5\), including
wrap-around. Nothing enters from \(b-1\), since that would need a
second front advance.

While \(P>n/2\), the front is nonempty, so alarms from front--tail
interactions occur at rate at least one. So within \((d+2)\log n\),
with probability \(1-O(n^{-d-2})\), an alarm or a front advance
occurs, or \(P\le n/2\). Once \(P\le n/2\), each tail agent leaves the
tail, or causes an alarm, at rate at least \(2(n-P)/(n-1)\ge1\), and no
agent enters. By Lemma~\ref{lem:birthdeath}(b) the tail is empty
within another \((d+2)\log n\), unless an alarm or a front advance
occurs first.

With an empty tail, only \(f-1\) and \(f\) remain, and the epidemic
(C1) empties \(f-1\) within \(O(\log n)\), unless the front emits
first. Such an emission is a fresh clean entry if \(f-1\) is already
empty. Otherwise it is the single front advance, and the tail argument
runs once more. Within two rounds, an alarm occurs, a fresh clean entry
occurs, or a single hour remains.

Let \(C_{\rm sc}\) exceed the sum of these deadlines, including the
clearing of \(B\) and the search for three consecutive hours. All of
this happens inside \(W\). A single hour emits within
\(C_{\rm up}\log n\) by Lemma~\ref{lem:completion}, giving a fresh clean
entry. This last wait need not lie inside \(W\).
\end{proof}

\subsubsection{Proof of Theorem~\ref{thm:mainclock}}\label{sec:clockassembly}
\begin{proof}[Proof of Theorem~\ref{thm:mainclock}]

We choose the local exponent first, then \(B_*\), then \(q\); \(B_*\)
does not depend on \(q\). For recovery error \(n^{-g}\) and holding
time \(n^h\), take \(d>g+h+3\). Determine \(C_E(d)\),
\(C_{\rm red}(d)\) and \(C_{\rm sc}(d,k)\) from the proofs above, and
put \(B_*=\max\{C_{\rm red}+C_{\rm sc},B_{\rm col}\}\). Choose
\[
 q\ge3,\qquad \eta_*(q-1)\ge2+2\max\{B_*,\,B_{\rm col}+c+1\}+d,
\]
where \(\eta_*=0.11\) for exact \(n\) and \(\eta_*=0.11a/b\) for an
approximate size (Lemma~\ref{lem:approx}). This implies
\eqref{eq:window}, \eqref{eq:qcol} and \eqref{eq:qclean}; the preparation and completion
constants may depend on \(q\).

\emph{Recovery.} Proposition~\ref{prop:reduction} reaches one class. If
it is \(O\), \(G\), or contains red, Lemma~\ref{lem:cascade} applies.
Otherwise it consists of hours, and Lemma~\ref{lem:selfcheck} gives a
fresh clean entry or an alarm; an alarm creates red in \(S\), and
Lemma~\ref{lem:cascade} applies. So a fresh clean entry is reached
within \(O(\log n)\) time from every configuration.

\emph{Holding.} From a fresh clean entry, Theorem~\ref{thm:clean}
gives correct operation, with a common interval of length \(c\log n\)
in every hour, for time \(n^h\). The constant \(C\) of the theorem is the
larger of the recovery constant and \(C_{\rm ph}\).

\emph{Expectation.} The recovery bound holds uniformly over all initial
configurations, so for large \(n\) each block of \(C\log n\) time
reaches a fresh clean entry with probability at least one half given the
past. By the Markov property, the expected time to a fresh clean entry
is at most \(2C\log n\).
\end{proof}

\paragraph{Remark: a necessary recovery time.}\phantomsection\label{par:clocklower}
For every clock with this all-agent adjacent-hour specification,
whatever its transition rules and number of states, worst-case recovery
needs \(\Omega(\log n)\) time. The reason is that an agent keeps its
initial state, and hence its initial hour, until its first interaction.
Initially place \(\Theta(n)\) agents in each of the \(k\ge3\) hours.
After \(T=\lfloor n\log n/8\rfloor\) interactions, the number \(U\) of
untouched agents in one initial hour of size \(m=\Theta(n)\) has
\[
 \E U=m(1-2/n)^T=\Theta(n^{3/4}).
\]
Changing one scheduled pair changes \(U\) by at most four, so the
bounded-differences inequality of Section~\ref{sec:tools} gives
\(\PP(U=0)\le\exp\{-\Omega(n^{1/2}/\log n)\}\). A union bound over the
\(k\) hours leaves an untouched agent in every hour, whp. By the Poisson bound of Section~\ref{sec:tools}, at most
\(T\) interactions occur by time \((\log n)/9\), whp.
Hence, at every time before \((\log n)/9\), agents of non-adjacent
hours are present, and no protocol with this specification has
recovered.

\subsection{An approximate population size}\label{sec:size}
The clock uses \(n\) only to choose \(M\approx\log_2\log n\). A
polynomial error in \(n\) shifts \(M\) by an additive constant, which
changes \(\eta\) by a constant factor, and a larger \(q\) absorbs this.
So the agents only need a common \(N\) with \(N^a\le n\le N^b\).

\begin{lemma}[Depth calibration from a size approximation]\label{lem:approx}
Fix $0<a\le b$ and suppose a common $N>1$ satisfies $N^a\le n\le N^b$.
Let $M$ be the largest integer with
\begin{equation}\label{eq:approxM}
 2^M\log(1/\beta_-)-\log2\le(1/2-\delta)a\log N,
 \qquad L=M+1.
\end{equation}
With $\eta_-,\eta$ evaluated using the true $n$ as in
\eqref{eq:Mchoice}--\eqref{eq:eta}, for all sufficiently large $n$,
\[
 L=\log_2\log N+O(1)=\Theta(\log\log n),\qquad
 \eta_-\le\tfrac12-\delta,\qquad
 0.11\,\frac ab\le\eta\le0.28.
\]
For $N=n$ and $a=b=1$, \eqref{eq:approxM} is exactly \eqref{eq:Mchoice}.
\end{lemma}
\begin{proof}
Since $a\log N\le\log n$, \eqref{eq:approxM} gives
$\eta_-\le1/2-\delta$. The calculation of \eqref{eq:etabounds}
then gives $\eta\le0.2736+o(1)<0.28$. By maximality of $M$ and
$b\log N\ge\log n$,
\[
 2^M>\frac{(1/2-\delta)a\log N+\log2}{2\log(1/\beta_-)}
 \ge\frac{(1/2-\delta)a}{2b\log(1/\beta_-)}\log n.
\]
Consequently,
\[
 \eta\ge\frac ab\,
 \frac{(1/2-\delta)\log(1/\beta_+)}{2\log(1/\beta_-)}-o(1)
 \ge0.11\,\frac ab
\]
for large $n$. Also $2^M=\Theta(\log N)=\Theta(\log n)$, which
gives the claimed depth.
\end{proof}

These are the only properties of the depth that the buffer and clock
analysis uses: the full-stage lower profile needs
\(\eta_-\le1/2-\delta\), the upper profile needs \(\eta\le0.28\),
fresh delay and minority suppression need \(\eta\ge\eta_*>0\), and the
sparse-stage lemma needs \(M=\Theta(\log\log n)\). So the proof in
Section~\ref{sec:clockassembly}, with \(\eta_*=0.11a/b\), also covers
an approximate size, and the same holds for leader election
(\(k=5\)) and adaptive majority (\(k=7\)), with the hour-length constant \(c\) of
Theorem~\ref{thm:mainclock} chosen for their working intervals.

\subsection{Long-run availability}\label{sec:availability}
Theorem~\ref{thm:mainclock} gives one recovery and one polynomial
holding interval. Over an unbounded time horizon the clock may fail and
recover many times. The following block argument shows that it is
correct for all but a tiny fraction of the time, without assuming that
failures and recoveries form independent cycles.

\begin{lemma}[Availability from recovery and holding]\label{lem:availability}
Suppose that, given any past, a protocol reaches a safe entry within
time \(r\) with probability at least \(1-\delta_{\rm r}\), and that,
given any past ending at a safe entry, it stays correct for time \(H\)
with probability at least \(1-\delta_{\rm h}\). Put \(W=r+H\) and
\(p=\delta_{\rm r}+\delta_{\rm h}\). Split time into blocks of length \(W\), and
call the interval of length \(H\) after the first safe entry in a block
\emph{certified} if that entry occurs within the first \(r\) time of
the block and correctness lasts for time \(H\). Let \(U(T)\) be the
time up to \(T\) not covered by certified intervals. Then, for \(m\)
blocks,
\[
 \E\frac{U(mW)}{mW}\le\frac rW+p,
\]
and, for \(0<\alpha<1\),
\begin{equation}\label{eq:availabilityfinite}
 \PP\Bigl\{\frac{U(mW)}{mW}>
 \frac rW+p+\sqrt{\frac{\log(1/\alpha)}{2m}}\Bigr\}\le\alpha .
\end{equation}

Moreover, with probability one,
\begin{equation}\label{eq:availabilityas}
 \limsup_{T\to\infty}\frac{U(T)}T\le\frac r{r+H}+\delta_{\rm r}+\delta_{\rm h} .
\end{equation}
\end{lemma}
\begin{proof}
Let \(I_j\) indicate that block \(j\) has no certified interval. Given
the past at the start of the block, the two hypotheses give
\(\E[I_j\mid\mathcal F_{(j-1)W}]\le p\). A block with a certified
interval leaves at most \(r\) time uncovered, and any block at most
\(W\), so
\[
 U(mW)\le mr+W\sum_{j=1}^mI_j .
\]
Taking expectations gives the first claim. The Azuma--Hoeffding
inequality for these bounded increments \cite{Azuma} gives
\(\PP(\sum_jI_j>m(p+x))\le e^{-2mx^2}\), which proves
\eqref{eq:availabilityfinite}. Taking \(\alpha=m^{-2}\) and applying
the Borel--Cantelli lemma 
gives the bound along block endpoints with probability~1, and an unfinished block adds at most \(W\), which proves
\eqref{eq:availabilityas} for all \(T\).
\end{proof}

\paragraph{Application to the clock.}
The conditional recovery and holding bounds of
Theorem~\ref{thm:mainclock} let Lemma~\ref{lem:availability} apply
with $r=C\log n$, $H=n^h$ and
$\delta_{\rm r},\delta_{\rm h}=O(n^{-g})$.
Thus, with probability one, the long-run fraction of time outside certified
correct intervals is $O(\log n/n^h+n^{-g})$; the finite-horizon
estimate is \eqref{eq:availabilityfinite}. The two terms record the
separately chosen recovery-to-holding ratio and error probability.
Taking \(g\ge h\) gives the simpler bound \(O(\log n/n^h)\).



\section{Silent ranking and leader election}\label{sec:ranking}
The second application of the buffer reset construction is silent
self-stabilising ranking: from every configuration, the agents end with
distinct ranks \(1,\dots,n\), after which no state ever changes, and the
agent with the root rank is the leader. We keep the rank tree of
G\k{a}sieniec et al.\ \cite{PODC2025} and replace its recovery
mechanism, which uses \(O(\log n)\) states, by the four reset colours
\(R,O,G,B\) of the clock. This lowers the number of non-rank states to
\(O(\log\log n)\) 
and keeps the stabilisation time \(O(n\log n)\) whp.
Unlike the clock,
ranking needs the exact population size, since the tree has exactly
\(n\) vertices; for self-stabilising leader election with a leader that
never changes, such knowledge is unavoidable \cite{Cai,SelfStab}.

\subsection{The rank tree}
The ranks are the vertices of a \emph{perfectly balanced binary tree}
\(T\) with \(n\) vertices \cite{PODC2025}: a subtree of size one is a
leaf, a subtree of even size \(m\) has one child, of size \(m-1\), and a
subtree of odd size \(m>1\) has two children, each of size \((m-1)/2\).
We call these vertices \emph{unary} and \emph{binary}; the height of
\(T\) is at most \(2\lceil\log_2n\rceil+1\).

Agents enter the tree at the root, and two agents with the same rank
split and move down. A subtree of size \(m\) can receive at most \(m\)
agents if at most \(n\) agents enter at the root, so two agents at one
leaf cannot arise from a clean start; their meeting shows that the
configuration is corrupted. This is an alarm: both agents turn red, and
the reset cascade of Section~\ref{sec:recovery} restarts the tree. After
a reset at most \(n\) agents enter at the root, so they fit, and the tree
fills without alarms within \(O(n\log n)\) time.

There is one rank state \(P_v\) for each vertex \(v\), and four buffer
colours \(R,O,G,B\), as in the clock, with emissions
\[
 R^+=\entry O,\quad O^+=\entry G,\quad
 G^+=P_{\rm root},\quad B^+=\entry R .
\]
The classes of Section~\ref{sec:engine} are
\(S=\{R\}\cup\{P_v:v\in T\}\), \(O\) and \(G\). Interactions between
classes, and with \(B\), follow rules (C3) and (C4) of
Definition~\ref{def:phaseclock}, with three additions:
\begin{enumerate}[label=(T\arabic*)]
\item Two different rank states do not change. Two agents with the same
 rank \(P_v\) split: at a unary vertex the initiator stays and the
 responder moves to the child; at a binary vertex the initiator moves
 to the left child and the responder to the right child; at a leaf
 both become \(\entry R\) (a \emph{leaf alarm}).
\item When red interacts with a rank agent, both become \(\entry R\).
\item A green agent captured by a rank agent, and an undecided agent
 adopting from a rank agent, enter \(P_{\rm root}\), whatever the rank
 of that agent, which keeps its rank.
\end{enumerate}
Rule (T1) moves agents down the tree. Two
different ranks never change, which is what makes the protocol silent:
in a correct ranking all ranks are distinct, so no interaction changes
any state. Rule (T2) lets red take over the rank agents as it takes over
hours in the clock, and (T3) makes the root the only way into the tree,
so that after a reset the tree is evenly filled from the root. Rank agents belong to \(S\), so orange
captures them, or makes them undecided, by (C3), exactly as it does with hours. Every buffer--rank interaction is subject to erasure (I2):
first determine output colours or rank states, then reset every buffer
output to its entry, even if it retains its colour. For example, an
orange participant that retains orange in an interaction with a rank agent
is reset to $\entry O$. Two rank inputs follow (T1), whose only buffer outputs
are already at $\entry R$; the existing rank participant in (T3)
retains its rank. The protocol has exactly
$n+4qL$ states. Rank states are plain and never old; tree moves and
leaf alarms stay inside $S$. Hence Lemma~\ref{lem:active},
Lemma~\ref{lem:old}, Proposition~\ref{prop:reduction} and
Lemma~\ref{lem:cascade} apply with rank states in place of hours.

\subsection{Capacity and the tree deadline}\label{sec:rankbounds}
\paragraph{Root capacity \cite[Lemma~19, full version]{PODC2025}.}\phantomsection\label{par:capacity}
If the tree starts empty, at most $n$ agents enter at the root, and
none leaves, every leaf receives at most one agent; hence no leaf
alarm occurs. The invariant is cumulative: if $A_v$ agents arrive
at a vertex, each child of a binary vertex receives at most
$\lfloor A_v/2\rfloor$, while the child of a unary vertex receives
at most $\max\{A_v-1,0\}$. Induction from $A_{\rm root}\le n$
bounds arrivals to each subtree by its size.

\begin{lemma}[Tree deadline]\label{lem:rankdeadline}
From any configuration in which all agents have ranks, with probability
\(1-O(n^{-g})\), within time \(C(g)n\log n\) either the ranking is
correct or a leaf alarm occurs.
\end{lemma}
\begin{proof}

Our rank tree rules (T1) are those of \cite[Section~5]{PODC2025}, and
the processes agree until the first leaf alarm. Their analysis
\cite[Lemma~20, full version]{PODC2025}, applied to each of the at most
\(n\) root-to-leaf paths and combined by a union bound, shows that from any configuration in which all
agents have ranks, within \(O(n\log n)\) time whp, either every vertex
holds one agent or some leaf holds two, unless a leaf alarm occurs
earlier. In the second case both agents stay at that leaf until a leaf
alarm, and a fixed pair interacts within a further \(O(n\log n)\) time
with probability \(1-O(n^{-g})\), which gives the alarm.

\end{proof}

\subsection{Recovery and silence}
Recovery runs as for the clock, with rank agents in place of hours. The
only new point is the last step: after the cascade the tree starts empty
and agents enter only at the root, so the root-capacity invariant rules out
alarms and Lemma~\ref{lem:rankdeadline} completes the ranking, and thus silently self-stabilising leader election.

\begin{proof}[Proof of Theorem~\ref{thm:mainrank}]
Choose \(q\) by \eqref{eq:window} with \(B_*\ge\max\{C_{\rm red},B_{\rm col}\}\)
and a polynomial horizon longer than \(n\log n\). By
Proposition~\ref{prop:reduction}, within \(O(\log n)\) time all agents of
\(S\cup O\cup G\) are in one class.
Stop subsequent arguments at the first preparation failure, including
failure of $B\le0.15n$ or an emission from $B$; its probability over
the chosen horizon is already charged.
If this class is \(O\), \(G\), or \(S\) with a red agent, the proof of
Lemma~\ref{lem:cascade} applies up to the first emission of green into
the root. At that moment the tree is empty, and from then on agents
enter it only at the root, by (T3). Until the first leaf alarm or
emission of \(B\), no rank agent leaves the tree, since \(S\) is the
predator of green; so the \hyperref[par:capacity]{root-capacity invariant} excludes the alarm.
Theorem~\ref{thm:collection} empties \(G\) and \(B\) within
\(O(\log n)\), and Lemma~\ref{lem:rankdeadline} completes the ranking.
If the single active class consists only of rank agents, also stop
at the first leaf alarm or when $B$ becomes empty. Before that stop,
no undecided agent is created or emitted, and each undecided agent
adopts a rank at rate $2A/(n-1)\ge1.7$. The clearance bound of
Lemma~\ref{lem:birthdeath}(b) therefore gives, within $O(\log n)$
time whp, either a leaf alarm or an all-rank configuration.
An alarm enters the red-present case above; otherwise apply
Lemma~\ref{lem:rankdeadline}. It yields a correct ranking or a leaf
alarm within $O(n\log n)$, and that alarm also enters the
red-present case.
So from every configuration the ranking is correct within
\(C(g)n\log n\) time with probability \(1-O(n^{-g})\). A correct ranking
is silent: all ranks are distinct and no buffer agents remain, so no
rule changes any state. Since the bound is uniform over initial
configurations, the Markov property over blocks of \(C(g)n\log n\) time
gives convergence with probability one and expected time \(O(n\log n)\). The agent
with the root rank is the leader.
\end{proof}


\section{Loosely-stabilising leader election}\label{sec:loose}
Leader election is a natural use of our clock construction.
Together with the clock, the coin-elimination protocol of this section
uses \(O(\log\log n)\) states. From every configuration it elects a
leader within \(O(\log^2n)\) time, with high probability and in
expectation, and then keeps that leader for polynomial time. The
fastest known loosely-stabilising protocol converges in
\(O(\log n)\) time but uses \(\Theta(\log n)\)
states~\cite{LooseOptimal}. We have not tried to optimise the time:
the aim is to show that the clock, with very few states, is enough to
run a standard phase-based protocol after arbitrary faults.

The protocol follows a standard coin-elimination pattern
\cite{Parity,AspnesClock,DBLP:journals/jacm/GasieniecS21,DBLP:conf/stoc/BerenbrinkGK20}:
in each cycle every candidate tosses a coin, the population learns by
an epidemic whether some candidate has heads, and if so the candidates
with tails drop out. A second epidemic tells everyone whether any
candidate is left, and if none is, all agents become candidates again,
as in~\cite{LooseOptimal}. Each cycle takes \(\Theta(\log n)\) time and
halves the excess number of candidates in expectation, so
\(O(\log n)\) cycles leave a single leader. The clock supplies the
rounds without a round counter, and the coins come from the
orientation of interactions, so electing a leader on top of the clock
multiplies the number of states only by a constant.

\subsection{The rules}
\begin{definition}[Leader variables]\label{def:leaderlayer}
Each agent stores a clock state with \(k=5\) and a tuple
\((\ell,c,f,p)\in\{0,1\}^4\), with \(c=0\) if \(\ell=0\). Here \(\ell\)
marks a candidate, \(c\) is its coin, \(f\) announces heads and \(p\)
announces that a candidate is present. An agent outputs leader exactly
when \(\ell=1\).

First update the clock by Definition~\ref{def:phaseclock}, without
reading the leader variables. An agent \emph{enters} \(H_a\) if its
colour changes to \(H_a\). Then apply, in order:
\begin{enumerate}[label=(L\arabic*)]
\item On entry to \(H_0\), a candidate sets \(c=1\) if it is the
 initiator and \(c=0\) otherwise; every entrant sets \(f=c\).
\item On entry to \(H_1\), an agent with \(p=0\) sets \(\ell=1\), \(c=0\).
\item On entry to \(H_3\), a candidate with \(c=0\) and \(f=1\) sets
 \(\ell=0\); every entrant then sets \(p=\ell\).
\item If both agents are now in \(\{H_0,H_1,H_2\}\), both \(f\)'s are
 replaced by their OR. If both are in \(\{H_3,H_4,H_0\}\), both \(p\)'s
 are replaced by their OR.
\end{enumerate}
All other variables are kept, also in the reset colours.
\end{definition}
Rule (L4) makes each flag an \emph{OR epidemic}: an agent with flag
\(1\) sets the flag of every agent it interacts with to \(1\), so once
some agent has flag \(1\), all agents have it after \(O(\log n)\) time
whp \cite[Lemma~2]{AspnesClock}, and if no agent has it, nobody gets
it. Hours \(H_0\)--\(H_2\) carry the heads epidemic, \(H_3\) removes
candidates with tails, and \(H_3\), \(H_4\), \(H_0\) carry the presence
epidemic, which is read at \(H_1\). There are four non-candidate and
eight candidate tuples, so the protocol has \(12\cdot9qL=108qL\)
states.

\subsection{Coins and epidemics}
In a clean cycle, a capture (C1) moves the earlier agent to the entry
state of the later hour in either orientation. Its orientation therefore
supplies a fair coin without affecting the clock trajectory.

\begin{lemma}[Capture coins]\label{lem:coins}
In a clean cycle, given the sequence of unordered interacting pairs,
the labelled clock trajectory, and the coins of earlier cycles, the
orientations of the captures (C1) are independent and fair. The same
statement holds for a clean cycle stopped at its first clock failure.
\end{lemma}
\begin{proof}
Reveal the unordered pairs and only the orientations that affect the
clock. This determines the clock trajectory without revealing any
capture orientation, and the leader variables never affect the clock.
At a capture only the earlier agent enters the new hour, so each
orientation is used by at most one candidate.
\end{proof}

Call the sequence of unordered pairs together with the labelled clock
trajectory the \emph{clock skeleton}. It omits the capture orientations
used for the new coins. We certify broadcasts for every possible source,
so the success event need not inspect those coins.

\begin{lemma}[Universal epidemic window]\label{lem:broadcast}
Let \(s\) be a stopping time and \(t_*=4(d+1)\log n\). Start an
\emph{OR epidemic} at time \(s\) from a set \(S\) of agents: an agent is
informed from time \(s\) on if it is in \(S\) or has met an informed
agent, in either orientation. For a fixed single source, all agents are
informed by time \(s+t_*\) with probability at least \(1-n^{-d}\).
With probability at least \(1-n^{1-d}\), this holds simultaneously
for every single source. The latter event is determined by the
unordered pairs after \(s\), and on it every nonempty \(S\) informs all
agents by time \(s+t_*\).
\end{lemma}
\begin{proof}
The fixed-source statement is the standard two-sided epidemic bound
\cite[Lemma~2]{AspnesClock}, with its time constant enlarged to give
error \(n^{-d}\). A union bound over the \(n\) possible sources gives
the universal event. An OR epidemic depends only on the unordered
meeting sequence and is monotone in its initial informed set.
Consequently this event certifies every nonempty source set and
reveals none of the capture-orientation bits of Lemma~\ref{lem:coins}.
The strong Markov property permits the starting time \(s\).
\end{proof}

Let \(T_a^{(j)}\) be the first appearance of \(H_a\) in cycle \(j\). In correct operation every agent enters each hour once, and all entries
into \(H_a\) precede \(T_{a+1}\). So every agent is inside the heads
gate \(\{H_0,H_1,H_2\}\) throughout \([T_1^{(j)},T_3^{(j)})\), and inside
the presence gate \(\{H_3,H_4,H_0\}\) throughout
\([T_4^{(j)},T_1^{(j+1)})\).
By Theorem~\ref{thm:clean}, with the hour-length constant
chosen large enough, these intervals are longer than the epidemic time
of Lemma~\ref{lem:broadcast}, 
so Lemma~\ref{lem:broadcast} certifies each epidemic simultaneously
for all nonempty source sets. All heads flags are set afresh by $T_1$,
and all presence flags by $T_4$. The gates exclude agents carrying the
previous cycle's corresponding flag. Thus no epidemic starts from an
outdated source, and its universal success event does not reveal the
new capture coins.

\subsection{Halving the candidates}
An agent that enters \(H_0\) by an emission (K2) is the initiator, so if
it is a candidate its coin is heads. The first emitter of a cycle is
one such agent. The top cap makes further emitters rare.

\begin{lemma}[Additional forced coins]\label{lem:forcedcoins}
At \(T_0\), suppose the top cap holds and a fixed set of \(m\)
agents are the candidates for this cycle. Apart from the first emitter
at \(T_0\), let \(F_{\rm late}\) count candidate entries to \(H_0\)
by terminal emission. Stop counting at a top-cap failure, a failure
of the adjacent-hour handover, or \(D_{\rm el}\log n\) time after \(T_0\).
Then, conditionally on the history at \(T_0\),
\begin{equation}\label{eq:lateemitters}
 \E F_{\rm late}\le m\varepsilon_n,
 \qquad \varepsilon_n=D_{\rm el} b_n\log n=o(1).
\end{equation}
Here \(D_{\rm el}\) is fixed and \(b_n=n^{-\eta}/(1-1/n)\).
The same assertion holds with the approximate-size choice of \(M\).
\end{lemma}
\begin{proof}
Before its entry into \(H_0\), each counted label can emit only as
initiator in a meeting with an outgoing terminal-level agent.
The conditional intensity of that event is at most
\(n^{1-\eta}/(n-1)=b_n\). Sum over the fixed candidate labels
and integrate the stopped intensity for at most \(D_{\rm el}\log n\).
The initial emitter is explicitly excluded. Under approximate size,
\(\eta\ge\eta_*>0\), so \(\varepsilon_n\to0\).
\end{proof}

\begin{lemma}[Round contraction]\label{lem:contraction}
Consider a cycle that starts with \(m\ge1\) candidates and a correctly
refreshed presence message, so no candidate is created during the cycle.
At the successful end of the cycle let \(S\) be the survivor count.
If \(m=1\), that candidate survives. If \(m\ge2\), the excess
count, killed at a clock, top-cap, broadcast, or deadline failure,
has conditional expectation at most
\[
 \left(\frac12+\varepsilon_n\right)(m-1)
 \le\frac34(m-1)
\]
for sufficiently large \(n\). Use any fixed \(D_{\rm el}\) exceeding the
correct-clock bound on a full cycle.
\end{lemma}
\begin{proof}
Fix the stopped clock skeleton and the prior-cycle coin history.
Complete the coins by giving an independent fair auxiliary coin to
each candidate that has not entered \(H_0\) before the stop. Let \(F\)
count the forced heads before the stop, including the first emitter
if it is a candidate. All other coins are independent and fair by
Lemma~\ref{lem:coins} and the auxiliary construction.
Define the ideal survivor count \(S^\star\) by retaining every head
if at least one exists, and retaining all \(m\) candidates otherwise.
For \(m\ge2\),
\begin{equation}\label{eq:exacthalving}
 \E[S^\star-1\mid\hbox{stopped skeleton, past}]=
 \begin{cases}
 m/2+m2^{-m}-1,&F=0,\\
 (m+F)/2-1,&F\ge1.
 \end{cases}
\end{equation}
Since \(m2^{-m}\le1/2\) and \((F-1)_+\le F_{\rm late}\), this is at most
\((m-1)/2+F_{\rm late}/2\).

Let \(\mathcal E\) denote success of the clock, top cap, deadline and
universal broadcast windows. This event is determined by the skeleton.
On \(\mathcal E\), every actual coin has been assigned and the survivor
count is \(S^\star\). The stopped excess is therefore
\[
 Z=(S^\star-1)\one_{\mathcal E}\le S^\star-1.
\]
Taking expectations over all stopped skeletons and using
\eqref{eq:lateemitters} gives
\[
 \E Z\le\frac{m-1}{2}+\frac{\E F_{\rm late}}2
 \le\frac{m-1}{2}+\frac{m\varepsilon_n}{2}
 \le(1/2+\varepsilon_n)(m-1).
\]
These expectations are conditional on the cycle's initial history.
If \(m=1\), a head survives, and a sole tail hears no head from a
different candidate, so the candidate survives every successful cycle.
\end{proof}

\subsection{Convergence and holding}
\begin{definition}[Safe leader configuration]\label{def:leadersafe}
A configuration is \emph{safe} if it is a fresh clean entry into
\(H_4\) with exactly one candidate, and this candidate has \(p=1\).
\end{definition}

\begin{proof}[Proof of Theorem~\ref{thm:mainloose}]
Use the safe configurations of Definition~\ref{def:leadersafe}.
Choose a local exponent $d>g+h+6$. Take $q$ large enough that the
clock recovers and the top cap is installed within $O(\log n)$ time,
then the clock remains correct for $n^{h+1}$ time, and every broadcast
has the source-uniform window of Lemma~\ref{lem:broadcast}. Enlarge the
fixed deadline $D_{\rm el}$ beyond the correct-clock cycle bound. At each window's
starting stopping time the universal epidemic fails with probability
$O(n^{1-d})$. A union bound over the at most polynomially many windows
before the first clock failure gives total error $O(n^{-g-1})$ after
increasing the local exponent if necessary. Clock, cap and deadline
failures are charged separately. Start at the next first appearance of $H_0$.

\emph{The first two cycles.} Let \(m_j\) be the number of candidates at
\(T_4^{(j)}\). The first cycle sets both flags afresh, but may lose all
candidates, since arbitrary initial presence flags can make (L2)
overwrite coins. In the second cycle every agent entering \(H_1\) has
\(p=1\) exactly when \(m_1>0\). If \(m_1>0\), no candidate is created and
at least one survives. If \(m_1=0\), nobody has heads at \(H_0\),
everyone becomes a candidate at \(H_1\), and everyone survives. So
\(m_2\ge1\), and from then on no candidate is created.

\emph{Halving.} By Lemma~\ref{lem:contraction}, applied at each cycle
given the past, the excess \(Z_j=m_j-1\), set to zero after a failure,
satisfies \(\E Z_j\le\frac34\E Z_{j-1}\) for \(j\ge3\). Hence
\(\PP(m_{2+K}\ge2\text{ without failure})\le n(3/4)^K\le n^{-g-1}\) for
\(K=\lceil(g+2)\log_{4/3}n\rceil\). Each cycle takes \(O(\log n)\)
time, so a single candidate remains within \(O(\log^2n)\) time. At the
next \(T_4\) it has \(p=1\) and the configuration is safe.

\emph{Holding.} From a safe configuration, Theorem~\ref{thm:clean}
applies. The presence flag \(p=1\) of the candidate prevents new
candidates at the next \(H_1\), fresh heads flags are set at \(H_0\),
and the single candidate survives every cycle and again sets \(p=1\).
With the clock and the epidemics as above, this leader is kept for
time \(n^h\) with probability \(1-O(n^{-g})\); this part needs neither
the top cap nor Lemma~\ref{lem:forcedcoins}.

\emph{Expectations.} The bounds hold uniformly over initial
configurations, so each block of \(C\log^2n\) time reaches a safe
configuration with probability at least \(1/2\) given the past, and the
expected time is \(O(\log^2n)\). The expected holding time is at least
\((1-O(n^{-g}))n^h\).
\end{proof}


\section{State lower bounds}\label{sec:lower}

In this section we prove state lower bounds that match our
constructions up to constant factors: every loosely-stabilising phase
clock and every loosely-stabilising leader election with the
guarantees of Theorems~\ref{thm:mainclock} and~\ref{thm:mainloose}
needs \(\log_2\log n-O(1)\) states.

The idea is as follows. Consider a configuration from which the clock
should keep ticking correctly, or a unique leader should persist. Some
states may occur only once, for example the state of the leader. We
find a set of frequent states which, by interacting among themselves,
can produce agents in every hour, or further leaders. The other agents
cannot prevent this: with too few states, interactions among the
frequent states alone produce all these states within a short time.
Since the protocol must recover from every configuration, including
one in which all agents share a single frequent state, such states are
always producible, and the clock or the leader fails long before its
holding time.

We work directly with the discrete scheduler of
Section~\ref{sec:intro}. Write \(s=|\mathcal Q|\), allowing both the
state set and the transition function to depend on \(n\). For
\(U\subseteq\mathcal Q\), let \(\operatorname{cl}(U)\) be the smallest
set containing \(U\) and both outputs of every rule with both inputs in
the set. Every state reachable from \(x^n\) belongs to
\(\operatorname{cl}(\{x\})\), by induction on the number of interactions.

\subsection{Producing many copies in a short interval}

The density argument for a densely populated initial set of states
\cite{DotySoloveichik,StateLower} uses successive blocks of interactions
to produce new states. We choose the initial set according to the
frequencies in the given configuration. Starting with more states
allows us to use a smaller initial frequency, since fewer blocks are
then needed. We also shorten successive blocks so that their total
duration fits a prescribed interval.

\begin{lemma}[Density from an arbitrary configuration]\label{lem:shortdensity}
There is an absolute constant \(D\ge1\) with the following property.
Let \(0<t\le1\) and suppose that
\[
 m=n\exp\!\left\{-D\,2^s(1+\log(1/t))\right\}\ge n^{9/10}.
\]
From any configuration we can choose a nonempty set \(U\) of initially
present states such that, with probability \(1-o(1)\), at some time
at most \(t\) every state in \(\operatorname{cl}(U)\) has at least
\(m\) copies simultaneously. The error bound is uniform over the
initial configurations.
\end{lemma}

\begin{proof}
Order the state frequencies as \(p_1\ge\cdots\ge p_s\). For some \(j\)
we have \(p_j\ge2^{-j}\), since \(\sum_{i=1}^s2^{-i}<1\).
Take the first \(j\) states as \(U=S_0\). Each has at least
\(m_0=n2^{-j}\) copies. Obtain \(S_{r+1}\) from \(S_r\) by adding
all outputs of rules with both inputs in \(S_r\). Each strict
enlargement adds at least one state, so \(S_{s-j}=\operatorname{cl}(U)\).

For \(0\le r<s-j\), give block \(r\) exactly
\(b_r=\lfloor n\delta_r\rfloor\) interactions, where
\(\delta_r=t2^{-r-1}\). Their total duration is at most \(t\).
The hypothesis implies \(2^s\le\log n\) and \(t\ge n^{-1/10}\), so
\(n\delta_r\) tends to infinity uniformly over these blocks.

Suppose each state in \(S_r\) has at least \(m_r\ge n^{9/10}\) copies
at the start of block \(r\). For each state in \(S_{r+1}\setminus S_r\)
fix one rule producing it. At least \(m_r(m_r-1)\) ordered pairs of
agents have the required inputs, even if these inputs coincide. A
specified pair meets in the prescribed order exactly once, with neither
agent involved in any other interaction of the block, with probability
\[
 \frac{b_r}{n(n-1)}
 \left(\frac{(n-2)(n-3)}{n(n-1)}\right)^{b_r-1}
 =\Theta(\delta_r/n).
\]
Each such isolated pair leaves a distinct copy of the required output
at the end of the block. For an old state we count its untouched
agents, each of which avoids the block with probability
\((1-2/n)^{b_r}=\Omega(1)\). Thus for every state being counted the
expected count is at least \(2m_{r+1}\), where
\[
 m_{r+1}=a\delta_r m_r^2/n
\]
for an absolute constant \(0<a<1\).

Changing one scheduled interaction affects only isolated pairs or
untouched agents incident with one of its old or new endpoints. Hence
each count changes by at most a constant. Conditional on the starting
configuration of the block, bounded differences over the \(b_r\le n\)
independent choices bound the probability that a count falls below
\(m_{r+1}\) by \(\exp\{-\Omega(m_{r+1}^2/n)\}\).

It remains to check the thresholds. Put \(d_r=\log(n/m_r)\). Then
\[
 d_0=j\log 2,\qquad
 d_{r+1}=2d_r+\log(1/(at))+(r+1)\log 2 .
\]
Using \(\sum_{i\ge1}i2^{-i}=2\), for \(r\le s-j\) we obtain
\[
 d_r\le 2^r\bigl(j\log 2+\log(1/(at))+2\log 2\bigr)
       \le D\,2^s(1+\log(1/t)),
\]
where \(D\) is absolute since \(j2^{-j}\le1\). Thus every threshold
is at least \(m\ge n^{9/10}\). A union bound over at most \(s^2\)
conditional estimates gives failure probability at most
\(s^2\exp\{-\Omega(n^{4/5})\}=o(1)\).
\end{proof}

\subsection{The clock and leader election}

\begin{proof}[Proof of Theorem~\ref{thm:mainlower}]
Fix \(t=\min\{h_0/2,1/2\}\). If
\(s\le\log_2\log n-K\) for a sufficiently large constant \(K\), then
\(D\,2^s(1+\log(1/t))\le(\log n)/10\). Apply
Lemma~\ref{lem:shortdensity} at the start of the proposed holding
interval and take any \(x\in U\).

\emph{Clock.} Reachability from \(x^n\) puts a state of each hour in
\(\operatorname{cl}(\{x\})\subseteq\operatorname{cl}(U)\).
With probability \(1-o(1)\) all \(k\ge3\) hours occur together by
time \(t\), violating the consecutive-hour condition.

\emph{Election.} Reachability from \(x^n\) puts a state with leader
output in the same closure. With probability \(1-o(1)\) at least
\(n^{9/10}\) agents simultaneously have this state by time \(t\).
Two suffice to violate uniqueness.

In either case the probability of holding for time \(h_0\) is \(o(1)\),
contradicting the fixed lower bound \(p\).
\end{proof}

Theorem~\ref{thm:mainclock} gives reachability of every hour by
recovery followed by cyclic ticking, and the holding property from
every fresh clean entry. Theorem~\ref{thm:mainloose} gives reachability
of a leader by recovery and continuous uniqueness from every safe
configuration. Hence the state complexities of both tasks are
\(\Theta(\log\log n)\). The argument imposes no deadline on recovery.
For an election required to work only from one prescribed initial
state, a leader may be unreachable from other homogeneous configurations.
This is precisely where the election proof uses the recovery assumption.

\begin{corollary}[First release from an agreed start]\label{cor:firstrelease}
Suppose all agents start in state \(x\). If a designated set of release
states is reachable from \(x^n\) and, with probability bounded away
from zero, no agent enters it for a fixed positive time, then
\(s\ge\log_2\log n-O(1)\).
\end{corollary}
\begin{proof}
Here \(U=\{x\}\) is the only possible choice. Its closure contains a
release state, so the same application of Lemma~\ref{lem:shortdensity}
produces a release before the prescribed time with probability \(1-o(1)\)
if \(s\le\log_2\log n-K\) for sufficiently large \(K\).
\end{proof}

For example, placing every agent in \(\entry{H_i}\) gives a fresh
clean entry into \(H_i\) by Definition~\ref{def:clean}.
Theorem~\ref{thm:clean} delays the first appearance of \(H_{i+1}\)
for \(\Omega(\log n)\) time whp and ensures its eventual appearance
on the same event. Thus even this single handover requires
\(\Omega(\log\log n)\) states when the delay concerns the first agent
to enter the next hour.

\section{Conclusions and further applications}\label{sec:discussion}

Compact buffers give each hour a common working interval of
\(\Theta(\log n)\) time using \(\Theta(\log\log n)\) states per agent.
Erasure removes inherited progress, and the fresh-start delay gives
a new hour time to capture the whole population before its successor
appears. Together with split capture, these buffers provide the
recovery mechanism for the leaderless clock and silent ranking.
Loosely-stabilising leader election uses the clock to coordinate
candidate elimination.

The clock is optimal both in recovery time and in state complexity.
An agent keeps its hour until it interacts, giving the
\(\Omega(\log n)\) recovery bound of Section~\ref{sec:clockassembly}.
The state bound has a different source. Recovery requires every hour
to be reachable from any homogeneous configuration. With too few
states, all hours then appear together whp within any fixed positive
time. The analogous argument for election produces several leaders.
Thus even arbitrarily slow recovery requires \(\Theta(\log\log n)\)
states for both tasks under our holding guarantees
(Theorem~\ref{thm:mainlower}). For silent ranking, the minimum number
of states \emph{in addition to} the \(n\) ranks at the stated time
bound remains open.

\paragraph{Further applications.}
Appendix~\ref{app:majority} uses the opinion operations of
Berenbrink et al.~\cite{PhaseClock} to track a changing majority.
Two properties of the clock make the substitution possible. It separates
operations that could interfere with one another, and it bounds the
age of the samples underlying every published output. Each agent
retains its output until it publishes again, so the age bound must
cover two successive cycles.

This age bound also determines how fast inputs may change. For fixed
relative bias and a minimum support \(S\) of at least a sufficiently
large multiple of \(\log n\), the largest tolerable population-wide
probability of an input change per interaction has order
\(\Theta(S/(n\log n))\) (Theorem~\ref{maj:rate}). At logarithmic
support this gives \(\Theta(1/n)\). The upper limit holds for any
number of states. If the majority reverses before every agent has
interacted, an untouched agent can still hold the previous output.

Even when the inputs never change, recovery and unanimous tracking
require \(\Theta(\log\log n)\) writable states for fixed \(0<\gamma<1\)
(Theorems~\ref{thm:majority} and~\ref{maj:lower}). The lower bound
applies to any protocol. A linear minority can reproduce an output
that recovery requires when its sign is unanimous. With too few
states, it does so while the opposite sign is still the majority.

\paragraph{Open problems.}
Although the state complexity of several problems considered here is now settled, much remains to be understood about the trade-offs between state complexity, convergence time, holding time and knowledge of the population size. The wider applicability of compact buffers also merits further investigation.
\begin{enumerate}
\item \textbf{Faster loose election.} Can we obtain \(O(\log n)\)
convergence both in expectation and whp with \(O(\log\log n)\) states?
The present protocol uses \(O(\log n)\) reduction cycles of
\(\Theta(\log n)\) time each. From a prescribed start, Berenbrink,
Giakkoupis and Kling~\cite{DBLP:conf/stoc/BerenbrinkGK20} achieve
stable election with these state bounds in \(O(\log n)\) expected
time and \(O(\log^2 n)\) time whp. Can their candidate reduction be
adapted to arbitrary configurations, including those with no candidate?
\item \textbf{Weaker size information.} The clock, loose election and
adaptive majority use a shared
\(N\) with \(N^a\le n\le N^b\). Can a common depth be learned, or
inconsistent local size estimates tolerated, within the same state
budget?
\item \textbf{Longer holding.} Our holding time is \(n^h\) for every
fixed \(h\), at the cost of a larger \(q\). Can super-polynomial
holding be reached with \(O(\log\log n)\) states?
\item \textbf{Ranking trade-offs.} Can \(n+O(1)\) or
\(n+o(\log\log n)\) states retain \(O(n\log n)\) silent stabilisation?
Can the present state bound coexist with \(O(n)\) expected stabilisation time,
matching the lower bound for silent protocols \cite{Burman}?
It also remains an open question whether silent stable ranking can be achieved in \(o(n^2)\) time using only \(n\) rank states.
\item \textbf{More applications.} How does the input-change bound in
Theorem~\ref{maj:rate} depend on a relative bias \(\gamma\) tending to
zero? Undecided-state dynamics could replace cancellation and broadcast
\cite[Observation~17]{PhaseClock}. The analysis would have to control
the bias during handovers as well as during the common interval.
Repeated sampling, aggregation and tracking
a marked population seem to fit the same interface, and the clock may
support the clock hierarchies of Kosowski and Uzna\'nski~\cite{KUFast}
or give recovery after arbitrary faults to the Monte Carlo
constructions of~\cite{Parity}. Which applications admit a general
clock-substitution theorem?
\item \textbf{Practical constants.} For exact size information,
\(g=h=c=1\) and \(d=6\), we have \(B_{\rm col}=48\).
Even the collection term alone in the sufficient choice of
Section~\ref{sec:clockassembly} gives
\(q\ge 1+\lceil(2+2(48+1+1)+6)/0.11\rceil=983\).
How far can sharper delay and recovery estimates reduce this proof
constant? 
\end{enumerate}

\paragraph{Acknowledgements.}
Leszek G\k{a}sieniec gratefully acknowledges the support of
OpenAI through a research grant providing access to advanced
AI models under the \emph{ChatGPT for Academic Researchers}
programme.

\paragraph{Use of generative AI.}

The main structural ideas and protocol designs are the authors’ own contributions. The authors used ChatGPT (OpenAI) to assist in exploring research ideas, developing and verifying mathematical arguments, and drafting and refining the manuscript. Claude (Anthropic) was used to assist in reviewing proofs, checking consistency and related work, and improving the presentation. The authors retain full responsibility for the correctness and originality of the results and for the final content of the paper.

\bibliographystyle{plainnat}
\bibliography{references}

\clearpage
\appendix
\section{Diagrammatic guide to the constructions and proofs}\label{app:diagrams}

The diagrams are explanatory views of the transition rules and
stopping arguments.
Arrows in a transition diagram denote state changes; arrows in a proof
map denote logical dependencies.

\subsection{The buffer kernel and its three estimates}
\begin{figure}[ht]
\centering
\begin{tikzpicture}[
 box/.style={draw=accent,rounded corners,fill=accent!5,align=center,
 text width=5.7cm,inner sep=7pt,font=\small},
 arr/.style={-{Latex},thick,draw=accent}]
\node[box] (e) at (0,0) {Equal levels in one stage\\\(X_{j,r}+X_{j,r}\), \(r<M\)};
\node[box] (eo) at (7,0) {Promotion and reset\\\(X_{j,r+1}+X_{j,0}\)};
\node[box] (d) at (0,-1.65) {Unequal levels in one stage\\\(X_{j,r}+X_{j,s}\), \(r\ne s\)};
\node[box] (do) at (7,-1.65) {Both reset\\\(2X_{j,0}\)};
\node[box] (s) at (0,-3.3) {Different stages\\\(X_{a,r}+X_{b,s}\), \(a<b\)};
\node[box] (so) at (7,-3.3) {One stage beyond the lower input\\\(2X_{a+1,0}\)};
\node[box] (t) at (0,-4.95) {Two top levels at stage \(q\)\\\(2X_{q,M}\)};
\node[box] (to) at (7,-4.95) {Emission and a reset\\\(X^++X_{q,0}\)};
\foreach \a/\b in {e/eo,d/do,s/so,t/to} \draw[arr] (\a)--(\b);
\node[box,text width=12.7cm] (life) at (3.5,-6.7)
 {An agent leaves a positive level at its next interaction\\
 \(\displaystyle\cL N_r=\frac{N_{r-1}(N_{r-1}-1)}{n-1}-2N_r\)};
\node[box,text width=3.7cm] (upper) at (-1,-8.65)
 {Upper profile\\\(N_M\le n^{1-\eta}\)};
\node[box,text width=3.7cm] (lower) at (3.5,-8.65)
 {Full-stage lower profile\\\(N_M\ge n^{0.51}\) or advance};
\node[box,text width=3.7cm] (sparse) at (8,-8.65)
 {Sparse stage\\no advances};
\foreach \a in {upper,lower,sparse} \draw[arr] (life.south)--(\a.north);
\node[box,text width=3.7cm] (delay) at (-1,-10.4)
 {Fresh delay\\Lemma~\ref{lem:delay}};
\node[box,text width=3.7cm] (complete) at (3.5,-10.4)
 {Pure-colour completion\\Lemma~\ref{lem:completion}};
\node[box,text width=3.7cm] (silent) at (8,-10.4)
 {Minority stops emitting\\Lemma~\ref{lem:minority}};
\draw[arr] (upper)--(delay);\draw[arr] (lower)--(complete);
\draw[arr] (sparse)--(silent);
\end{tikzpicture}
\caption{The buffer rules, the lifetime identity, and the three
estimates derived from it. Two top-level agents at a stage below \(q\)
send the initiator to the next stage.}
\end{figure}
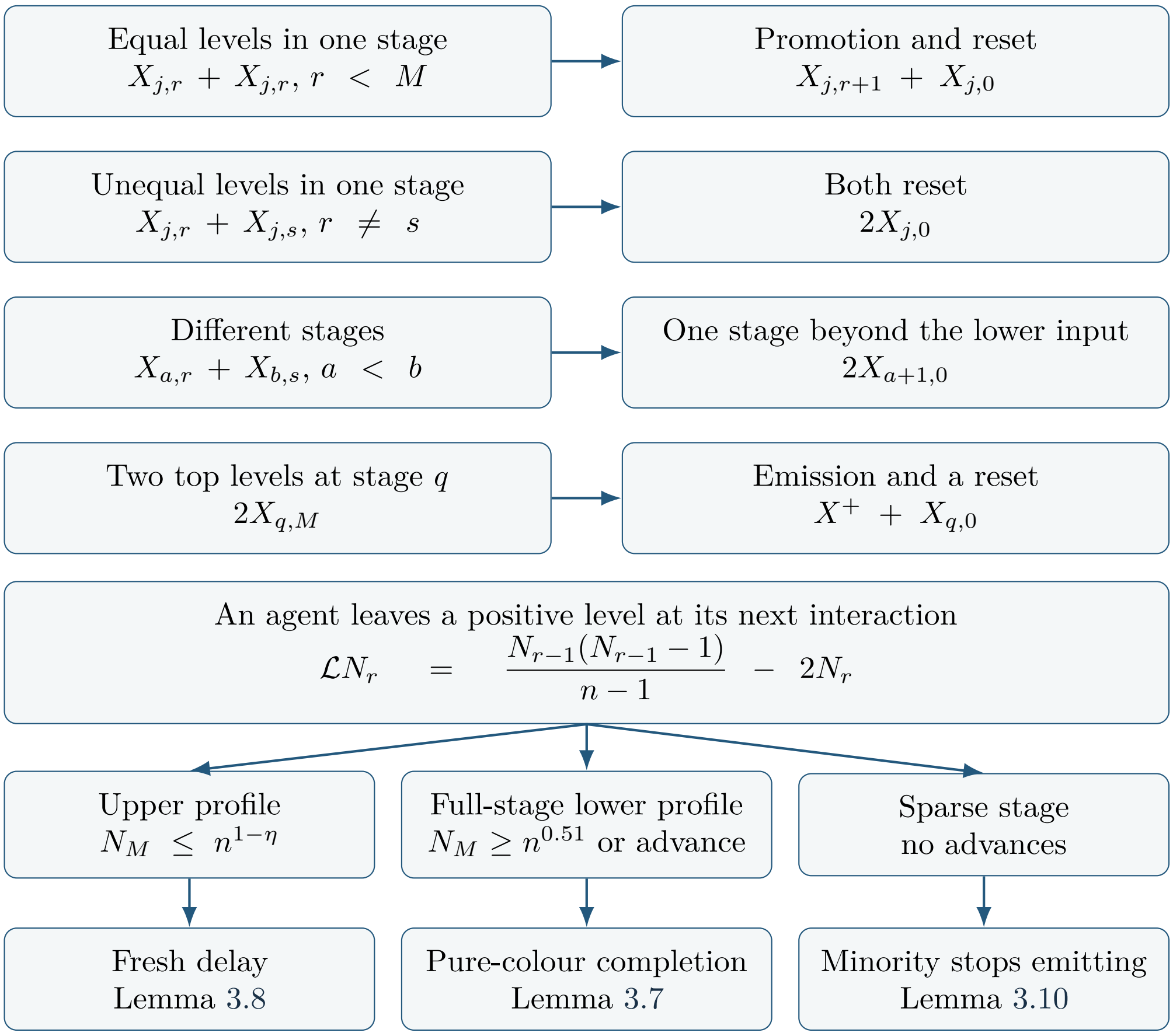

The upper profile is used throughout; the lower profile only while
one stage holds every agent, until its first advance. The sparse-stage
estimate bounds the expected number of advances. 
Outside the same-colour
buffer, (I2) places every buffer output at the entry of its colour,
including an output created by two plain inputs.

\clearpage
\subsection{Normal clock operation and the recovery colours}

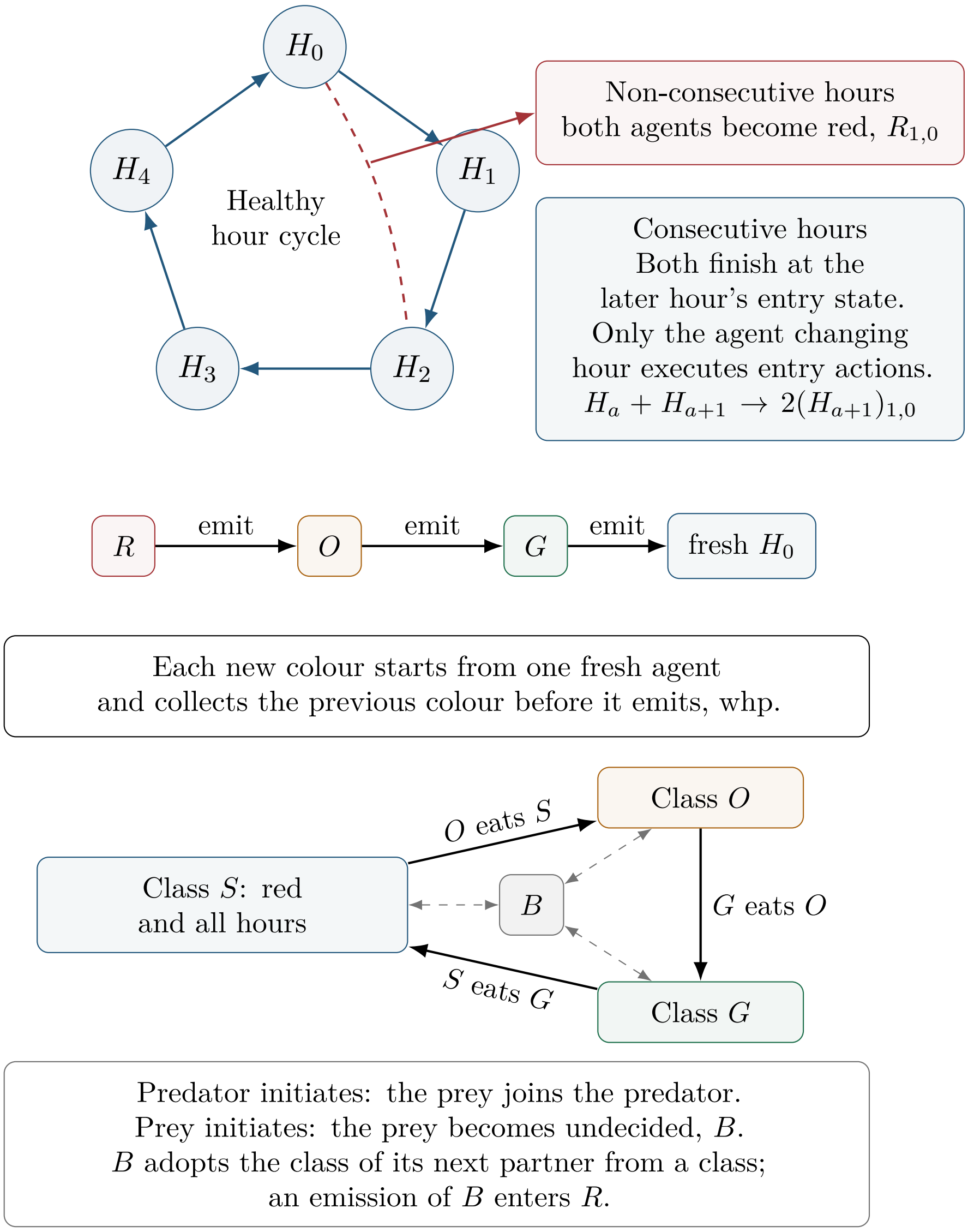
\begin{figure}[ht]
\noindent\par\smallskip
\centering
\begin{tikzpicture}[
 hour/.style={circle,draw=accent,fill=accent!7,minimum size=10mm},
 box/.style={draw,rounded corners,align=center,inner sep=7pt,font=\small},
 arr/.style={-{Latex},thick}]
\node[hour] (h0) at (0,2) {\(H_0\)};
\node[hour] (h1) at (2.1,0.5) {\(H_1\)};
\node[hour] (h2) at (1.3,-1.9) {\(H_2\)};
\node[hour] (h3) at (-1.3,-1.9) {\(H_3\)};
\node[hour] (h4) at (-2.1,0.5) {\(H_4\)};
\foreach \a/\b in {h0/h1,h1/h2,h2/h3,h3/h4,h4/h0}
 \draw[arr,accent] (\a)--(\b);
\node[align=center,font=\small] at (-0.35,-0.1)
 {Healthy\\hour cycle};
\draw[dashed,bufred,thick] (h0) to[bend left=12] (h2);
\node[box,draw=bufred,fill=bufred!5,text width=4.7cm] (alarm) at (5.4,1.2)
 {Non-consecutive hours\\both agents become red, \(R_{1,0}\)};
\draw[arr,bufred] (0.8,0.6)--(alarm.west);
\node[box,draw=accent,fill=accent!5,text width=4.7cm] at (5.4,-1.3)
 {Consecutive hours\\
 Both finish at the\\later hour's entry state.\\
 Only the agent changing hour executes entry actions.\\
 \(H_a+H_{a+1}\to2(H_{a+1})_{1,0}\)};
\node[box,draw=bufred,fill=bufred!5] (r) at (-2.2,-4.05) {\(R\)};
\node[box,draw=buforange,fill=buforange!6] (o) at (0.3,-4.05) {\(O\)};
\node[box,draw=bufgreen,fill=bufgreen!6] (g) at (2.8,-4.05) {\(G\)};
\node[box,draw=accent,fill=accent!5] (h) at (5.3,-4.05) {fresh \(H_0\)};
\draw[arr] (r)--node[above,font=\small]{emit}(o);
\draw[arr] (o)--node[above,font=\small]{emit}(g);
\draw[arr] (g)--node[above,font=\small]{emit}(h);
\node[box,text width=10cm] at (1.6,-5.75)
 {Each new colour starts from one fresh agent\\and collects the previous colour before it emits, whp.};
\node[box,draw=accent,fill=accent!5,text width=4cm] (s) at (-1,-8.4)
 {Class \(S\): red and all hours};
\node[box,draw=buforange,fill=buforange!6,text width=2cm] (om) at (4.8,-7.1) {Class \(O\)};
\node[box,draw=bufgreen,fill=bufgreen!6,text width=2cm] (gm) at (4.8,-9.7) {Class \(G\)};
\draw[arr] (s)--node[above,sloped,font=\small]{\(O\) eats \(S\)}(om);
\draw[arr] (om)--node[right,font=\small]{\(G\) eats \(O\)}(gm);
\draw[arr] (gm)--node[below,sloped,font=\small]{\(S\) eats \(G\)}(s);
\node[box,draw=black!55,fill=black!5] (b) at (2.75,-8.4) {\(B\)};
\foreach \c in {s,om,gm}
 \draw[{Latex}-{Latex},dashed,black!55] (\c)--(b);
\node[box,draw=black!55,text width=10cm] at (1.6,-11.3)
 {Predator initiates: the prey joins the predator.\\
 Prey initiates: the prey becomes undecided, \(B\).\\
 \(B\) adopts the class of its next partner from a class;\\
 an emission of \(B\) enters \(R\).};
\end{tikzpicture}
\caption{The clock for \(k=5\): the cycle of hours, the reset cascade
(emission order), and split capture: the predator relation between the
three classes and the undecided colour \(B\).}
\end{figure}

When a predator and its prey interact, the prey joins the predator if
the predator initiates, and becomes undecided otherwise; an undecided
agent adopts the colour of its next partner from a class. Every
interaction between different colours also erases both buffers.

\clearpage
\subsection{Global recovery: sources disappear before extinction is used}

\begin{figure}[H]
\centering
\begin{tikzpicture}[
 box/.style={draw=accent,rounded corners,fill=accent!4,align=center,
 text width=10.8cm,inner sep=7pt,font=\small},
 small/.style={box,text width=5.5cm},
 arr/.style={-{Latex},thick,draw=accent},node distance=6mm]
\node[box] (prep) {Arbitrary configuration\\
 Top cap holds; \(B\le0.15n\); \(B\) does not emit};
\node[box,below=of prep] (window)
 {Tag old and fresh agents in the protected window \(W\)\\
 Stop at the first fresh arrival to stage \(q\),\\
 or at preparation failure.\\
 Before the stop, a class without old agents does not emit};
\node[box,below=of window] (three) {Three old classes\\
 \(\sum_i\Phi(M_i)\) has drift at most \(-2\)};
\node[box,below=of three] (two) {Two old classes \(i,i+1\)\\
 \(P_2=\Phi(M_i)+\tfrac32\Phi(M_{i+1})+\Phi(N_i)\)};
\node[box,below=of two] (one) {One old class \(i\)\\
 \(P_1=\Phi(M_i)+\tfrac32\Phi(N_{i-1})+\tfrac34\Phi(N_i)\)};
\node[small,below=11mm of one,xshift=-3.1cm] (zero)
 {No old agents remain\\nothing emits before the stop};
\node[small,below=11mm of one,xshift=3.1cm] (absent)
 {Class \(i-1\) has died\\and is not re-created};
\node[small,below=of zero] (engine)
 {Extinction of a class\\\(\Psi_*-\epsilon_0\log(V+\kappa/n)\)};
\node[small,below=of absent] (collect)
 {Two-class collection\\Prey and undecided agents clear};
\node[box,below=12mm of engine,xshift=3.1cm] (single)
 {One active class; possibly undecided agents\\Reset cascade, or checking the hours (an alarm leads to the cascade)};
\foreach \a/\b in {prep/window,window/three,three/two,two/one,zero/engine,absent/collect}
 \draw[arr] (\a)--(\b);
\draw[arr] (one)--(zero);\draw[arr] (one)--(absent);
\draw[arr] (engine)--(collect);
\draw[arr] (collect)--(single);
\end{tikzpicture}
\caption{Order of the recovery proof (Section~\ref{sec:recovery}).
Phases without old classes are skipped, and the engine is used only
after all emissions have stopped. Each potential gives an \(O(\log n)\)
deadline.}
\end{figure}
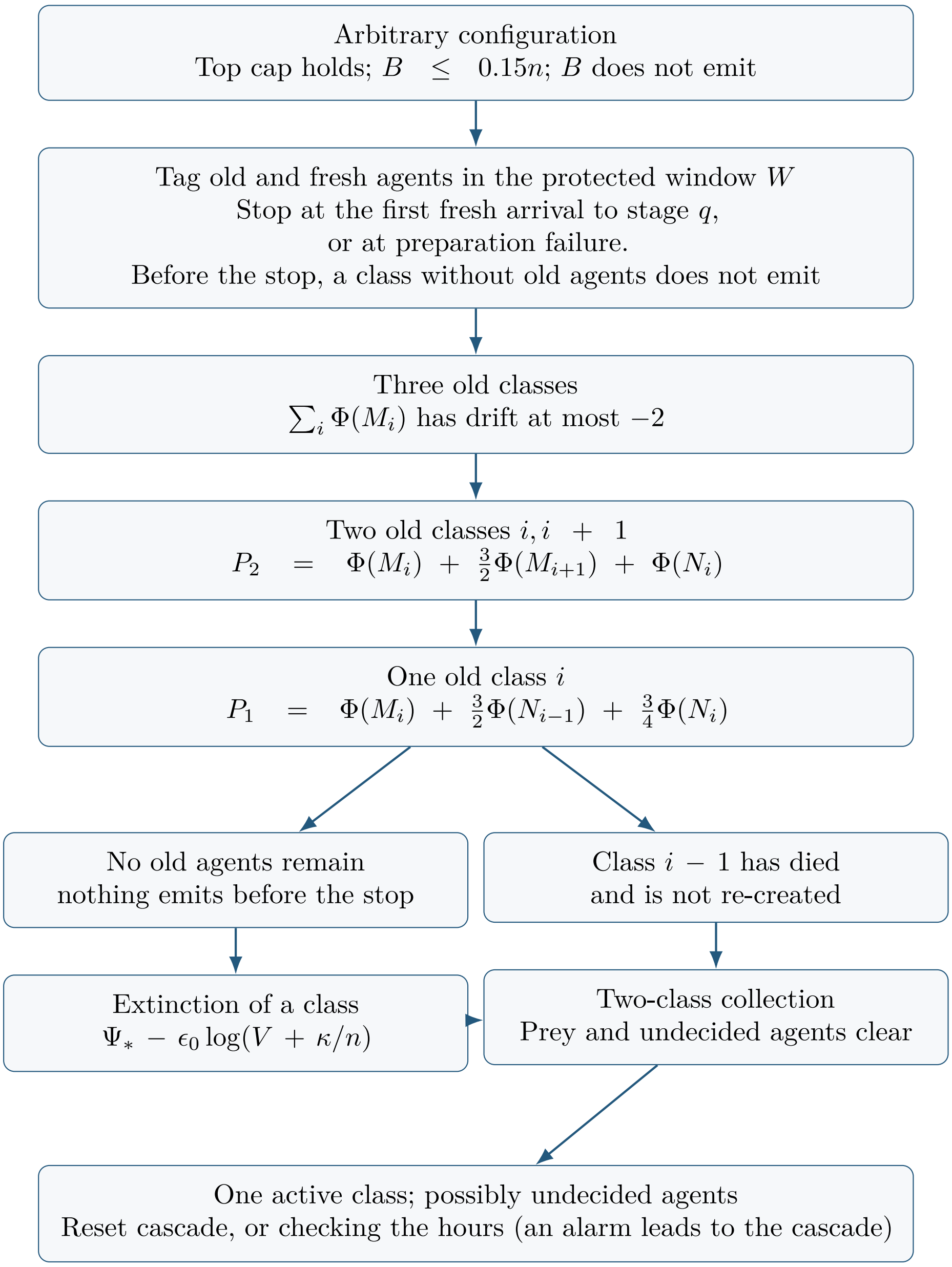

Away from the centre, \(\cL\Psi_*\le-0.42V+O(1/n)\); near it,
\(\cL\log(V+\kappa/n)\ge c_G>0\). The combination
\(\Psi_*-\epsilon_0\log(V+\kappa/n)\) has a negative drift whenever all
three classes are present; the shift \(\kappa/n\) keeps the logarithm
finite at the exact centre, where only the noise moves the
configuration.
Erasure makes a zero count of old agents absorbing. The fresh-delay
estimate bounds the probability of a fresh-tagged arrival at stage \(q\)
during \(W\). Before the stop, a class without old agents cannot emit.

\clearpage

\subsection{Ranking: the empty-tree interface and cumulative capacity}
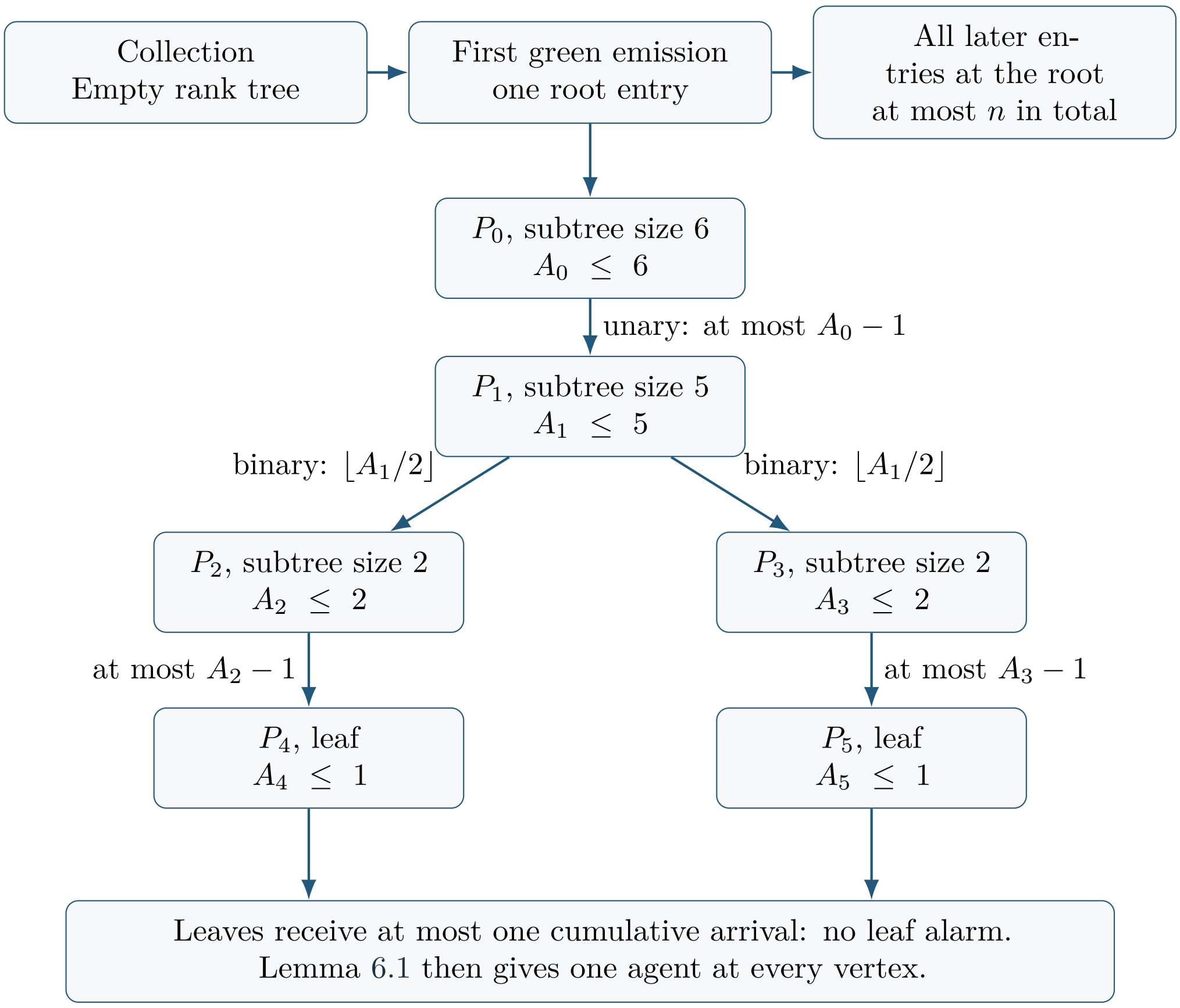
\begin{figure}[H]
\centering
\begin{tikzpicture}[
 box/.style={draw=accent,rounded corners,fill=accent!4,align=center,
 text width=3.7cm,inner sep=6pt,font=\small},
 tree/.style={draw=accent,rounded corners,fill=accent!4,align=center,
 text width=3.1cm,inner sep=6pt,font=\small},
 arr/.style={-{Latex},thick,draw=accent}]
\node[box] (reset) at (-4.6,0) {Collection\\Empty rank tree};
\node[box] (release) at (0,0) {First green emission\\one root entry};
\node[box] (entry) at (4.6,0) {All later entries at the root\\at most \(n\) in total};
\draw[arr] (reset)--(release);\draw[arr] (release)--(entry);
\node[tree] (root) at (0,-2) {\(P_0\), subtree size 6\\\(A_0\le6\)};
\node[tree] (child) at (0,-3.8) {\(P_1\), subtree size 5\\\(A_1\le5\)};
\node[tree] (left) at (-3.2,-5.8) {\(P_2\), subtree size 2\\\(A_2\le2\)};
\node[tree] (right) at (3.2,-5.8) {\(P_3\), subtree size 2\\\(A_3\le2\)};
\node[tree] (leafl) at (-3.2,-7.8) {\(P_4\), leaf\\\(A_4\le1\)};
\node[tree] (leafr) at (3.2,-7.8) {\(P_5\), leaf\\\(A_5\le1\)};
\draw[arr] (release)--(root);
\draw[arr] (root)--node[right,font=\small]{unary: at most \(A_0-1\)}(child);
\draw[arr] (child)--node[above left,font=\small]{binary: \(\lfloor A_1/2\rfloor\)}(left);
\draw[arr] (child)--node[above right,font=\small]{binary: \(\lfloor A_1/2\rfloor\)}(right);
\draw[arr] (left)--node[left,font=\small]{at most \(A_2-1\)}(leafl);
\draw[arr] (right)--node[right,font=\small]{at most \(A_3-1\)}(leafr);
\node[box,text width=11.5cm] (cleared) at (0,-10)
 {Leaves receive at most one cumulative arrival: no leaf alarm.\\
 Lemma~\ref{lem:rankdeadline} then gives one agent at every vertex.};
\draw[arr] (leafl.south)--(leafl.south |- cleared.north);
\draw[arr] (leafr.south)--(leafr.south |- cleared.north);
\end{tikzpicture}
\caption{The perfectly balanced tree with six vertices, which has
unary and binary vertices. \(A_v\) counts all arrivals at \(v\), not
the current occupancy. The cumulative-arrival invariant is recalled in Section~\ref{sec:rankbounds}.}
\end{figure}

After the cascade, rank agents cannot leave the tree before a leaf
alarm, and the root-capacity invariant excludes that alarm. From an
arbitrary configuration of rank agents, capacity need not hold;
Lemma~\ref{lem:rankdeadline} gives a correct ranking or an alarm within
\(O(n\log n)\) time, and the alarm starts a reset cascade.

\clearpage

\subsection{Leader election: refresh, reduce, and retain}
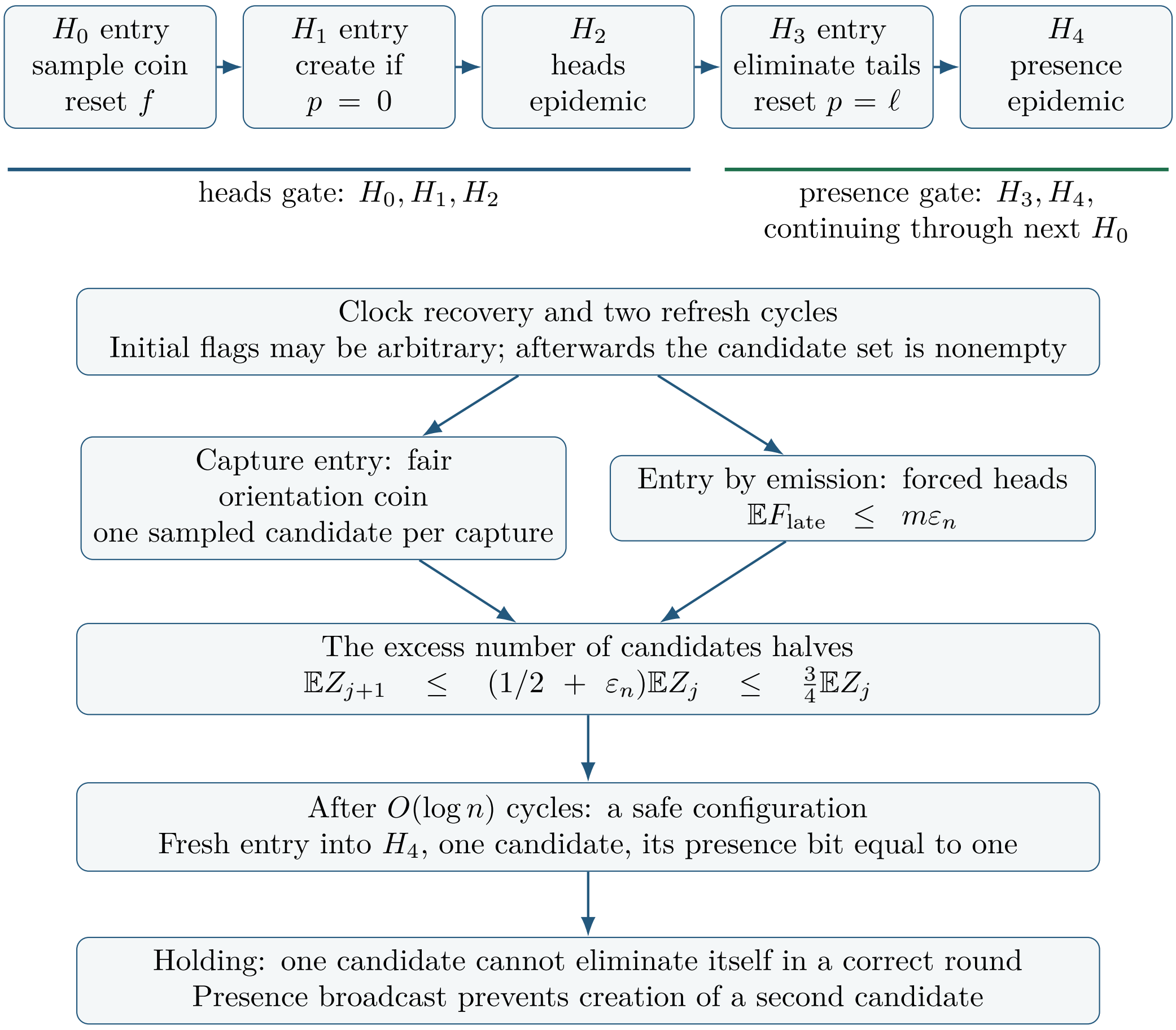
\begin{figure}[ht]
\centering
\begin{tikzpicture}[
 phase/.style={draw=accent,fill=accent!5,rounded corners,align=center,
 text width=2.2cm,inner sep=4pt,font=\small},
 box/.style={phase,text width=11.7cm},
 arr/.style={-{Latex},thick,draw=accent}]
\node[phase] (h0) at (-5.6,0) {\(H_0\) entry\\sample coin\\reset \(f\)};
\node[phase] (h1) at (-2.8,0) {\(H_1\) entry\\create if\\\(p=0\)};
\node[phase] (h2) at (0,0) {\(H_2\)\\heads\\epidemic};
\node[phase] (h3) at (2.8,0) {\(H_3\) entry\\eliminate tails\\reset \(p=\ell\)};
\node[phase] (h4) at (5.6,0) {\(H_4\)\\presence\\epidemic};
\foreach \a/\b in {h0/h1,h1/h2,h2/h3,h3/h4} \draw[arr] (\a)--(\b);
\draw[accent,very thick] (-6.8,-1.2)--(1.2,-1.2);
\node[below,font=\small] at (-2.8,-1.2) {heads gate: \(H_0,H_1,H_2\)};
\draw[bufgreen,very thick] (1.6,-1.2)--(6.8,-1.2);
\node[below,font=\small,align=center] at (4.2,-1.2) {presence gate: \(H_3,H_4\),\\continuing through next \(H_0\)};
\node[box] (warm) at (0,-3.1) {Clock recovery and two refresh cycles\\
 Initial flags may be arbitrary; afterwards the candidate set is nonempty};
\node[phase,text width=5.4cm] (fair) at (-3.1,-5.05)
 {Capture entry: fair orientation coin\\one sampled candidate per capture};
\node[phase,text width=5.4cm] (forced) at (3.1,-5.05)
 {Entry by emission: forced heads\\\(\E F_{\rm late}\le m\varepsilon_n\)};
\node[box] (contract) at (0,-7.05)
 {The excess number of candidates halves\\\(\displaystyle\E Z_{j+1}\le(1/2+\varepsilon_n)\E Z_j\le\tfrac34\E Z_j\)};
\node[box] (safe) at (0,-8.9)
 {After \(O(\log n)\) cycles: a safe configuration\\
 Fresh entry into \(H_4\), one candidate, its presence bit equal to one};
\node[box] (hold) at (0,-10.7)
 {Holding: one candidate cannot eliminate itself in a correct round\\
 Presence broadcast prevents creation of a second candidate};
\draw[arr] (warm)--(fair);\draw[arr] (warm)--(forced);
\draw[arr] (fair)--(contract);\draw[arr] (forced)--(contract);
\draw[arr] (contract)--(safe);\draw[arr] (safe)--(hold);
\end{tikzpicture}
\caption{Loose leader election (Section~\ref{sec:loose}). Several
emitters with forced heads are allowed; only their expected number
enters the halving bound, and the holding argument does not use it.}
\end{figure}

\clearpage

\section{Adaptive majority by clock substitution}\label{app:majority}

In \emph{adaptive majority} \cite{PhaseClock}, each agent holds an
input opinion \(+\), \(-\) or none, and the inputs may change over
time. Whenever sufficiently many agents hold an opinion and one side
leads by a fixed fraction of them, every agent must output the current
majority. The protocol repeatedly samples the inputs and refreshes
its outputs. The main difficulty is that agents sample and publish at
different times. In particular, the sampled vector need never have
occurred as an input vector.

Berenbrink et al.\ \cite[Section~6 and Algorithm~1]{PhaseClock} solve
this problem with a phase clock and three opinion variables of
constant size. In every round, each agent samples its input, the
decided opinions spread over the whole population by a P\'olya urn,
opposite opinions cancel, and the surviving opinion is broadcast and
published. We use the same opinion operations with the
\(O(\log\log n)\)-state clock of Theorem~\ref{thm:mainclock}.
We first prove that one computation succeeds for a sufficiently
biased sample. We then relate the sample to the inputs at every
time when its result is displayed. Finally, we determine how the
allowable input-change rate depends on the minimum support and prove
a matching state lower bound even for constant inputs.

\subsection{Inputs, protocol, and result}\label{maj:model}
Each agent has an external input $I\in\{+,-,\bot\}$, a working opinion
$w\in\{+,-,\bot\}$, and an output $o\in\{+,-,\bot\}$. Before an
interaction, a nonanticipating environment may change at most one input,
with conditional probability at most $\lambda/n$, where $\lambda\ge0$
is fixed. The changed agent and its new input may depend on the complete
past. Conditional on that past and the input update, the next ordered
pair is uniform. Inputs never overwrite the clock, $w$, or $o$ directly.
The rate bound is population-wide, per interaction. We index
configurations by completed interactions and measure time in units
of \(n\) interactions. An agent reads its updated input if it samples
in that interaction. We assess service after every step, including
steps in which some agents publish and others retain their outputs.

Write $s=n_++n_-$ and $\Delta=n_+-n_-$ for the current decided input
support and difference. For fixed $0<\gamma<1$, call an input vector
\emph{significant} if
\begin{equation}\label{maj:significant}
 s\ge\alpha\log n,\qquad |\Delta|\ge\gamma s.
\end{equation}
Correct service requires every output to equal $\operatorname{sign}(\Delta)$
at significant inputs. At other inputs any output is allowed. In
particular, a significant input need not have been significant for
any preceding interval.

Use seven hours and the four recovery colours of
Definition~\ref{def:phaseclock}. The clock does not read $I,w,o$.
\begin{center}\small
\begin{tabular}{@{}clp{.68\textwidth}@{}}
\toprule
Hour & Role & Application action\\
\midrule
$H_0$ & Sample & On entry, set $w\leftarrow I$.\\
$H_1$ & Amplify & An undecided initiator copies the responder's $w$.\\
$H_2$ & Gap & No opinion operation.\\
$H_3$ & Cancel & Opposite decided working opinions both become $\bot$.\\
$H_4$ & Gap & No opinion operation.\\
$H_5$ & Broadcast & An undecided initiator copies the responder's $w$.\\
$H_6$ & Publish & On entry, set $o\leftarrow w$.\\
\bottomrule
\end{tabular}
\end{center}
The initiator's \emph{pre-interaction} hour selects the opinion operation;
the responder's hour is unrestricted. Perform that operation first, then
the clock transition, and finally the entry assignments for \emph{each}
participant whose hour changes into $H_0$ or $H_6$. A stage or level reset
within an hour is not an entry. Recovery-colour initiators select no
opinion operation. Outputs are retained between publication entries.
These conventions define the protocol even when its clock is faulty.

\begin{theorem}[Adaptive majority]\label{thm:majority}
Fix $g,h>0$, $0<\gamma<1$, $\lambda\ge0$, and the size-approximation
constants of Theorem~\ref{thm:mainclock}. There are fixed $q,\alpha,C$
such that the protocol uses $297qL=O(\log\log n)$ states, including
the input, and satisfies the following uniformly over all initial
configurations and admissible environments.
\begin{enumerate}[label=(\roman*)]
\item With probability $1-O(n^{-g})$, every output is correct at every
significant input in $[C\log n,C\log n+n^h]$.
\item The safe set of Definition~\ref{maj:safe} is reached within
$C\log n$ time with probability \(1-O(n^{-g})\) and in expected $O(\log n)$ time.
\item From every safe configuration, correct service holds for $n^h$
time with probability $1-O(n^{-g})$.
\end{enumerate}
The writable-state count, excluding the external input, is $99qL$.
\end{theorem}
Theorem~\ref{maj:lower} shows that this writable-state count is
asymptotically optimal.

\subsection{The substitution interface}

Two details matter when implementing the operations of
\cite[Algorithm~1]{PhaseClock}. First, the new clock can use the
responder's state to decide whether the initiator advances. Selecting
the operation by the initiator's \emph{old} hour keeps the responder
uniform among the other agents. Restricting copying to responders
in the same hour could bias the sample. Second, the clock can move
either participant. Applying entry assignments to both ensures that
an agent samples and publishes even when it enters as a responder.

A round begins at a fresh clean entry into $H_0$. For an abstract initial
configuration, additionally require $w=I$ for every agent already in
$H_0$, and count those as samples at the initial time. Every other agent
samples upon its entry. Write $\widehat I$ for the resulting sampled
vector. This application-level initial condition holds at an actual first
$H_0$ entry of a clean cycle; it is not implied by clock freshness alone.

\begin{lemma}[Clock interface]\label{maj:interface}
For every fixed $c,d>0$, choose $q$ sufficiently large. From a round
start with the preceding initial condition, with probability
$1-O(n^{-d})$ the following hold:
\begin{enumerate}[label=(\roman*)]
\item all agents sample before amplification, and the working vector
at the first $H_1$ entry is $\widehat I$;
\item amplification, cancellation, and broadcasting are separated,
and each has a common whole-population interval of length $c\log n$;
\item the first publication follows the common $H_5$ interval.
Every agent publishes exactly once before the next round. If all
working opinions agree by the end of that interval, every publication
copies the common opinion;
\item the next first $H_0$ entry occurs within $D_{\rm cyc}\log n$, where
$D_{\rm cyc}=14C_{\rm ph}$ with the choice below.
\end{enumerate}
The same interface holds for a polynomial horizon after increasing the
local confidence exponent.
\end{lemma}
\begin{proof}
Apply Theorem~\ref{thm:clean} with working interval constant \(2c+1\)
and local exponent \(d\). For each hour start its common interval
when the last agent of the preceding hour leaves. This is a stopping
time, as is the first appearance of the hour. In the Poisson embedding
of Section~\ref{sec:tools}, the next \((2c+1)\log n\) time after the
former contains at least \(\lceil cn\log n\rceil\) interactions, and
the next \(C_{\rm ph}\log n\) time after the latter contains at most
\(2C_{\rm ph}n\log n\) interactions, except with probability
\(e^{-\Omega(n\log n)}\). Count a premature exit as a failure.
The seven upper bounds give (iv) in the discrete scheduler.

Each agent passes through the hours in order. All \(H_6\) agents
enter \(H_0\) before \(H_1\) appears. The interaction creating \(H_1\)
has an \(H_0\) initiator and hence performs no amplification. This
proves (i). While two adjacent hours coexist, \(H_2\) and \(H_4\)
separate the three operations, including changes to responders.
Thus each operation runs alone and has a common interval as in (ii).
All agents enter \(H_6\) after the common \(H_5\) interval and before
the next \(H_0\) entry. Any remaining broadcasts preserve unanimity,
which proves (iii). A union bound over consecutive handovers gives
the polynomial-horizon assertion.
\end{proof}

\Needspace{8\baselineskip}
\begin{theorem}[Clock replacement for one majority computation]
\label{maj:round}\label{maj:replacement}
Use the above opinion operations and entry conventions with any
opinion-blind clock satisfying Lemma~\ref{maj:interface}(i)--(iii)
on valid executions. Every initiator selects the prescribed operation
during its common interval. The first enabling of amplification and
the starts of the common intervals are stopping times. Premature exits
count as interface failures.

For fixed \(\beta,d>0\) choose \(\alpha_0,c\) as in the proof and
require common intervals of length \(c\log n\). Condition on the
history when amplification is first enabled. If \(\widehat I\) has
majority count \(a\ge\alpha_0\log n\) and minority count \(b\) with
\(a\ge(1+\beta)b\), the conditional probability that the interface
remains valid and some agent publishes an opinion different from the
sampled majority is \(O(n^{-d})\).
\end{theorem}
\begin{proof}
We give the three estimates of \cite[Lemmas~14--16]{PhaseClock}
for the present scheduler, allowing the same interaction to update
both the clock and the opinions. Assume the sampled majority is
positive. Write \(s=a+b\), \(\rho=\beta/(2+\beta)\), so that
\(a/s\ge(1+\rho)/2\). Let \(m_+,m_-\) be the working counts and
\(z=m_++m_-\).

\emph{Amplification during handovers.}
An eligible undecided initiator sees a uniformly random responder.
Conditional on the responder being decided, the probability of copying
\(+\) is \(m_+/z\), even if the clock states and opinions are correlated.
This determines the sequence of signs copied in successful interactions,
including those before the common interval. To see this, first expose
the initiator and whether the responder is decided. On a successful
copy, use a fresh uniform random variable to select the sign, then
choose a uniform responder of that sign. This samples the correct pair
and couples the copies to successive draws of a P\'olya urn. Complete
the urn with unused draws if the operation stops early.

Let \(X_j\) be the positive fraction when the urn has size \(j\).
The process starts at \(X_s=a/s\), and
\(X_{j+1}-X_j=(B_j-X_j)/(j+1)\), where \(B_j\) is conditionally
Bernoulli with mean \(X_j\). Thus \(X_j\) is a martingale with jumps
bounded by \(1/(j+1)\). Since
\(\sum_{j=s}^{n-1}(j+1)^{-2}\le1/s\), Azuma's inequality gives
\[
 \PP\{X_n<a/s-\rho/4\}\le \exp(-\rho^2s/32).
\]
This is at most \(n^{-d}\) for \(\alpha_0\ge32(d+1)/\rho^2\).
The same estimate follows from the urn concentration bound
of~\cite[Theorem~1, full version]{Polya}. If \(b=0\) or \(s=n\)
the final urn fraction is deterministic.

\emph{Completion of copying.}
At the start of each common interval, run the corresponding operation
on the next \(M=\lceil cn\log n\rceil\) pairs, continuing it in an
auxiliary process if the clock exits early. The future pairs are
uniform given the history at this stopping time. On a valid interval
the auxiliary process agrees with the protocol throughout these steps.
This bounds the probability of failure together with a valid interval
without conditioning on future clock behaviour.

In a common copying interval, \(z\ge1\) increases by one with
probability \(z(n-z)/(n(n-1))\) per step. For \(Y(z)=(n-z)/z\)
and next count \(z'\), this gives
\[
 \E[Y(z')\mid z]
 =Y(z)\left(1-\frac{z}{(n-1)(z+1)}\right)
 \le Y(z)\left(1-\frac1{2(n-1)}\right).
\]
Initially \(Y\le n-1\), and \(Y\ge1/(n-1)\) until completion.
The probability of incomplete copying after \(M\) steps is therefore
at most \((n-1)^2 e^{-M/(2(n-1))}\le n^{-d}\) for \(c\ge2(d+2)\).
On completion the positive fraction equals \(X_n\). Outside the urn
error event, \(m_+-m_-\ge\rho n/2\).

\emph{Cancellation and broadcast.}
Every cancellation, including one during a handover, preserves
\(m_+-m_-\). Thus \(m_+\ge\rho n/2\). During the common cancellation
interval, each remaining negative agent disappears in the next step
with probability \(2m_+/(n(n-1))\ge\rho/(n-1)\).
The probability that any remain after \(M\) steps is at most
\(ne^{-\rho M/(n-1)}\le n^{-d}\) for \(c\ge(d+1)/\rho\).
Only positive opinions can now spread. Applying the copying estimate
again during the common broadcast interval gives unanimity before
publication. It persists until all agents publish. Taking
\(c\ge\max\{2(d+2),(d+1)/\rho\}\) and adding the four error
probabilities proves the claim.
\end{proof}

\subsection{Changing inputs, recovery, and holding}
Write \(T_i\) for the start of round \(i\), the first entry into \(H_0\)
in its cycle, and \(\widehat I_i\) for its sample. An output written by
round \(i\) may persist during part of round \(i+1\). Thus we need a
bound on input changes over two cycles, starting at any step.

\begin{lemma}[Change budget and margin]\label{maj:margin}
Over a horizon of \(n^{h+1}\) time, with probability \(1-O(n^{-g-2})\)
every interval of length \(2D_{\rm cyc}\log n\) contains at most
\(K=\lceil\kappa\log n\rceil\) input changes, for a sufficiently
large constant \(\kappa\).

For any integer \(K\ge0\), if a vector has support \(s>0\),
\(|\Delta|\ge\gamma s\) and \(K\le\gamma s/16\), every vector at
Hamming distance at most \(2K\) from it has the same majority,
support at least \(s/2\) and relative bias at least \(\gamma/2\).
\end{lemma}
\begin{proof}
For \(m\) interactions and their number \(J\) of input changes, let
\(r\) bound the conditional probability of a change per interaction.
Iterating the conditional bound gives, uniformly over the past,
\[
 \E e^J\le (1+r(e-1))^m\le \exp((e-1)mr),\qquad
 \PP(J>K)\le \exp((e-1)mr-K).
\]
Take \(m=\lceil2D_{\rm cyc}n\log n\rceil+1\) and \(r=\lambda/n\).
Choosing
\(\kappa\ge(e-1)(2D_{\rm cyc}+1)\lambda+g+h+5\)
and summing over at most \(1+n^{h+2}\) starting steps proves the
first assertion. This covers intervals chosen by the clock even when
the environment uses the interaction history.

For the margin assertion suppose \(\Delta>0\).
Changing at most $2K$ coordinates gives support
between $s-2K$ and $s+2K$, and difference at least $\gamma s-4K$.
Since $K\le\gamma s/16$,
the new support is at least $s/2$ and its relative bias is at least
$(3\gamma/4)/(1+\gamma/8)\ge\gamma/2$. The other sign is symmetric.
\end{proof}

Choose $d>g+h+10$, then $\alpha_0,c$ from Theorem~\ref{maj:replacement} with
$\beta=\gamma$. Choose \(q\) large enough for both Lemma~\ref{maj:interface}
and Theorem~\ref{thm:mainclock} with confidence exponent \(g+2\)
and holding exponent \(h+1\). This fixes \(D_{\rm cyc}\), and hence
we can choose \(\kappa\).
Finally take
\[
 \alpha\ge\max\{8\alpha_0,\,32(\kappa+1)/\gamma\}.
\]
At a significant input this ensures \(K\le\gamma s/16\).
Every vector within \(2K\) coordinates has majority count
\(a\ge(\alpha/4)\log n\). Its minority count \(b\) satisfies
\(a\ge(1+\gamma/2)b/(1-\gamma/2)\ge(1+\gamma)b\).
Thus the computation bound applies, including when \(b=0\).
No timer constant depends on this last choice of \(\alpha\).

\begin{definition}[Safe majority start]\label{maj:safe}
A configuration is safe if its clock is a fresh clean entry into $H_0$,
each $H_0$ agent satisfies $w=I$, and every significant input vector
within $K$ coordinates of the current input has its majority equal to
all current outputs. Working opinions in $H_6$ are unrestricted.
\end{definition}
If the \(K\)-neighbourhood contains no significant vector, the output
condition is vacuous. Otherwise all its significant vectors have the
same majority by Lemma~\ref{maj:margin}, since any two are within
\(2K\) coordinates of one another. Safety is a property used in the
analysis. Agents need no test for it.

\begin{proof}[Proof of Theorem~\ref{thm:majority}]
Let \(C_{\rm rec}\log n\) bound clock recovery in the discrete
scheduler, increasing the constant by the Poisson comparison of
Section~\ref{sec:tools} if needed. Take \(C=C_{\rm rec}+2D_{\rm cyc}\).
Include in the analysis all rounds started by \(C\log n+n^h\),
allowing one extra cycle to finish the last round. This fits within
\(n^{h+1}\) time for large \(n\). At each amplification start before
an interface failure, check the sample against the hypotheses of
Theorem~\ref{maj:replacement}. When they hold, the conditional
probability of a wrong publication together with a valid interface
is \(O(n^{-d})\). Summing over at most \(1+n^{h+2}\) possible starts
and adding the clock and change-budget errors gives total failure
probability \(O(n^{-g})\). This check uses only the sample and the
past, even if significance is first attained later.

\emph{Tracking.} On the resulting event, consider an agent displaying
the output of round \(i\) at time \(t\). It publishes again before
\(T_{i+2}\), so
\[
 T_i\le t<T_{i+2}\le T_i+2D_{\rm cyc}\log n,
 \qquad \operatorname{dist}_{\rm Ham}(\widehat I_i,I(t))\le K .
\]
Indeed, each differing coordinate requires an input change after
that agent sampled and before or at \(t\). This charges distinct
coordinates to distinct changes, even when the sample times differ.
Whenever \(I(t)\) is significant, Lemma~\ref{maj:margin} implies that
the sample met the computation hypotheses and had the same majority.
Applying this argument separately to each displayed output also
covers the handover when two rounds' outputs coexist.

\emph{Recovery.} After clock recovery wait for the next actual
\(H_6\)--\(H_0\) handover, even if the recovered configuration was
already a fresh entry into \(H_0\). This gives a genuine sampling
start \(T_0\) within one cycle. At \(T_1\le C\log n\) everyone has
published and the new \(H_0\) agent has sampled. For any significant
vector \(J\) within \(K\) coordinates of \(I(T_1)\), we have
\[
 \operatorname{dist}_{\rm Ham}(\widehat I_0,J)
 \le \operatorname{dist}_{\rm Ham}(\widehat I_0,I(T_1))
       +\operatorname{dist}_{\rm Ham}(I(T_1),J)\le 2K .
\]
All outputs therefore agree with its majority. This proves safety at
\(T_1\), even when \(I(T_1)\) itself is insignificant. Tracking from
\(T_1\) through \(C\log n+n^h\) proves (i).

\emph{Holding.} From a safe start, the inherited outputs are replaced
within one cycle. Until then the input remains within $K$ coordinates
of its initial value, so the safe-start condition certifies those
outputs whenever required. The initial $H_0$ opinions are valid samples;
all other agents sample on entry. Completed rounds are covered by the
tracking argument. This gives (iii) throughout all seven hours.

Given any history, including that of the environment, each
\(C\log n\) block reaches safety with probability at least \(1/2\).
The geometric tail gives (ii). The \(11qL\) clock states and \(27\)
triples \((I,w,o)\) give \(297qL\) states, or \(99qL\) excluding \(I\).
\end{proof}

\paragraph{Availability.}
By Lemma~\ref{lem:availability} with \(r=C\log n\), \(H=n^h\) and
both errors \(O(n^{-g})\), the long-run fraction outside certified
tracking intervals is \(O(\log n/n^h+n^{-g})\) almost surely.
Equation~\eqref{eq:availabilityfinite} gives the finite-horizon bound.

\paragraph{Scope.}
The cancellation bound in Theorem~\ref{maj:replacement} grows as
\(\rho^{-1}\log n\) when the bias decreases. The shrinking-bias
variant of \cite[Observation~17]{PhaseClock} needs a separate argument.
Changes to working opinions could reintroduce a minority during
broadcast and fall outside our input model.

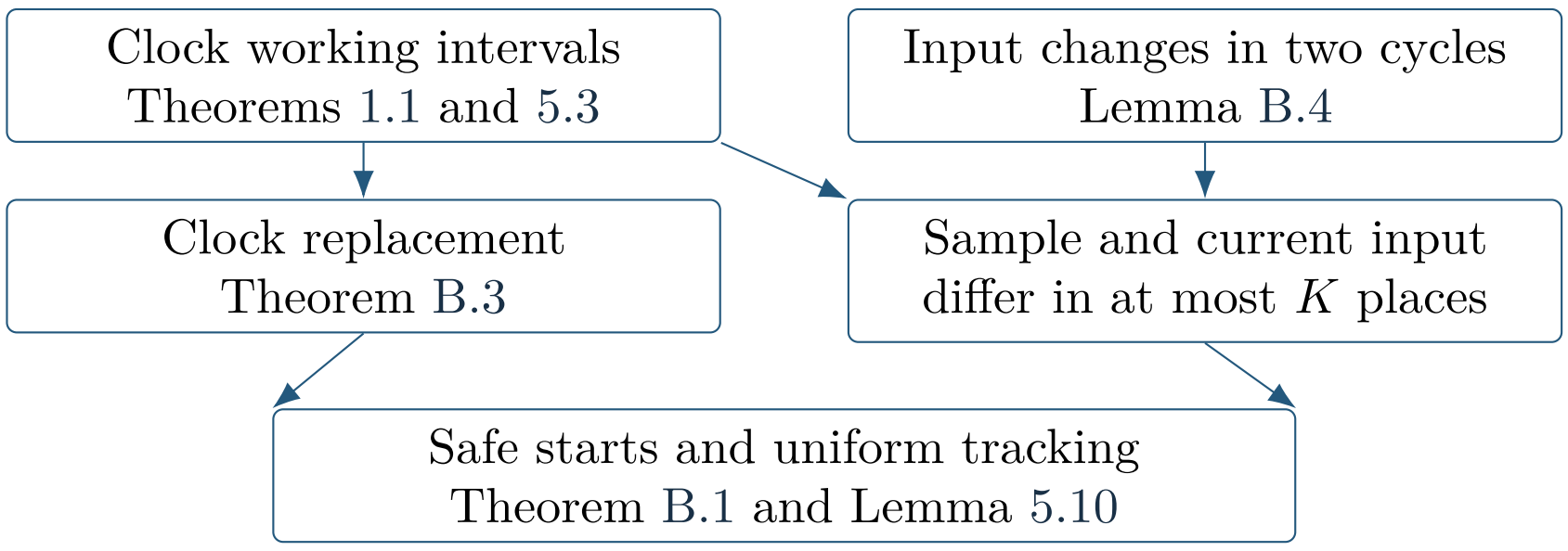
\begin{figure}[H]
\centering
\begin{tikzpicture}[
 node distance=4mm and 9mm,
 box/.style={draw=accent,rounded corners=2pt,align=center,
   font=\small,inner sep=4pt,text width=4.8cm},
 arr/.style={-{Latex[length=2mm]},draw=accent}]
\node[box] (clock) {Clock working intervals\\
 Theorems~\ref{thm:mainclock} and~\ref{thm:clean}};
\node[box,right=of clock] (margin) {Input changes in two cycles\\
 Lemma~\ref{maj:margin}};
\node[box,below=of clock] (round) {Clock replacement\\
 Theorem~\ref{maj:replacement}};
\node[box,below=of margin] (age) {Sample and current input\\
 differ in at most \(K\) places};
\node[box,below=5mm of $(round.south)!0.5!(age.south)$,
 text width=7cm] (track) {Safe starts and uniform tracking\\
 Theorem~\ref{thm:majority} and Lemma~\ref{lem:availability}};
\draw[arr] (clock)--(round);
\draw[arr] (margin)--(age);
\draw[arr] (clock.south east)--(age.north west);
\draw[arr] (round.south)--(track.north west);
\draw[arr] (age.south)--(track.north east);
\end{tikzpicture}
\caption{Two cycles bound the age of the sample underlying each displayed output. The input margin transfers correctness to the current majority.}
\label{maj:diagram}
\end{figure}

\Needspace{9\baselineskip}
\subsection{How often may inputs change?}\label{maj:rates}

The logarithmic support threshold in \eqref{maj:significant} allows
the majority to survive \(O(\log n)\) changes during two cycles.
With greater support the same protocol can tolerate proportionally
more changes. We show that this dependence is tight for the requirement
that every agent report the current majority at every significant step.

\begin{theorem}[Input-change rate and support]\label{maj:rate}
Fix \(g,h>0\) and \(0<\gamma<1\). Replace the support condition in
\eqref{maj:significant} by \(s\ge S\), where \(S=S(n)\) is an integer,
and allow at most one input change per interaction with conditional
probability at most \(r=r(n)\). Under the other assumptions of
Theorem~\ref{thm:majority}, there are constants \(A,\xi>0\) such
that for \(A\log n\le S\le n\) the following hold.
\begin{enumerate}[label=(\roman*)]
\item If \(r\le \xi S/(n\log n)\), the same protocol satisfies
all three guarantees of Theorem~\ref{thm:majority}, with the safe
set adjusted below. Its rules require no knowledge of \(S\) or \(r\).
\item If \(r\ge32S/(n\log n)\), then for any protocol and any
prescribed time interval of length \(n^h\), an admissible environment
makes the probability of correct service throughout that interval
at most \(O(n^{-g})\), regardless of the number of states.
\end{enumerate}
\end{theorem}

\begin{proof}
\emph{Sufficiency.} Keep \(q,c,D_{\rm cyc},\alpha_0\) as above. In
Definition~\ref{maj:safe} and the proof of Theorem~\ref{thm:majority}
use the new significance threshold and
\(K_S=\lfloor\gamma S/16\rfloor\) in place of \(K\). For large \(n\),
\(K_S\ge\gamma S/32\). Choose
\[
 \xi=\frac{\gamma}{64(e-1)(2D_{\rm cyc}+1)},\qquad
 A\ge\max\{4\alpha_0,\,64(g+h+5)/\gamma\}.
\]
In the window of \(m=\lceil 2D_{\rm cyc}n\log n\rceil+1\)
interactions used in Lemma~\ref{maj:margin},
\[
 \PP(J>K_S)\le\exp((e-1)mr-K_S)
              \le e^{-\gamma S/64}\le n^{-(g+h+5)} .
\]
The same union bound covers all windows. At every significant
input, \(K_S\le\gamma s/16\). The margin lemma then gives a majority
count of at least \(S/4\ge\alpha_0\log n\) for every sample within
\(2K_S\) coordinates. The tracking, recovery and holding proofs apply
with this budget.

\emph{Necessity.} Keep \(S\) positive inputs and \(n-S\) undecided
inputs until the start of the prescribed interval. In the next
\(m'=\lfloor n\log n/8\rfloor\) interactions, flip one previously
unflipped positive input to negative with probability \(r\) before
each interaction, stopping after
\(u=\lceil(1+\gamma)S/2\rceil\) flips. Fix the list of \(u\) agents
in advance and use independent coins. The untruncated number of
successes has mean \(m'r\ge3S\) for large \(n\). Since \(u\le S\),
a Chernoff bound gives all \(u\) flips except with probability at
most \(e^{-2S/3}\le n^{-g}\). The support stays \(S\). The initial
difference is \(S\) and the final difference is \(S-2u\le-\gamma S\).
Both endpoints are significant and lie in the interval.

There are \(n-u\ge(1-\gamma)n/2-1\) agents outside the list.
The expected number of them untouched in the \(m'\) interactions is
\[
 (n-u)(1-2/n)^{m'}=\Theta_\gamma(n^{3/4}).
\]
As in Section~\ref{sec:clockassembly}, changing one ordered pair
changes that number by at most four. Thus the probability that all
these agents are touched is at most
\(\exp\{-\Omega_\gamma(\sqrt n/\log n)\}\). Any untouched agent
outside the list has the same input and local state at both endpoints.
It cannot report both required signs. Adding the two exceptional
probabilities proves (ii).
\end{proof}

For \(S=\Theta(\log n)\) with a sufficiently large constant this gives
the rate \(\Theta(1/n)\) of Theorem~\ref{thm:majority}. For linear
support it gives \(\Theta(1/\log n)\). These are probabilities of a
change somewhere in the population per interaction. The obstruction
uses only the two significant endpoints and permits arbitrary outputs
while the majority is changing sign.

\Needspace{9\baselineskip}
\subsection{A state lower bound for adaptive majority}\label{maj:states}

We keep all inputs fixed. When the majority is significant, every
minority agent must report the opposite of its own input. Yet in a
unanimous population the same local states must allow recovery of
the unanimous sign.

\begin{theorem}[States for adaptive majority]\label{maj:lower}
Fix \(0<\gamma<1\) and \(0<p\le1\). Suppose that for every fixed
significant input vector the following conditions hold.
\begin{enumerate}[label=(\roman*)]
\item From every assignment of writable states, a configuration
in which all agents report the majority is reachable.
\item From some assignment of writable states, with probability at
least \(p\), all agents report the majority throughout one time unit.
\end{enumerate}
For each \(\sigma\in\{+,-\}\), let \(w_\sigma\) be the
number of local states available to an agent with input \(\sigma\).
Then
\[
 \min\{w_+,w_-\}\ \ge\ \log_2\log n-O_\gamma(1).
\]
This holds for any support threshold at most \(n\), even with exact
knowledge of \(n\) and no deadline for recovery.
\end{theorem}

\begin{proof}
Write \(\mathcal Q_-\) for the states with negative input, so that
\(|\mathcal Q_-|=w_-\). Interactions preserve each agent's input.
Hence for any \(y\in\mathcal Q_-\),
\(\operatorname{cl}(\{y\})\subseteq\mathcal Q_-\), with closure as in
Section~\ref{sec:lower}. Starting from \(y^n\), the negative input is
unanimous. By (i) a state with negative output is reachable and
hence belongs to \(\operatorname{cl}(\{y\})\).

Now give \(b=\lfloor(1-\gamma)n/2\rfloor\) agents negative inputs
and the rest positive inputs. The support is \(n\) and
\(\Delta=n-2b\ge\gamma n\). Start from the configuration in (ii)
for this input vector.
For large \(n\), \(b/n\ge\eta=(1-\gamma)/4>0\).

Apply the proof of Lemma~\ref{lem:shortdensity} with \(t=1/2\),
choosing \(U\) only from \(\mathcal Q_-\). Indeed, order the
frequencies of these states in the whole population as
\(p_1\ge\cdots\ge p_{w_-}\). Since their sum is at least \(\eta\)
and \(\sum_{i=1}^{w_-}2^{-i}<1\), some \(j\) satisfies
\(p_j\ge\eta 2^{-j}\). Take the first \(j\) states as \(U\).
Its closure stays in \(\mathcal Q_-\), so at most \(w_--j\) blocks
are needed. The isolated pairs and untouched agents in the lemma
are counted in the full schedule, including interactions with the
positive majority. Thus the same estimates hold with
\(m_0=n\eta 2^{-j}\). For \(r\le w_--j\) the recurrence gives
\[
 \log(n/m_r)
 \le 2^r\bigl(j\log 2+\log(1/\eta)+\log(2/a)+2\log 2\bigr)
 \le D_\gamma\,2^{w_-},
\]
where \(a\) is the absolute constant in the lemma. The last
inequality uses \(2^r\le 2^{w_-}2^{-j}\) and \(j2^{-j}\le 1\).

If \(w_-\le\log_2\log n-K_\gamma\) with
\(D_\gamma 2^{-K_\gamma}\le1/10\), every threshold is at least
\(n^{9/10}\). With probability \(1-o(1)\), at some time \(t'\le 1/2\)
all states in \(\operatorname{cl}(U)\) have at least this many copies
simultaneously. For any \(y\in U\), this includes a negative-output state
from \(\operatorname{cl}(\{y\})\). Even one such output violates
correct service, contradicting (ii). Interchanging
the signs proves the bound for \(w_+\).
\end{proof}

Any protocol with the guarantees of Theorem~\ref{thm:majority}(ii)--(iii)
satisfies both hypotheses. Keeping the inputs fixed is admissible for
every rate bound. From any start, recovery can therefore reach a safe
configuration with the original inputs. That configuration is correct
and supplies the start required in (ii) above. For any fixed
holding time \(h_0>0\), taking
\(t=\min\{h_0/2,1/2\}\) gives the same bound with an additive
constant depending on \(\gamma\) and \(h_0\).

For a fixed input, distinct local states require distinct writable
states. Thus even a shared writable alphabet needs at least
\(\log_2\log n-O_\gamma(1)\) states. If the input is counted, the
two sign classes are disjoint and together require at least
\(2\log_2\log n-O_\gamma(1)\) states. Together with
Theorem~\ref{thm:majority}, this gives \(\Theta(\log\log n)\)
states under either convention.

\end{document}